\documentclass[11pt]{article}	

\usepackage{amsmath,amssymb,amsfonts,bm}
\usepackage{amsthm}
\usepackage{algorithm}
\usepackage[noend]{algpseudocode}
\usepackage[noend]{algpseudocode}

\let\REQUIRE\Require

\let\STATE\State
\let\WHILE\While
\let\ENDWHILE\EndWhile
\let\IF\If
\let\ELSIF\ElsIf
\let\ELSE\Else
\let\ENDIF\EndIf
\newcommand{\RETURN}{\State\Return}
\usepackage[shortlabels]{enumitem}
\usepackage{thmtools,thm-restate}
\usepackage{placeins}
\usepackage{tikz}

\usetikzlibrary{
	calc,intersections,arrows.meta,positioning,
	decorations.pathreplacing,patterns,
	shapes.geometric,fit,backgrounds
}
\usepackage[hidelinks,pdfusetitle]{hyperref}
\usepackage{url, dsfont}
\usepackage{tabularx,booktabs,multirow}
\usepackage{xspace}
\usepackage{microtype}
\usepackage[capitalize]{cleveref}

\theoremstyle{plain}
\newtheorem{theorem}{Theorem}
\newtheorem{lemma}[theorem]{Lemma}

\newtheorem{corollary}[theorem]{Corollary}
\newtheorem{claim}[theorem]{Claim}

\theoremstyle{definition}
\newtheorem{definition}[theorem]{Definition}

\theoremstyle{remark}

\newenvironment{claimproof}[1][Proof of the claim]
{\begin{proof}[#1]}
	{\end{proof}}

\makeatletter
\AddToHook{env/algorithmic/before}{\def\@currentcounter{ALG@line}}
\makeatother

\crefalias{ALG@line}{line}
\crefname{ALG@line}{line}{lines}
\Crefname{ALG@line}{Line}{Lines}

\newcommand{\citep}{\cite}
\newcommand{\citet}[2]{#2~\cite{#1}}

\usepackage[letterpaper,margin=1in]{geometry}

\tikzset{
	old/.style={line width=1.1pt,black},
	new/.style={line width=0.7pt,blue!70!black},
	base/.style={
		line width=0.9pt,densely dashed,blue!70!black
	},
	vis/.style={line width=0.6pt,densely dotted},
	comp/.style={line width=1pt,red!75!black},
	disk/.style={line width=0.4pt,gray,dashed},
	vtx/.style={
		circle,fill=black,inner sep=0pt,minimum size=3.6pt
	},
	ovtx/.style={
		circle,draw=black,fill=white,
		inner sep=0pt,minimum size=3.6pt
	},
	pocket/.style={fill=blue!7},
	lab/.style={font=\small}
}

\title{A 4.575 Approximation for Euclidean\texorpdfstring{\\}{ }Minimum-Weight Triangulation}

\author{%
	Sina Azizeddin%
	\thanks{%
		\begin{tabular}[t]{@{}l@{}}
			Sharif University of Technology\\
			Emails: \href{mailto:sina.azizeddin@gmail.com}{\texttt{sina.azizeddin@gmail.com}},
			\href{mailto:pouriamksh@gmail.com}{\texttt{pouriamksh@gmail.com}},
			\href{mailto:mohammadkhani.soheil@gmail.com}{\texttt{mohammadkhani.soheil@gmail.com}}
		\end{tabular}}
	\qquad
	Pouria Mahmoudkhan\footnotemark[1]
	\qquad
	Soheil Mohammadkhani\footnotemark[1]
}

\date{}

\begin{document}
\maketitle

\begin{abstract}
	The Minimum-Weight Triangulation problem asks for a triangulation of a planar point set 
	minimizing the sum of its Euclidean edge lengths.
	Unlike many classical geometric structures, such as the Delaunay triangulation, 
	finding a minimum-weight triangulation is computationally difficult: 
	the problem is NP-hard, and familiar constructions such as Delaunay and greedy triangulations 
	can be arbitrarily far from optimal. 
	The best previously known polynomial-time approximation algorithm, 
	due to Raghvendra and Wessels, achieves a factor of $14$ in expectation and $21$ deterministically.
	We give a deterministic polynomial-time algorithm with approximation factor $\rho=\frac{4+3\sqrt3}{2\ln(1+\sqrt3)}<4.575$. 
	
	Our algorithm builds on their multiscale augmentation framework, replacing grid-based geometry 
	with a Euclidean disk-graph construction that exploits the lengths of individual supporting edges. 
	At each scale, we augment a maximal plane graph by triangulating carefully selected facial pockets. 
	A balanced choice between alternative pocket triangulations reduces the average cost of inserted edges, 
	while a refined geometric analysis establishes the edge-count guarantees needed for the multiscale comparison. 
	Combining these improvements across geometrically increasing scales yields the stated approximation factor, 
	which we achieve deterministically by considering polynomially many shifts.
\end{abstract}


\section{Introduction}
Given a finite set $P$ of points in the plane, the \emph{minimum-weight triangulation} (MWT) problem asks for a triangulation of $P$ minimizing the sum of its Euclidean edge lengths.
Triangulations are fundamental geometric structures,
with applications in finite-element mesh generation, terrain modeling, cartography, piecewise-linear approximation, and cutting problems~\cite{MulzerRote08}.
Although these applications may impose additional criteria, such as element shape or approximation error,
total edge length provides a natural and well-studied objective for choosing among the many triangulations of a point set.

Unlike several other classical geometric structures, a minimum-weight triangulation is not generally obtained by a simple local rule.
The earliest proposed solutions illustrate this difficulty.
D\"uppe and Gottschalk~\cite{DuppeGottschalk70}, who first considered the problem in 1970, proposed a greedy construction, while Shamos and Hoey~\cite{ShamosHoey75} proposed the Delaunay triangulation as a solution in 1975.
Both constructions were proven to be insufficient.
In particular, Lloyd~\cite{Lloyd77} showed that neither is always optimal,
and Manacher and Zobrist~\cite{ManacherZobrist79} subsequently showed that their worst-case approximation ratio is unbounded.
Later results give an $\Omega(n)$ lower bound for
Delaunay and a tight $\Theta(\sqrt n)$ bound for
greedy~\cite{Kirkpatrick80,Levcopoulos87,LevcopoulosKrznaric98}.

In contrast, exact computation is possible in several
restricted settings. The minimum-weight triangulation of a
simple polygon can be computed by classical $O(n^3)$-time
dynamic programming~\cite{Gilbert79,Klincsek80}, and further
polynomial-time algorithms are known for restricted point sets,
including points on a constant number of nested convex
layers~\cite{AnagnostouCorneil93}. 
Hoffmann and Okamoto~\cite{HoffmannOkamoto06} gave an exact
fixed-parameter algorithm in the number of points interior to
the convex hull, with later improvements using small graph
separators~\cite{KnauerSpillner06}.
For general point sets, subexponential-time exact algorithms are also known~\cite{Smith88,Lingas98}.
Another approach seeks to recover an optimum by first identifying edges that must belong to it, 
using geometric inclusion criteria or local minimality tests~\cite{Keil94,ChengXu01,DickersonKeilMontague97}.
These ideas have also enabled practical exact computation on large point sets~\cite{BeiroutiSnoeyink98,Haas18}.
Despite these advances, the complexity of MWT on general point sets remained open for decades.
Garey and Johnson~\cite{GareyJohnson79} included
the variant with edge lengths rounded down
among their twelve prominent open problems in 1979,
and it was not until 2006 that Mulzer and Rote~\cite{MulzerRote06,MulzerRote08}
established NP-hardness.

The difficulty of exact computation had already motivated a parallel line of research on approximation algorithms.
Plaisted and Hong~\cite{PlaistedHong87} obtained an $O(\log n)$-approximation in 1987 using a ring-based triangulation heuristic.
A major step followed in 1996, when Levcopoulos and Krznaric~\cite{LevcopoulosKrznaricSODA96,LevcopoulosKrznaric98}
gave the first polynomial-time constant-factor approximation for general point sets.
Remy and Steger~\cite{RemySteger09} later developed a quasi-polynomial-time approximation scheme, showing that arbitrarily accurate approximations are possible with quasi-polynomial running time.
Yousefi and Young~\cite{YousefiYoung14} proved a constant integrality gap for the triangle LP of
Dantzig, Hoffman, and Hu~\cite{DantzigHoffmanHu85}, reformulated by de Loera, Ho{\c{s}}ten, Santos, and Sturmfels~\cite{DeLoeraEtAl96}.
For polynomial-time algorithms with a small explicit approximation factor, the strongest previously known guarantee is due to Raghvendra and Wessels~\cite{RW18}, who gave a $21$-approximation in the worst case and an expected $14$-approximation.

We build on the augmentation-and-counting framework of Raghvendra and Wessels, replacing grid-cell geometry with edge-sensitive Euclidean disk geometry.
The resulting bounds improve the approximation factor, which we achieve deterministically.

\begin{theorem}\label{thm:main}
	There is a deterministic algorithm that,
	given $n$ points in $\mathbb R^2$ with no three collinear,
	computes a triangulation in polynomial time giving a $\rho$-approximation
	of the minimum-weight triangulation, where 
	\[
	\rho=\frac{4+3\sqrt3}{2\ln(1+\sqrt3)}
	=4.5749610434\ldots\,.
	\]
\end{theorem}
Raghvendra and Wessels~\cite{RW18} also study $L_q(T)$, the $\ell_q$ norm of the Euclidean edge lengths of a triangulation $T$, for $1\le q\le\infty$.
Here $L_1(T)$ is the usual total length, while $L_\infty(T)$ is the longest edge.
The latter objective can be minimized exactly in $O(n^2)$ time by the algorithm of Edelsbrunner and Tan~\cite{EdelsbrunnerTan93}.
Our Euclidean algorithm approximates all these objectives simultaneously with the same triangulation.
\begin{corollary}\label{cor:edge-cost-norms}
	There is a deterministic algorithm that,
	given $n$ points in $\mathbb R^2$ with no three collinear,
	computes a triangulation in polynomial time giving a $\sigma$-approximation
	of the minimum-$L_q$ triangulation simultaneously for every
	$q\in[1,\infty]$, where 
	\[
	\sigma=\frac{2(1+\sqrt3)^2}{\sqrt3}
	=8.6188021535\ldots\,.
	\]
\end{corollary}
We also obtain guarantees when the length of each edge is measured
in a planar $\ell_p$ norm. The triangulation produced for Euclidean
lengths satisfies the following guarantee for every $p\in[1,\infty]$.
\begin{corollary}\label{cor:planar-norms}
	There is a deterministic algorithm that,
	given $n$ points in $\mathbb R^2$ with no three collinear,
	computes a triangulation in polynomial time giving a $\rho_p$-approximation
	of the minimum-weight triangulation for planar $\ell_p$-norm weights, where 
	\[
	\rho_p=2^{|1/p-1/2|}\rho
	\le\sqrt2\,\frac{4+3\sqrt3}{2\ln(1+\sqrt3)}
	=6.4699719549\ldots\,.
	\]
\end{corollary}

\subsection{Technical Overview}\label{sec:technical-overview}

We construct a triangulation incrementally at geometrically
increasing radii. Starting with the empty graph, each round
greedily inserts noncrossing edges of length at most the current
radius $R$ until the graph is maximal under this length bound.
We then augment it by triangulating selected regions of its
faces. Previously inserted edges are retained throughout, and
the process eventually produces a triangulation (\cref{sec:framework}).
The augmentation must add enough edges while controlling their
cost. We ensure that the augmented graph has at least as many
edges as any plane graph using edges shorter than $\delta R$
(\cref{lem:corner-cut-reduction}).
Every edge has length at most $\lambda R$, and the average
length of the newly inserted edges is at most $\gamma R$, where
$\delta=\frac{\sqrt3}{2}$,
$\lambda=1+\sqrt3$, and
$\gamma=1+\frac{3\sqrt3}{4}$ (\cref{lem:ps-triangulation}).
The individual length bound allows the next round to start
at radius $\lambda R$, while the smaller average bound
controls the total weight.

To obtain these guarantees, we partition face boundaries into
chains and close selected chains with chords to form pockets (\cref{sec:ps-selection}).
The selection uses the lengths of individual supporting edges
and controls the chain endpoints so that the pockets are empty
and have disjoint interiors (\cref{lem:ps-valid,thm:ps-empty}).
After triangulation, sufficiently short competing edges can
meet the remaining nontriangular faces only by cutting off
convex corners (\cref{prop:ps-corners}). An Euler-formula argument
converts this geometric restriction into the edge-count bound
(\cref{sec:corner-cut-reduction}).
For two-chain pockets, we choose between two fan triangulations
that exchange which family of edges satisfies a stronger length
bound. Assigning more edges to the shorter family yields the
average insertion-cost bound (\cref{sec:triangle}).

We compare the output edges, ordered by insertion round, with
optimal edges ordered by length. The edge-count guarantee
bounds when each output edge is inserted.
Averaging over a uniformly random logarithmic shift of the
radii gives the approximation factor
$\gamma(\lambda-1)/(\delta\ln\lambda)=\rho$
(\cref{lem:augmentation-framework}).
We recover this factor deterministically by testing $O(n^2)$
candidate phases and selecting the run with the smallest
computable weight bound (\cref{sec:derandomization}).
We also establish polynomial running time by skipping
unnecessary scales and implementing comparisons exactly
(\cref{app:real-ram,app:turing-machine}).
We prove \cref{cor:edge-cost-norms,cor:planar-norms} in \cref{app:norm-proofs}.

\section{Preliminaries}\label{sec:preliminaries}

Let $P\subset\mathbb{R}^2$ be a set of $n\ge 3$ points in general position, 
meaning that no three points are collinear. 
A \emph{plane graph} on $P$ is a straight-line graph with vertex set $P$, 
possibly including isolated vertices, whose edges do not cross. 
A \emph{triangulation} is an inclusion-wise maximal plane graph on $P$. 
Every triangulation has exactly $3n-h-3$ edges, where $h$ is the number of convex-hull vertices. 
For two points $p,q$, we write $pq$ for the closed segment joining them and $|pq|$ for its Euclidean length. 
An \emph{input segment} is a closed line segment with two distinct endpoints in $P$.
The weight of an edge set $E$ is
\[
w(E)=\sum_{pq\in E}|pq|.
\]
We denote the minimum weight among all triangulations of $P$ by $\mathrm{OPT}(P)$.
Since $P$ is fixed throughout the paper, we also write $\mathrm{OPT}$ for $\mathrm{OPT}(P)$.

For $R>0$, we write $D_R$ and $D_{<R}$ for the closed and open disk graphs on $P$.
Their edges join pairs at distance at most $R$ and less than $R$, respectively.
\[
E(D_R)=\{pq:p,q\in P,\ p\ne q,\ |pq|\le R\},
\qquad
E(D_{<R})=\{pq:p,q\in P,\ p\ne q,\ |pq|<R\}.
\]
Furthermore, a plane graph $A\subseteq D_R$ is \emph{maximal at radius $R$} if no edge of $D_R$ can be added without violating planarity.
The closed Euclidean disk of radius $R$ centered at $p$ is
\[
B(p,R)=\{z\in\mathbb{R}^2:|pz|\le R\}.
\] 
The diameter of a nonempty set of points $S\subset\mathbb{R}^2$ is $\sup_{p,q\in S}|pq|$.
Recall from \cref{sec:technical-overview} that
$\delta=\sqrt{3}/2$, $\lambda=1+\sqrt{3}$, and $\gamma=1+3\sqrt{3}/4$.

\section{The Algorithmic Framework}
\label{sec:framework}
The algorithm proceeds in rounds with increasing radii
$R_0,R_1,\ldots$, where $R_{i+1}=\lambda R_i$.
In round $i$, we first extend the current graph greedily using edges in $D_{R_i}$.
We scan these edges in a fixed order and insert each missing edge whose insertion preserves planarity.
An edge blocked when considered stays blocked as we insert more edges. 
Thus, at the end of the scan, the resulting graph $A_i$ is maximal at scale $R_i$.

In each round before the last, we then apply an augmentation procedure that adds edges to $A_i$ while preserving planarity.
We denote the resulting graph by $X_i$.
These additional edges help us compare the final triangulation with an optimal one.
To carry $X_i$ into the next round, we require each added edge to have length at most $R_{i+1}$.
Since the edges already in $A_i$ have length at most $R_i$, every edge of $X_i$ satisfies the next round's length bound, and we can start the next greedy scan from $X_i$.
\[
(P,\varnothing)
\xrightarrow{\text{greedy at } R_0} A_0
\xrightarrow{\text{augmentation}} X_0
\xrightarrow{\text{greedy at } R_1} A_1
\xrightarrow{\text{augmentation}} X_1
\longrightarrow \cdots .
\]
We start at a scale $R_0\leq d_{\min}$ and stop after the greedy step at the first scale $R_L\geq d_{\max}$, 
where $d_{\min}$ and $d_{\max}$ are the minimum and maximum distances between distinct input points, respectively.
At that scale, every input pair satisfies the length bound, 
so the greedy scan produces a graph $A_L$ to which no further edge can be added while preserving planarity.
Thus $A_L$ is a triangulation of $P$, and we return it.
If $(R_i,R_{i+1}]$ contains no input-pair distance, the round
at $R_{i+1}$ adds no edges and can be skipped, as shown in
\cref{app:real-ram}.

Recall the definitions of $\lambda$, $\delta$, and $\gamma$.
The following lemma states what the augmentation must guarantee
to bound the weight of the resulting triangulation.

\begin{lemma}[Approximation from augmentation guarantees]
	\label{lem:augmentation-framework}
	Suppose an augmentation procedure returns, for every graph $A$
	on $P$ maximal at radius $R$, a plane graph $X\supseteq A$
	satisfying:
	\begin{enumerate}[(i)]
		\item \textbf{Individual length bound.} Every edge of $X$ has length at most $\lambda R$.
		\item \textbf{Edge-count bound.} For every plane graph $F\subseteq D_{<\delta R}$, we have $|E(X)| \geq |E(F)|$.
		\item \textbf{Average insertion cost.} The total length of the inserted edges $E(X)\setminus E(A)$ satisfies 
		\[
		w\left(E(X)\setminus E(A)\right) \leq \gamma R \cdot |E(X)\setminus E(A)|.
		\]
	\end{enumerate}
	Then, for a uniform random phase, the algorithm returns a triangulation $T$ satisfying
	\[
	\mathbb{E}[w(E(T))]
	\leq \rho\,\mathrm{OPT},
	\qquad
	\rho=\frac{\gamma(\lambda-1)}{\delta\ln\lambda} < 4.575.
	\]
\end{lemma}

\begin{proof}
Fix an integer $k$ with $\lambda^{k+1}\leq d_{\min}$.
Choose a \emph{phase} $u$ uniformly from $[0,1)$ and set
\[
R_i=\lambda^{k+i+u}, \qquad i=0,1,\ldots .
\]
Thus $R_0\leq d_{\min}$ for every phase.
For a fixed phase $u$, let $T_u$ be the triangulation returned by the algorithm and let $L$ be its last round.
Write $g_i(u)$ and $h_i(u)$ for the numbers of edges added in the greedy and augmentation steps of round $i$, respectively, with $h_L(u)=0$.
The greedy edges added in round $i$ have length at most $R_i$ each, and the augmentation edges have total weight at most $\gamma R_i h_i(u)$.
Hence
\[
w(E(T_u))\leq U(u)
:=\sum_{i=0}^{L} R_i\bigl(g_i(u)+\gamma h_i(u)\bigr)
\leq \gamma\sum_{i=0}^{L} R_i\bigl(g_i(u)+h_i(u)\bigr).
\]
The last sum assigns a charge of $\gamma R_i$ to each edge inserted in round $i$.
Let $\ell_1\leq\cdots\leq\ell_N$ be the edge lengths of an optimal
triangulation.
Since every triangulation of $P$ has $N=3n-h-3$ edges, we can
order the edges of $T_u$ by insertion round and compare the lists by rank.
Let
\[
Q_u^+(x)=\min\{\lambda^{k+i+u}:i\in\mathbb Z,\ \lambda^{k+i+u}>x\}
\]
be the strict upward rounding of $x$ to the radius sequence.

Fix $j\leq N$ and consider the radius $R_i=Q_u^+(\ell_j/\delta)$.
At this radius, the $j$ shortest edges of the optimal triangulation form a plane graph whose edges are all shorter than $\delta R_i$.
If $i<L$, the edge-count bound gives $|E(X_i)|\geq j$.
If $i\geq L$, all $N$ output edges have been inserted by that radius.
In either case, the $j$-th output edge in insertion order is charged at most $\gamma Q_u^+(\ell_j/\delta)$.
Summing over $j$ gives
\begin{align}
\label{ineq:bound-U}
U(u)\leq \gamma\sum_{j=1}^{N} Q_u^+(\ell_j/\delta).
\end{align}
Fix $x>0$ and write $\log_\lambda x=m+a$, where $m\in\mathbb Z$ and $0\leq a<1$.
The radius $\lambda^{m+u}$ is strictly larger than $x$ exactly when $u>a$.
For $u\leq a$, the next radius is $\lambda^{m+1+u}$.
Thus
\[
Q_u^+(x)
=x\times \begin{cases}
	\lambda^{1+u-a}, & 0\leq u\leq a,\\
	\lambda^{u-a},   & a<u<1.
\end{cases}
\]
The two branches translate $u$ onto $[1-a,1]$ and $(0,1-a)$,
respectively. These intervals partition $(0,1]$, so the exponent
of $\lambda$ is uniform on $(0,1]$ for uniform $u$. Thus
\[
\mathbb E_u[Q_u^+(x)]
=x\int_0^1 \lambda^z\,dz
=x\frac{\lambda-1}{\ln\lambda}.
\]
Taking expectations in the bound on $U(u)$ and using $\mathrm{OPT}=\sum_{j=1}^{N}\ell_j$ yields
\begin{align}
\label{ineq:random-phase-approximation}
\mathbb E_u[w(E(T_u))]
\leq \mathbb E_u[U(u)]
\leq \frac{\gamma(\lambda-1)}{\delta\ln\lambda}\,\mathrm{OPT}
= \frac{4+3\sqrt{3}}{2\ln(1+\sqrt{3})}\,\mathrm{OPT} < 4.575\;\mathrm{OPT}.
\end{align}
Thus, given access to an augmentation procedure with these guarantees,
we obtain a randomized algorithm with an expected approximation factor below $4.575$.
\end{proof}

Inequality~\eqref{ineq:random-phase-approximation} implies that there is a fixed phase $u$ for which $w(E(T_u))<4.575\,\mathrm{OPT}$.
In \Cref{sec:derandomization}, we show how to select such a phase deterministically and obtain a polynomial-time algorithm.
It remains to construct an augmentation procedure satisfying the three guarantees of \Cref{lem:augmentation-framework}.
We describe the construction in \Cref{sec:ps-selection},
prove property~(ii) in \Cref{sec:corner-cut-reduction},
and establish properties~(i) and~(iii) in \Cref{sec:triangle}.
The following lemma allows us to restrict the construction and its analysis
to connected graphs $A$ maximal at radius $R$.

\begin{restatable}[Reduction to the connected case]
	{lemma}{connectedreduction}
	\label{lem:connected-reduction}
	If our augmentation procedure satisfies the three stated
	guarantees for every connected graph $A$ maximal at radius $R$,
	then it satisfies the same guarantees for every graph $A$
	maximal at radius $R$.
\end{restatable}
The proof is given in \Cref{app:connected-reduction}.
It relies on definitions and structural results introduced later,
so we recommend returning to it after reading \Cref{sec:ps-selection}.
Henceforth, we assume that $A$ is connected.

\section{Selecting Empty Pockets}
\label{sec:ps-selection}
We now show how to augment a connected plane graph $A\subseteq D_R$ maximal at radius $R$
using edges of length at most $\lambda R$.
We refer to this graph $A$ as the \emph{old graph}
with edges of $A$ being \emph{old edges}.
We partition the boundary of each nontriangular face of the old graph into blocks, 
adding appropriate edges within each block to triangulate sections of each face.
We choose all partitions before inserting edges, so every selection
test refers to $A$.

\begin{figure}[!htbp]
	\centering
	\begin{minipage}[b]{0.32\linewidth}
		\centering
		\begin{tikzpicture}[scale=1.45]
			\path (-1.35,-1.25) rectangle (1.35,1.15);

			\coordinate (a) at (-0.94,-0.69);
			\coordinate (b) at (-0.83,0.79);
			\coordinate (c) at (0.87,0.70);
			\coordinate (d) at (0.98,-0.76);

			\fill[pocket] (a)--(b)--(c)--(d)--cycle;
			\draw[old] (a)--(b)--(c)--(d)--cycle;

			\foreach \p in {a,b,c,d}
			\node[vtx] at (\p) {};

			\node[lab,below left=1pt] at (a) {$a$};
			\node[lab,above left=1pt] at (b) {$b$};
			\node[lab,above right=1pt] at (c) {$c$};
			\node[lab,below right=1pt] at (d) {$d$};

			\node[lab] at (0,0.03) {$f$};
			\node[lab] at (0,-1.10) {(a)};
		\end{tikzpicture}
	\end{minipage}\hfill
	\begin{minipage}[b]{0.32\linewidth}
		\centering
		\begin{tikzpicture}[scale=1.45]
			\path (-1.35,-1.25) rectangle (1.35,1.15);

			\coordinate (v) at (0,0);
			\coordinate (a) at (-0.98,0.76);
			\coordinate (b) at (-0.95,-0.71);
			\coordinate (c) at (1.02,-0.68);
			\coordinate (d) at (0.91,0.86);

			\fill[pocket]
			(v)--($(v)!0.58!(d)$)--($(v)!0.58!(a)$)--cycle;
			\fill[pocket]
			(v)--($(v)!0.58!(b)$)--($(v)!0.58!(c)$)--cycle;

			\draw[old] (v)--(a)--(b)--cycle;
			\draw[old] (v)--(c)--(d)--cycle;

			\foreach \p in {v,a,b,c,d}
			\node[vtx] at (\p) {};

			\node[lab,above left=1pt] at (a) {$a$};
			\node[lab,below left=1pt] at (b) {$b$};
			\node[lab,below right=1pt] at (c) {$c$};
			\node[lab,above right=1pt] at (d) {$d$};
			\node[lab,right=2pt] at (v) {$v$};

			\node[lab,blue!70!black] at (0,0.32) {$v^{(1)}$};
			\node[lab,blue!70!black] at (0,-0.29) {$v^{(2)}$};
			\node[lab] at (0,0.95) {$f$};
			\node[lab] at (0,-1.10) {(b)};
		\end{tikzpicture}
	\end{minipage}\hfill
	\begin{minipage}[b]{0.32\linewidth}
		\centering
		\begin{tikzpicture}[scale=1.45]
			\path (-1.35,-1.25) rectangle (1.35,1.15);

			\coordinate (a) at (-0.94,-0.69);
			\coordinate (b) at (-0.83,0.79);
			\coordinate (c) at (0.87,0.70);
			\coordinate (d) at (0.98,-0.76);
			\coordinate (e) at (0.12,-0.12);

			\fill[pocket] (a)--(b)--(c)--(d)--cycle;
			\draw[old] (a)--(b)--(c)--(d)--cycle;
			\draw[old] (c)--(e);

			\draw[blue!70!black,line width=0.5pt,->]
			($(c)!0.25!(e)+(-0.065,0.060)$)
			--
			($(c)!0.74!(e)+(-0.065,0.060)$);

			\draw[blue!70!black,line width=0.5pt,->]
			($(c)!0.74!(e)+(0.065,-0.060)$)
			--
			($(c)!0.25!(e)+(0.065,-0.060)$);

			\foreach \p in {a,b,c,d,e}
			\node[vtx] at (\p) {};

			\node[lab,below left=1pt] at (a) {$a$};
			\node[lab,above left=1pt] at (b) {$b$};
			\node[lab,above right=1pt] at (c) {$c$};
			\node[lab,below right=1pt] at (d) {$d$};
			\node[lab,below left=1pt] at (e) {$e$};

			\node[lab] at (-0.43,-0.02) {$f$};
			\node[lab] at (0,-1.10) {(c)};
		\end{tikzpicture}
	\end{minipage}

	\caption{Examples of facial walks, showing different possible boundary occurrences.}
	\label{fig:facial-walk-examples}
\end{figure}
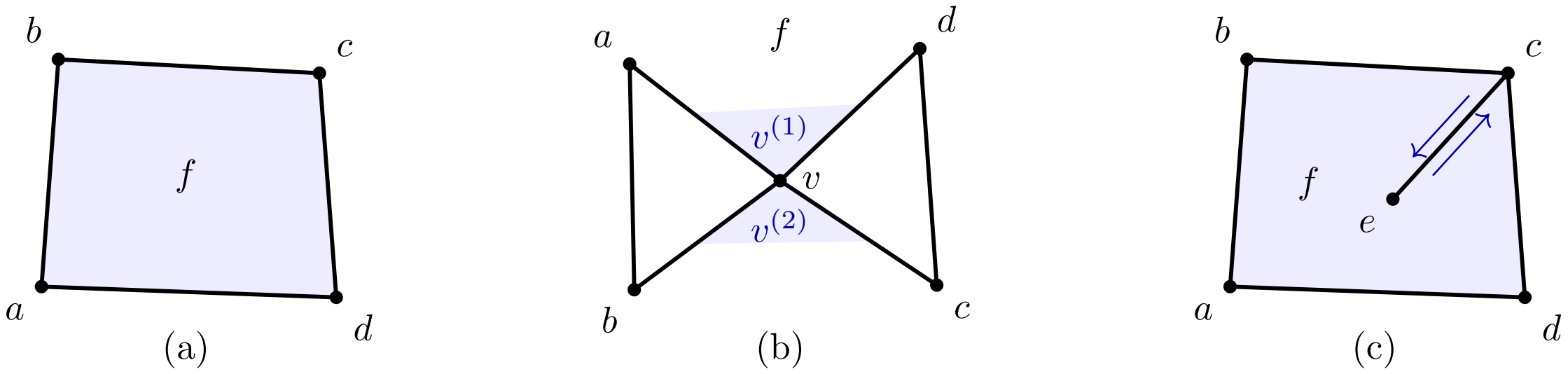

We view the embedding of $A$ and traverse the boundary of a face with the face on the right.
Each visit to a vertex $v$ is a \emph{boundary occurrence} of $v$,
specified by the incoming and outgoing edges of the walk and the
angle of the face between them. Different visits to the same vertex
are distinct occurrences, even within the same face. A bridge is
traversed twice, once in each direction, so its two sides appear
separately in the boundary walk.
The resulting cyclic sequence is the \emph{facial walk}, as seen in \Cref{fig:facial-walk-examples}.
This convention applies to bounded and unbounded faces. Write a facial
walk of length $m$ as $W=(p_0,\ldots,p_{m-1})$, with indices taken
cyclically. The index $i$ identifies a visit to the physical vertex
$p_i$, and the step from $p_i$ to $p_{i+1}$ identifies which side of the
old edge $p_ip_{i+1}$ the walk traverses.
At each occurrence, the incoming and outgoing edge rays bound an
angular sector of the face, called the \emph{face wedge}. We call
the occurrence \emph{convex} if its wedge angle is less than $\pi$
and \emph{reflex} if it exceeds $\pi$. At degree one, the angle
is $2\pi$. General position excludes straight angles.

The wedges specify where a sight line enters the face. 
Two occurrences at distinct vertices of the same face are
\emph{strictly visible} to each other if the open segment joining
them lies in the face and enters the wedge at each of the two occurrences.
A segment is \emph{unobstructed} if its relative interior contains
no input point and it properly crosses no old edge. The segment
itself may be an old edge. By maximality, every unobstructed
segment of length at most $R$ joining two distinct input points
is an edge of $A$. 
A vertex occurrence $v$ \emph{sees} an interior point $z$ of an
old edge $xy$ if the open segment $vz$ is unobstructed, lies in
the face, leaves $v$ through the interior of the face angle
specified by that occurrence, and approaches $xy$ from the specified side.

For arguments about boundary order, we use the disk representation
of a face described in \cref{sec:local-geometry}.
The chains that form the blocks follow consecutive occurrences
of a nontriangular facial walk $W$. For a walk of length $m$, we
use \emph{lifted indices} so that an interval $[s,t]$ with $t-s<m$
specifies a subwalk of the periodic extension of $W$, even when
it wraps around index $0$. We follow the one- and two-chain
framework of Raghvendra and Wessels~\cite{RW18} and test
properness at radius $R$.

\begin{definition}[Proper one-chain]\label{def:proper-one-chain}
A \emph{proper one-chain} $C(s,c,t)$ is a facial subwalk
\[
p_s,p_{s+1},\ldots,p_t,
\qquad s<c<t,\quad t-s<m,
\]
satisfying the following conditions:
\begin{enumerate}
    \item The physical vertices $p_s,\ldots,p_t$ are pairwise distinct.
    The center occurrence $c$ is convex, and every other internal occurrence is reflex.

    \item Every chain vertex lies within distance $R$ of the center,
    $|p_cp_i|\le R$ for all $s\le i\le t$.

    \item The vertex $p_{c+1}$ is strictly visible from every occurrence $s,\ldots,c-1$, and $p_{c-1}$
    is strictly visible from every occurrence $c+1,\ldots,t$, through the face under consideration.

    \item Closing the subwalk by the segment $p_tp_s$ produces a simple clockwise polygon.
\end{enumerate}
The segment $p_sp_t$ is the \emph{base}, and the closed polygonal region is the \emph{pocket}.
\end{definition}

A proper one-chain is \emph{left one-sided} if $t=c+1$ and
\emph{right one-sided} if $s=c-1$. The chain $C(c-1,c,c+1)$ is an
\emph{ear} and is one-sided in both directions. We write
$\operatorname{Proper}_R(s,c,t)$ for the predicate in
\cref{def:proper-one-chain}. The radius $R$ appears only in the
distance condition in item~(2).
Given two one-sided chains with center $c$, 
of the forms $C(s,c,c+1)$ and $C(c-1,c,t)$ on the same indexed facial walk,
we may merge them into a single one-chain $C(s,c,t)$.
We call these two one-sided chains the constituents of $C(s,c,t)$. 

\begin{definition}[Two-chain]\label{def:two-chain}
The \emph{two-chain} $C_2(s,c,c+1,t)$ combines two compatible proper
one-sided chains $C(s,c,c+1)$ and $C(c,c+1,t)$ on the same lifted facial
walk. Its \emph{centers} are the adjacent convex occurrences $c$ and
$c+1$, joined by the \emph{central edge} $p_cp_{c+1}$.
The combined boundary follows the old facial walk from $p_s$ through
$p_c,p_{c+1}$ to $p_t$, and its base is $p_sp_t$.
Compatibility means that the constituents share precisely the indicated
facial occurrences. Closing the combined walk with its base gives a
simple polygon by \cref{lem:ps-merge}. The region it encloses is the pocket.
\end{definition}

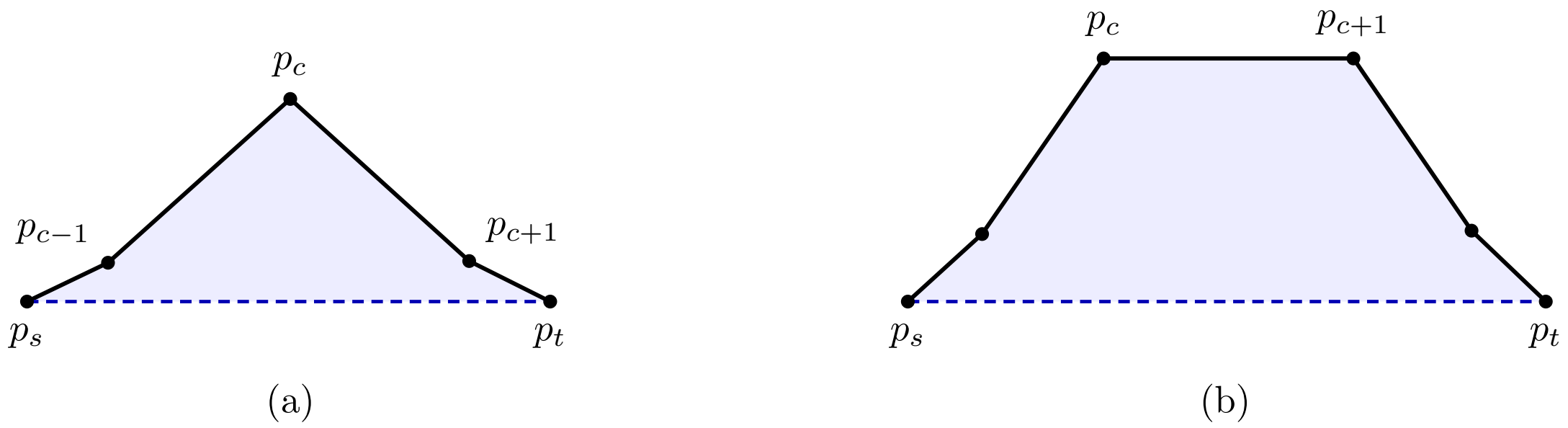
\begin{figure}[!htbp]
  \centering
  \begin{minipage}[b]{0.48\linewidth}
    \centering
    \begin{tikzpicture}[scale=3.1]
      \path (-1.04,-0.40) rectangle (1.04,0.94);
      \coordinate (s) at (-0.78,0);
      \coordinate (leftNeighbor) at (-0.54,0.115);
      \coordinate (c) at (0,0.60);
      \coordinate (rightNeighbor) at (0.53,0.12);
      \coordinate (t) at (0.77,0);

      \fill[pocket] (s)--(leftNeighbor)--(c)--(rightNeighbor)--(t)--cycle;
      \draw[old] (s)--(leftNeighbor)--(c)--(rightNeighbor)--(t);
      \draw[base] (s)--(t);
      \foreach \p in {s,leftNeighbor,c,rightNeighbor,t}
        \node[vtx] at (\p) {};
      \node[lab,below=2pt] at (s) {$p_s$};
      \node[lab,above left=1pt] at (leftNeighbor) {$p_{c-1}$};
      \node[lab,above=2pt] at (c) {$p_c$};
      \node[lab,above right=1pt] at (rightNeighbor) {$p_{c+1}$};
      \node[lab,below=2pt] at (t) {$p_t$};
      \node[lab] at (0,-0.30) {(a)};
    \end{tikzpicture}
  \end{minipage}\hfill
  \begin{minipage}[b]{0.48\linewidth}
    \centering
    \begin{tikzpicture}[scale=3.1]
      \path (-1.04,-0.40) rectangle (1.04,0.94);
      \coordinate (s) at (-0.94,0);
      \coordinate (leftInner) at (-0.72,0.20);
      \coordinate (a) at (-0.36,0.72);
      \coordinate (b) at (0.38,0.72);
      \coordinate (rightInner) at (0.73,0.21);
      \coordinate (t) at (0.95,0);

      \fill[pocket] (s)--(leftInner)--(a)--(b)--(rightInner)--(t)--cycle;
      \draw[old] (s)--(leftInner)--(a)--(b)--(rightInner)--(t);
      \draw[base] (s)--(t);
      \foreach \p in {s,leftInner,a,b,rightInner,t}
        \node[vtx] at (\p) {};
      \node[lab,below=2pt] at (s) {$p_s$};
      \node[lab,above=2pt] at (a) {$p_c$};
      \node[lab,above=2pt] at (b) {$p_{c+1}$};
      \node[lab,below=2pt] at (t) {$p_t$};
      \node[lab] at (0,-0.30) {(b)};
    \end{tikzpicture}
  \end{minipage}
  \caption{A proper one-chain (a) and a two-chain (b), with dashed closing segments.}
  \label{fig:facial-chains}
\end{figure}

\Cref{fig:facial-chains} illustrates both types of chain.
A pocket is \emph{empty} if its interior contains neither an
input point nor a portion of an old edge. Each block in the
partition is a proper one-chain, a two-chain, or a \emph{trivial
block} consisting of a single old edge with an empty pocket.

\FloatBarrier

\subsection{The Selection Algorithm}
We now partition each nontriangular facial walk into blocks,
each consisting of a single old edge or a one- or two-chain.
The chain blocks specify the pockets to be triangulated.
Their selection must ensure that the pocket interiors are
pairwise disjoint and contain no input points or old-edge interiors. 
Furthermore, to control the lengths of the inserted chords,
we impose bounds on the bases of their one-sided constituents.
These bounds also determine which convex ears are active and
where the selection scan starts and stops. 
We describe these tests and the scan, 
then state the resulting guarantees.
In geometric arguments, $a$ also denotes its vertex $p_a$.
See \Cref{app:pockets} for the geometric properties and proofs.

The cap tests bound the base lengths of one-sided chains. 
In \Cref{lem:short-vis} we show that when an occurrence $v$ sees a point $z$
of a nonincident old edge $xy$ through a nontriangular face, with $|vz|<\delta R$,
then $C(v,x,y)$ must be a proper one-sided chain. 
In particular, since $|zy| < |xy|$, we find that
\[
  |vy|\le |vz|+|zy| < \delta R+|xy|.
\]
This motivates us to pursue such caps during our selection
as tests for left and right one-sided chains on a
periodically indexed facial walk $W=(p_0,\ldots,p_{m-1})$.
\begin{align*}
 \operatorname{LeftCap}(s,a)  &\iff \operatorname{Proper}_R(s,a,a+1)\ \text{and}\ |p_{s}p_{a+1}|\le\delta R+ |p_{a}p_{a+1}|,\\ 
 \operatorname{RightCap}(a,t) &\iff \operatorname{Proper}_R(a-1,a,t)\ \text{and}\ |p_{a-1}p_{t}|\le\delta R+ |p_{a-1}p_{a}|.
\end{align*}
These are the \emph{left cap} and \emph{right cap}.
The edge $xy$ in the base bound is $p_ap_{a+1}$ for a left one-sided chain and
$p_{a-1}p_a$ for a right one-sided chain. Its actual length will
enter the bounds on inserted edge lengths. A one-sided chain is
\emph{capped} if its directional cap inequality holds.
A convex occurrence $a$ is \emph{active} if
\[
 |p_{a-1}p_{a+1}|
 \le \delta R+\max\{|p_{a-1}p_{a}|, |p_{a}p_{a+1}|\}.
\]
\Cref{lem:ears} shows that a convex occurrence is active
precisely when its ear satisfies at least one cap. 
All other occurrences are inactive.

We now show how to partition each facial walk $W=(p_0,\ldots,p_{m-1})$ into blocks, 
starting each new block at the last occurrence of the previous block.
We describe the partitioning procedure below and defer its
pseudocode to \Cref{alg:pocket-selection} in \Cref{sec:pocket-selection-proofs}.
A block record $([s,t],C)$ covers the consecutive old edge sides $p_sp_{s+1},\ldots,p_{t-1}p_t$. 
The list $C$ records zero, one, or two centers for a trivial block, a one-chain, or a two-chain, respectively.

First suppose that the walk contains both active and inactive
occurrences. Choose an inactive occurrence $0$ followed by an
active occurrence $1$, and start at $s=0$.
Let $i>s$ be the next convex occurrence.
We accept the initial one-chain $C(s,i,i+1)$ when
\begin{equation}
	\operatorname{Start}(s,i)
	\iff \operatorname{LeftCap}(s,i)
	\ \text{or}\
	\bigl(s=i-1 \text{ and } i\text{ is active}\bigr).
	\label{eq:ps-start}
\end{equation}
Thus a candidate longer than an ear needs its left cap,
whereas an ear may use either cap.
If this test fails, declare the old edge $p_sp_{s+1}$ a
trivial block and restart at $s+1$.
For an accepted candidate with $i<m$, set $t=i+1$ and
consider subsequent occurrences one at a time.

\begin{figure}[!htbp]
  \centering
  \begingroup
  \newcommand{\psselectionpanel}[2]{%
    \begin{tikzpicture}[
      scale=0.90,
      old/.style={line width=0.9pt,black},
      base/.style={line width=0.9pt,blue!70!black,dashed},
      tested/.style={line width=1.0pt,teal!75!black},
      reject/.style={line width=1.0pt,red!75!black},
      vtx/.style={circle,fill=black,inner sep=0pt,
                  minimum size=3.6pt},
      lab/.style={font=\footnotesize,inner sep=1pt}
    ]
      \path (-0.36,-0.72) rectangle (4.66,1.91);

      \coordinate (s) at (0,0);
      \coordinate (l) at (0.50,0.40);
      \coordinate (i) at (1.00,1.40);
      \coordinate (j) at (2.60,1.40);
      \coordinate (r) at (3.15,0.85);
      \coordinate (t) at (3.55,0.45);
      \coordinate (q) at (4.30,0);

      \ifnum#1=1
        \fill[blue!9] (s)--(l)--(i)--(j)--cycle;
      \else
        \fill[blue!9] (s)--(l)--(i)--(j)--(r)--(t)--cycle;
      \fi

      \draw[old] (s)--(l)--(i)--(j)--(r)--(t)--(q);
      \draw[tested,line width=1.3pt] (i)--(j);

      \ifnum#1=1
        \draw[base] (s)--(j);
      \else
        \draw[base] (s)--(t);
      \fi

      \ifnum#1=2
        \draw[tested] (i)--(t);
      \fi
      \ifnum#1=3
        \draw[reject] (i)--(q);
      \fi

      \foreach \v in {s,l,i,j,r,t,q}
        \node[vtx] at (\v) {};
      \node[lab,below=1pt] at (s) {$p_s$};
      \node[lab,above=2pt] at (i) {$p_i$};
      \node[lab,above=2pt] at (j) {$p_{i+1}$};

      \ifnum#1>1
        \node[lab,above right=2pt] at (t) {$p_t$};
      \fi
      \ifnum#1=3
        \node[lab,below=1pt,red!75!black]
          at (q) {$p_{t+1}$};
        \node[red!75!black,above=4pt] at (q) {$\times$};
      \fi

      \node[lab] at (2.15,-0.52) {(#2)};
    \end{tikzpicture}%
  }

  \begin{minipage}[b]{0.325\linewidth}
    \centering\psselectionpanel{1}{a}
  \end{minipage}\hfill
  \begin{minipage}[b]{0.325\linewidth}
    \centering\psselectionpanel{2}{b}
  \end{minipage}\hfill
  \begin{minipage}[b]{0.325\linewidth}
    \centering\psselectionpanel{3}{c}
  \end{minipage}
  \endgroup

  \caption{The right-cap test when $i+1$ is convex.
  Blue dashed segments show the base of the
  selected block. The green segment $p_i p_t$ satisfies the cap
  inequality, whereas the red segment $p_i p_{t+1}$ violates it.
  The one-sided candidates are proper and both tested occurrences
  are inactive, so the scan accepts $t$ and rejects $t+1$.}
  \label{fig:ps-selection-scan}
\end{figure}
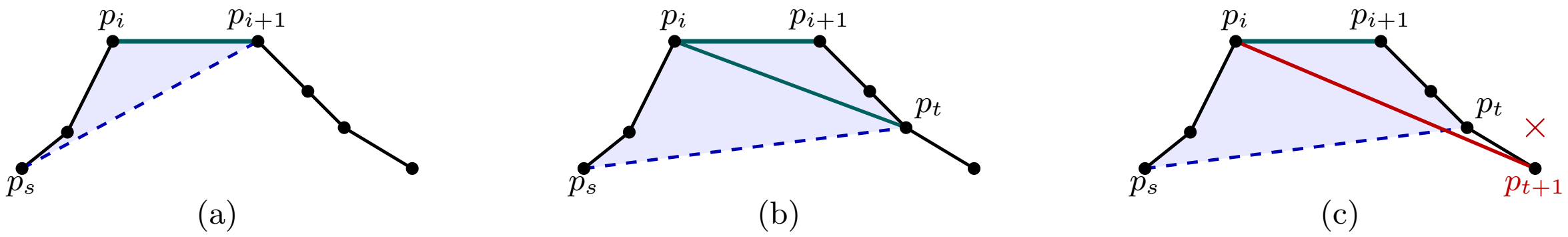

If $i+1$ is reflex, test $\operatorname{RightCap}(i,t+1)$
to extend the one-chain centered at $C= \{i\}$.
If $i+1$ is convex, test $\operatorname{RightCap}(i+1,t+1)$;
a successful extension then produces a two-chain with
centers $C= \{i,i+1\}$.
In either case, accept the extension only if the new
endpoint is inactive and the right-cap test holds.
After accepting it, advance $t$ by one and continue,
unless the accepted occurrence is convex, in which case
stop immediately.
A failed test stops the scan before the tested occurrence.
Finalize the block $[s,t]$ and restart at $s=t$.
If no extension succeeds, retain the initial one-chain $C(s,i,i+1)$.
See \Cref{fig:ps-selection-scan} for convex $i+1$.

Lifted indices handle the cyclic join.
If an initial candidate passes the start test with $i\ge m$,
merge the remaining tail with the first block instead of
extending the candidate.
Specifically, if the first block is $[0,J]$, replace it by
$[s,m+J]$, retaining its centers with indices increased by
$m$, and terminate.
Otherwise, the scan terminates when $s=m$.

There are two remaining cases in which we cannot choose a suitable starting point.
Either all occurrences are active or all are inactive.
If no occurrence is active, simply take every old edge as a trivial block.
If every occurrence is active, choose $0$ so that
$p_0p_1$ is a longest old edge and pair successive edges
into ears $[0,2],[2,4],\ldots$.
For odd $m$, combine the last unpaired edge with the first
ear, replacing $[m-1,m]$ and $[0,2]$ by the two-chain
$[m-1,m+2]$ with centers $m,m+1$.

\subsection{Guarantees of the Selection}
The selected blocks specify the pockets to be triangulated when
augmenting $A$. We first verify that the selected chains are proper
and retain the cap conditions needed for the length bounds in
\cref{sec:triangle}. We then prove that their pocket interiors
contain no input points or old edges and are pairwise disjoint,
so the triangulations can be inserted without crossings.
The selection also restricts how short input segments intersect
the faces left untriangulated. Each connected portion of such
a segment inside a remaining nontriangular face must be bounded
by proper crossings of two consecutive sides at a convex
occurrence. This restriction will give the edge-count bound
in \cref{sec:corner-cut-reduction}.

\begin{lemma}[Validity and geometry of the selected blocks]
\label{lem:ps-valid}
The algorithm returns a cyclic partition of each nontriangular facial
walk into trivial blocks and proper one- or two-chains. In every
selected two-chain, at least one constituent satisfies its directional
cap, and the other is capped or is an active ear. If its endpoints
are $u,v$ and its centers are $a,b$, its pocket lies in the convex
quadrilateral $uabv$, with left and right constituent pockets in
triangles $uab$ and $abv$, respectively. Every point in a selected
pocket is within $\delta R$ of a chain edge.
\end{lemma}

\begin{lemma}[Empty, compatible pockets]
\label{thm:ps-empty}
The interior of each selected pocket contains no input vertex and
meets no old edge. The pockets have pairwise disjoint interiors and
noncrossing bases, so they can be triangulated simultaneously.
\end{lemma}

\begin{figure}[!b]
	\centering
	\begin{tikzpicture}[
		scale=1.35,
		old/.style={line width=1pt,black},
		base/.style={
			line width=1pt,blue!70!black,densely dashed
		},
    base_red/.style={
			line width=1pt,red!70!black,densely dashed
		},
		vtx/.style={
			circle,fill=black,inner sep=0pt,minimum size=3.6pt
		},
		lab/.style={font=\small,inner sep=1pt}
		]
		\coordinate (u1) at (0.536,1.936);
		\coordinate (l1) at (0.749,2.318);
		\coordinate (c1) at (0.791,3.209);
		\coordinate (r1) at (1.656,3.277);
		\coordinate (v1) at (2.047,3.481);
		
		\coordinate (n) at (2.850,2.650);
		\coordinate (t) at (3.600,3.550);
		
		\coordinate (u2) at (4.483,3.095);
		\coordinate (l2) at (4.794,2.996);
		\coordinate (a) at (5.488,2.939);
		\coordinate (b) at (5.895,2.234);
		\coordinate (r2) at (5.602,1.620);
		\coordinate (v2) at (5.523,1.295);
		
		\coordinate (w) at (4.980,1.020);
		\coordinate (d1) at (4.800,0.400);
		\coordinate (d2) at (3.850,0.900);
		\coordinate (d3) at (2.900,0.250);
		\coordinate (d4) at (1.720,0.100);
		\coordinate (d5) at (0.600,0.250);
		\coordinate (d6) at (0.000,1.050);
		
		\fill[gray!16]
		(u1)--(v1)--(n)--(u2)--(v2)--
		(d2)--(d3)--(d4)--cycle;
		
		\fill[blue!12]
		(u1)--(l1)--(c1)--(r1)--(v1)--cycle;
		\fill[red!10]
		(u2)--(l2)--(a)--(b)--(r2)--(v2)--cycle;
		\fill[red!12]
		(d4)--(d5)--(d6)--(u1)--cycle;
		\fill[blue!12]
		(v2)--(w)--(d1)--(d2)--cycle;
    \fill[blue!12]
    (n)--(t)--(u2)--cycle;
		
		\draw[base]
		(u1)--(v1)
		(v2)--(d2)
    (n)--(u2);

    \draw[base_red]
		(u2)--(v2)
		(d4)--(u1);

		\draw[old]
		(u1)--(l1)--(c1)--(r1)--(v1)--(n)--(t)--
		(u2)--(l2)--(a)--(b)--(r2)--(v2)--(w)--
		(d1)--(d2)--(d3)--(d4)--(d5)--(d6)--cycle;
		
		\foreach \p in {u1,l1,c1,r1,v1,n,t,u2,l2,a,b,r2,v2,w,d1,d2,d3,d4,d5,d6}
		\node[vtx] at (\p) {};
		
		\node[lab,text=blue!70!black]
		at (1.14,2.87) {$Q_1$};
		\node[lab,text=red!65!black]
		at (5.27,2.30) {$Q_3$};
		\node[lab,text=red!70!black]
		at (0.76,0.95) {$Q_5$};
		\node[lab,text=blue!70!black]
		at (4.66,0.86) {$Q_4$};
		\node[lab,text=blue!70!black]
		at (3.66,3.15) {$Q_2$};
		\node[lab] at (2.8,1.5) {$f'$};
	\end{tikzpicture}
	\caption{Selected pockets and the residual region (gray).
			The pockets $Q_1,Q_2,Q_4$ are one-chains, while $Q_3, Q_5$ are two-chains.
			Dashed segments mark the bases.}
	\label{fig:ps-residual-face}
\end{figure}
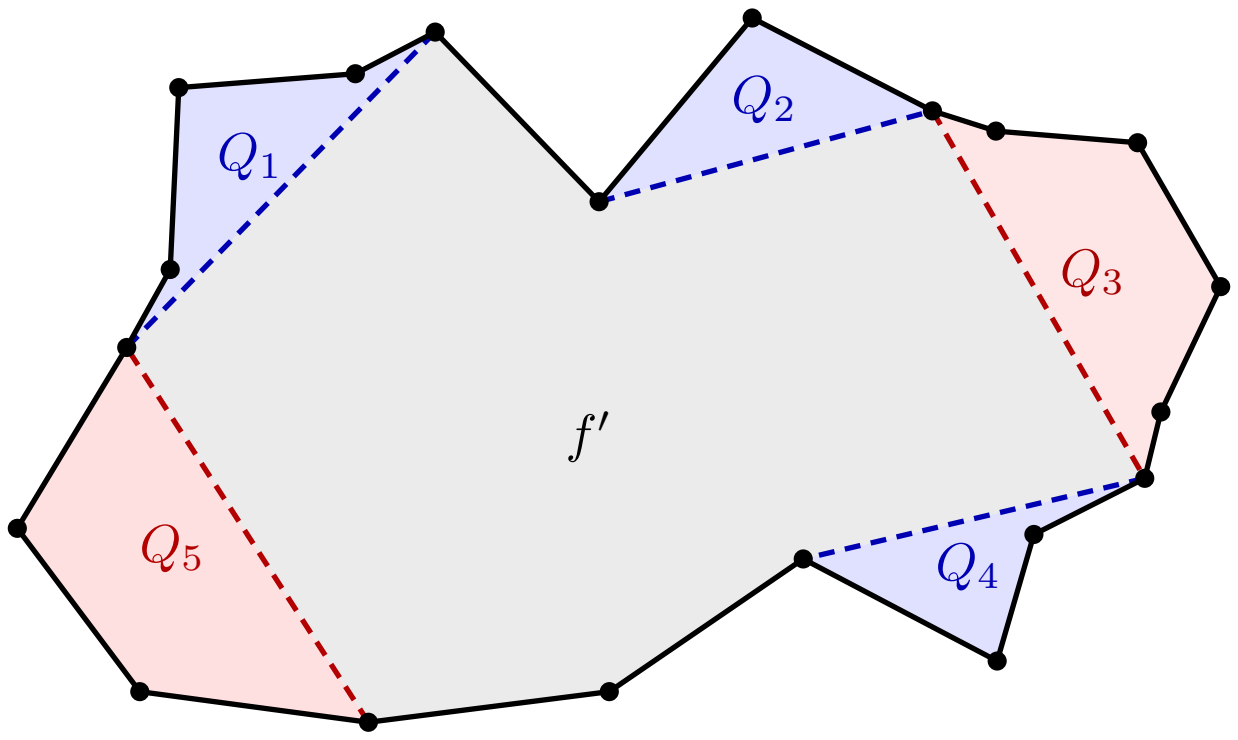

Fix any triangulation of each selected pocket using its boundary vertices,
and let $X$ be the union of these triangulations with $A$.
In \Cref{sec:triangle}, we show explicitly how to triangulate each pocket to meet the cost bound.
For the argument here, any triangulation works.

Each old face either becomes a union of triangles or has a single \emph{residual face}.
The boundary walk of a residual face replaces each nontrivial block by its base and retains the old edges of trivial blocks,
as illustrated in \Cref{fig:ps-residual-face}.

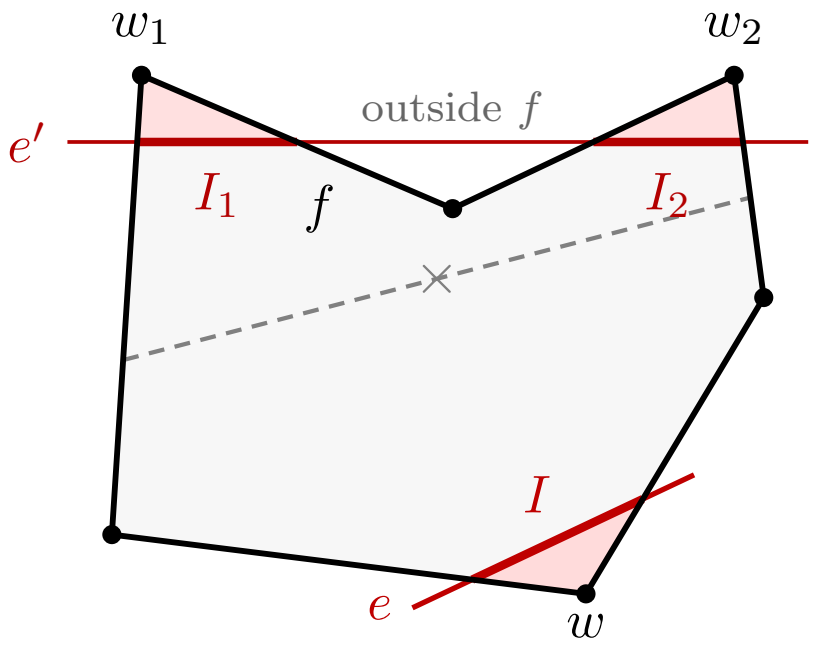
\begin{figure}[!ht]
  \centering
  \begin{tikzpicture}[
    scale=0.98,
    old/.style={line width=1.1pt,black},
    new/.style={line width=0.7pt,red!70!black},
    comp/.style={line width=1.0pt,red!75!black},
    vtx/.style={circle,fill=black,inner sep=0pt,
                minimum size=3.6pt},
    lab/.style={font=\small}
  ]
    \coordinate (A) at (0,0);
    \coordinate (B) at (3.2,-0.4);
    \coordinate (C) at (4.4,1.6);
    \coordinate (D) at (4.2,3.1);
    \coordinate (E) at (2.3,2.2);
    \coordinate (F) at (0.2,3.1);
    \fill[gray!6] (A)--(B)--(C)--(D)--(E)--(F)--cycle;

    \coordinate (P) at ($(A)!0.76!(B)$);
    \coordinate (Q) at ($(B)!0.32!(C)$);
    \fill[red!14] (P)--(B)--(Q)--cycle;
    \draw[comp] ($(P)!-0.35!(Q)$)--($(P)!1.3!(Q)$);
    \draw[comp,line width=1.6pt] (P)--(Q);

    \coordinate (L0) at ($(A)!{2.65/3.1}!(F)$);
    \coordinate (L1) at ($(F)!0.5!(E)$);
    \coordinate (R0) at ($(E)!0.5!(D)$);
    \coordinate (R1) at ($(C)!0.7!(D)$);
    \fill[red!12] (L0)--(F)--(L1)--cycle;
    \fill[red!12] (R0)--(D)--(R1)--cycle;
    \draw[new] (-0.3,2.65)--(4.7,2.65);
    \draw[new,line width=1.6pt] (L0)--(L1) (R0)--(R1);

    \coordinate (X1) at ($(F)!0.62!(A)$);
    \coordinate (X2) at ($(C)!0.45!(D)$);
    \draw[gray,densely dashed,line width=0.8pt] (X1)--(X2);
    \node[gray,font=\normalsize] at ($(X1)!0.5!(X2)$) {$\times$};

    \draw[old] (A)--(B)--(C)--(D)--(E)--(F)--cycle;
    \foreach \p in {A,B,C,D,E,F} \node[vtx] at (\p) {};
    \node[lab,below] at (B) {$w$};
    \node[lab,above=2pt] at (F) {$w_1$};
    \node[lab,above=2pt] at (D) {$w_2$};
    \node[lab,left,red!75!black]
      at ($(P)!-0.35!(Q)$) {$e$};
    \node[lab,above left,red!75!black]
      at ($(P)!0.58!(Q)$) {$I$};
    \node[lab,left,red!70!black] at (-0.3,2.65) {$e'$};
    \node[lab,below=2pt,red!70!black]
      at ($(L0)!0.5!(L1)$) {$I_1$};
    \node[lab,below=2pt,red!70!black]
      at ($(R0)!0.5!(R1)$) {$I_2$};
    \node[font=\scriptsize,text=black!60]
      at (2.3,2.86) {outside $f$};
    \node[lab] at (1.4,2.2) {$f$};
  \end{tikzpicture}
  \caption{$e$ forms a corner cut $I$ at $w$
  while $e'$ forms two corner cuts $I_1$ and
  $I_2$ at $w_1$ and $w_2$. }
  \label{fig:corner-cut-condition}
\end{figure}

\begin{definition}[Corner cut]
	\label{def:corner-cut}
	Let $e$ be an input segment and $f$ an open face of $X$.
	A nonempty connected component $I$ of $e\cap f$ is a
	\emph{corner cut} if, at its two ends, $e$ properly crosses
	the two sides of one convex corner occurrence of $f$ (\cref{fig:corner-cut-condition}).
\end{definition}

\begin{lemma}[Corner cuts]
	\label{prop:ps-corners}
	Every input segment of length strictly less than $\delta R$
	meets each nontriangular residual face of $X$ only in corner cuts. 
\end{lemma}
The proofs of \cref{lem:ps-valid,thm:ps-empty,prop:ps-corners}
are given in \cref{sec:pocket-selection-proofs}.
We may now start proving the desired properties of \Cref{lem:augmentation-framework}.

\section{The Edge-Count Bound}
\label{sec:corner-cut-reduction}
In this section, we prove property~(ii) of \Cref{lem:augmentation-framework} using \Cref{prop:ps-corners}.
By \Cref{lem:connected-reduction}, we may assume that $A$ is connected.
Since $X$ contains $A$, it is connected as well, and \Cref{thm:ps-empty} ensures that it is plane.

For a plane multigraph $G$, let $c(G)$ count its connected components, including isolated vertices.
For each face $f$, including the unbounded face, let $s_G(f)$ count the edge-side occurrences on all its boundary components.
A bridge contributes twice and an isolated vertex contributes zero.

\begin{lemma}[Edge-count]
	\label{lem:corner-cut-reduction}
	For every plane graph $F\subseteq D_{<\delta R}$, we have $|E(X)|\geq |E(F)|$.
\end{lemma}

\begin{proof}
	Fix a plane graph $F\subseteq D_{<\delta R}$.
	If $|E(F)|\leq 1$, the conclusion is immediate because $X$ is connected and $n\geq 3$.
	Hence assume $|E(F)|\geq 2$.
	By \Cref{prop:ps-corners}, every edge of $F$ meets each nontriangular face of $X$ only in corner cuts.
	We augment $F$ to an auxiliary plane multigraph whose
	edges may be curved and parallel, but which has no loops
	and retains the vertex set $P$.
	We need the following property.
	\begin{claim}
		\label{clm:corner-cut-auxiliary}
		There exists a loopless plane multigraph $M$ on $P$
		containing $F$ as an embedded subgraph, with a distinct
		face $h(f)$ assigned to every nontriangular face $f$ of $X$,
		such that
		\[
		s_M(h(f))\geq s_X(f).
		\]
	\end{claim}

	\begin{claimproof}[Proof sketch.]
		The cuts in \cref{fig:corner-cut-marked-faces} (a) leave a piece of every
		boundary side of $f$. In~(b), we copy these pieces and attach them
		at cut corners to temporary vertices beside the red edges. Contracting the
		dashed paths toward $h_1$ and $h_2$ gives the marked face $h(f)$ in~(c).
		Each copied side survives on its boundary, so $s_M(h(f))=s_X(f)$.
		The proof is in \cref{sec:edge-count-proof}.
	\end{claimproof}
	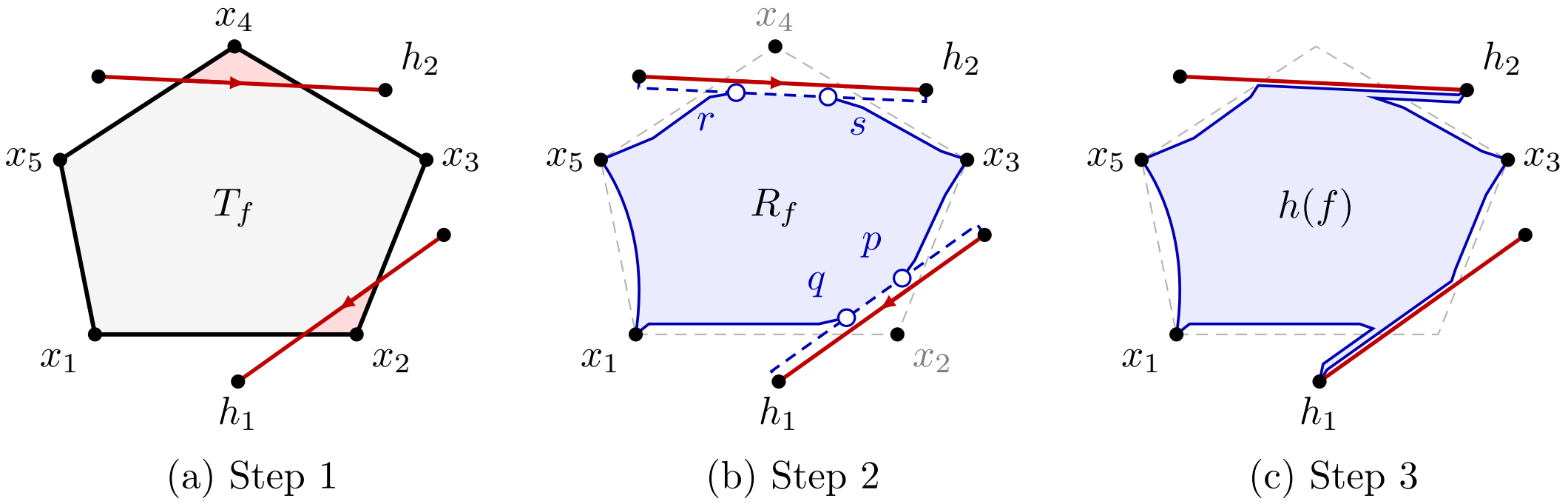
\begin{figure}[!htbp]
		\centering
		\begin{tikzpicture}[
			scale=0.78,
			old/.style={line width=1.1pt,black},
			new/.style={line width=0.7pt,blue!70!black},
			comp/.style={line width=1.0pt,red!75!black},
			aux/.style={line width=0.7pt,densely dashed,blue!70!black},
			vtx/.style={circle,fill=black,inner sep=0pt,minimum size=3.6pt},
			avtx/.style={circle,draw=blue!70!black,fill=white,
				line width=0.6pt,inner sep=0pt,minimum size=4.2pt},
			lab/.style={font=\small}
			]
			\begin{scope}
				\path (-0.85,-1.95) rectangle (4.55,3.90);
				\coordinate (V1) at (0,0); \coordinate (V2) at (3,0); \coordinate (V3) at (3.8,2);
				\coordinate (V4) at (1.6,3.3); \coordinate (V5) at (-0.4,2);
				\coordinate (h1) at (1.64,-0.54); \coordinate (t1) at (4.0,1.14);
				\coordinate (P1) at (2.4,0); \coordinate (Q1) at (3.24,0.6);
				\coordinate (t2) at (0.04,2.955); \coordinate (h2) at (3.33,2.80);
				\coordinate (P2) at (1.0,2.91); \coordinate (Q2) at (2.37,2.845);
				\fill[gray!8] (V1)--(P1)--(Q1)--(V3)--(Q2)--(P2)--(V5)--cycle;
				\fill[red!14] (P1)--(V2)--(Q1)--cycle;
				\fill[red!14] (P2)--(V4)--(Q2)--cycle;
				\draw[old] (V1)--(V2)--(V3)--(V4)--(V5)--cycle;
				\draw[comp] (t1)--(h1); \draw[comp] (t2)--(h2);
				\draw[comp,-{Latex[length=1.6mm]}] (Q1)--($(Q1)!0.55!(P1)$);
				\draw[comp,-{Latex[length=1.6mm]}] (P2)--($(P2)!0.55!(Q2)$);
				\foreach \p in {V1,V2,V3,V4,V5,h1,t1,t2,h2} \node[vtx] at (\p) {};
				\node[lab,below left] at (V1) {$x_1$}; \node[lab,below right] at (V2) {$x_2$};
				\node[lab,right] at (V3) {$x_3$}; \node[lab,above] at (V4) {$x_4$};
				\node[lab,left] at (V5) {$x_5$};
				\node[lab,below] at (h1) {$h_1$}; \node[lab,above right] at (h2) {$h_2$};
				\node[font=\small] at (1.6,1.45) {$T_f$};
				\node[font=\small] at (1.8,-1.65) {(a) Step 1};
			\end{scope}
			\begin{scope}[xshift=6.2cm]
				\path (-0.85,-1.95) rectangle (4.55,3.90);
				\coordinate (V1) at (0,0);
				\coordinate (V2) at (3,0);
				\coordinate (V3) at (3.8,2);
				\coordinate (V4) at (1.6,3.3);
				\coordinate (V5) at (-0.4,2);
				\coordinate (h1) at (1.64,-0.54);
				\coordinate (t1) at (4.0,1.14);
				\coordinate (h2) at (3.33,2.80);
				\coordinate (t2) at (0.04,2.955);
				\coordinate (P1) at (2.4,0);
				\coordinate (Q1) at (3.24,0.6);
				\coordinate (P2) at (1.0,2.91);
				\coordinate (Q2) at (2.37,2.845);
				\coordinate (s1) at (-0.084,0.118);
				\coordinate (s2) at (-0.0062,-0.1316);
				\coordinate (p) at ($(t1)!0.365!(h1)+(s1)$);
				\coordinate (q) at ($(t1)!0.635!(h1)+(s1)$);
				\coordinate (r) at ($(t2)!0.34!(h2)+(s2)$);
				\coordinate (s) at ($(t2)!0.66!(h2)+(s2)$);
				\draw[gray!60,densely dashed]
				(V1)--(V2)--(V3)--(V4)--(V5)--cycle;
				\fill[blue!8]
				(V1) .. controls (0.12,0.8) and (-0.05,1.5) .. (V5)
				--(0.2,2.25)--(0.85,2.72)--(r)--(s)
				--(2.6,2.6)--(3.5,2.1)--(V3)
				--(3.55,1.6)--(3.2,0.85)--(p)--(q)
				--(2.1,0.12)--(0.15,0.12)--cycle;
				\draw[comp] (t1)--(h1);
				\draw[comp] (t2)--(h2);
				\draw[comp,-{Latex[length=1.6mm]}]
				(Q1)--($(Q1)!0.55!(P1)$);
				\draw[comp,-{Latex[length=1.6mm]}]
				(P2)--($(P2)!0.55!(Q2)$);
				\draw[aux]
				(t1)--($(t1)+(s1)$)--(p)--(q)--($(h1)+(s1)$)--(h1);
				\draw[aux]
				(t2)--($(t2)+(s2)$)--(r)--(s)--($(h2)+(s2)$)--(h2);
				\draw[new]
				(V1) .. controls (0.12,0.8) and (-0.05,1.5) .. (V5);
				\draw[new] (V5)--(0.2,2.25)--(0.85,2.72)--(r);
				\draw[new] (s)--(2.6,2.6)--(3.5,2.1)--(V3);
				\draw[new] (V3)--(3.55,1.6)--(3.2,0.85)--(p);
				\draw[new] (q)--(2.1,0.12)--(0.15,0.12)--(V1);
				\foreach \z in {V1,V2,V3,V4,V5,h1,t1,t2,h2}
				\node[vtx] at (\z) {};
				\foreach \z in {p,q,r,s}
				\node[avtx] at (\z) {};
				\node[lab,below left] at (V1) {$x_1$};
				\node[lab,gray,below right] at (V2) {$x_2$};
				\node[lab,right] at (V3) {$x_3$};
				\node[lab,gray,above] at (V4) {$x_4$};
				\node[lab,left] at (V5) {$x_5$};
				\node[lab,below] at (h1) {$h_1$};
				\node[lab,above right] at (h2) {$h_2$};
				\node[lab,blue!70!black,above left=2pt] at (p) {$p$};
				\node[lab,blue!70!black,above left=2pt] at (q) {$q$};
				\node[lab,blue!70!black,below left=2pt] at (r) {$r$};
				\node[lab,blue!70!black,below right=2pt] at (s) {$s$};
				\node[lab] at (1.6,1.45) {$R_f$};
				\node[lab] at (1.8,-1.65) {(b) Step 2};
			\end{scope}
			\begin{scope}[xshift=12.4cm]
				\path (-0.85,-1.95) rectangle (4.55,3.90);
				\coordinate (V1) at (0,0); \coordinate (V2) at (3,0); \coordinate (V3) at (3.8,2);
				\coordinate (V4) at (1.6,3.3); \coordinate (V5) at (-0.4,2);
				\coordinate (h1) at (1.64,-0.54); \coordinate (t1) at (4.0,1.14);
				\coordinate (t2) at (0.04,2.955); \coordinate (h2) at (3.33,2.80);
				\draw[gray!60,densely dashed] (V1)--(V2)--(V3)--(V4)--(V5)--cycle;
				\fill[blue!8]
				(V1) .. controls (0.12,0.8) and (-0.05,1.5) .. (V5)
				-- (0.2,2.25) -- (0.85,2.72) -- (0.936,2.853) -- (3.233,2.745) -- (h2)
				-- (3.24,2.66) -- (2.28,2.709) -- (2.6,2.6) -- (3.5,2.1) -- (V3)
				-- (3.55,1.6) -- (3.2,0.75) -- (3.154,0.611) -- (1.727,-0.404) -- (h1)
				-- (1.681,-0.339) -- (2.252,0.067) -- (2.1,0.12) -- (0.15,0.12) -- cycle;
				\draw[new] (V1) .. controls (0.12,0.8) and (-0.05,1.5) .. (V5);
				\draw[new] (V5) -- (0.2,2.25) -- (0.85,2.72) -- (0.936,2.853) -- (3.233,2.745) -- (h2);
				\draw[new] (h2) -- (3.24,2.66) -- (2.28,2.709) -- (2.6,2.6) -- (3.5,2.1) -- (V3);
				\draw[new] (V3) -- (3.55,1.6) -- (3.2,0.75) -- (3.154,0.611) -- (1.727,-0.404) -- (h1);
				\draw[new] (h1) -- (1.681,-0.339) -- (2.252,0.067) -- (2.1,0.12) -- (0.15,0.12) -- (V1);
				\draw[comp] (t1)--(h1); \draw[comp] (t2)--(h2);
				\foreach \p in {V1,V3,V5,h1,t1,t2,h2} \node[vtx] at (\p) {};
				\node[lab,below left] at (V1) {$x_1$}; \node[lab,right] at (V3) {$x_3$};
				\node[lab,left] at (V5) {$x_5$};
				\node[lab,below] at (h1) {$h_1$}; \node[lab,above right] at (h2) {$h_2$};
				\node[font=\small] at (1.6,1.45) {$h(f)$};
				\node[font=\small] at (1.8,-1.65) {(c) Step 3};
			\end{scope}
		\end{tikzpicture}
		\caption{Three stages of the auxiliary construction.
			Hollow circles $p,q,r,s$ in~(b) mark temporary vertices, and dashed blue curves are auxiliary copies of $F$-edges.
			Red segments are $F$-edges and solid blue curves are copied sides.
			Panel~(c) shows only the marked boundary and the cutting $F$-edges.}
		\label{fig:corner-cut-marked-faces}
	\end{figure}
	We now complete the proof using the claim.
	Define
	\[
	g(s)=\max\{s-3,0\},
	\qquad
	\Phi(G)=3c(G)+\sum_{f\in\mathcal F(G)}g(s_G(f)).
	\]
	Adding a noncrossing edge with distinct endpoints cannot increase $\Phi$.
	If the edge joins different components, the component count decreases by one and the signature of the containing face increases by two.
	Since $g(s+2)-g(s)\leq 2$, the potential decreases.
	Otherwise, the edge splits a face of signature $s$ into faces with signatures $a,b\geq 2$ and $a+b=s+2$. Thus
	\[
	g(a)+g(b)\leq g(a+b-2)=g(s),
	\]
	so the potential again does not increase.
	For a simple plane graph $G$ on $n$ vertices with at least two edges, every face has signature at least three.
	Euler's formula and the sum of face signatures,
	\[
	n-|E(G)|+|\mathcal F(G)|=1+c(G),
	\qquad
	\sum_{f\in\mathcal F(G)}s_G(f)=2|E(G)|,
	\]
	therefore give
	\[
	\Phi(G)=3n-3-|E(G)|.
	\]
	Take $M$ from \cref{clm:corner-cut-auxiliary}.
	Since $M$ is obtained by adding edges to $F$, potential monotonicity gives $\Phi(F)\geq\Phi(M)$.
	The marked faces are distinct, their signatures dominate those of the corresponding $X$-faces, and $c(M)\geq 1$.
	Consequently,
	\[
	\begin{aligned}
		3n-3-|E(F)|&=\Phi(F)\geq\Phi(M)\\
		&\geq 3+\sum_{\substack{f\in\mathcal F(X)\\s_X(f)\geq 4}}
		\bigl(s_X(f)-3\bigr)
		=\Phi(X)=3n-3-|E(X)|.
	\end{aligned}
	\]
	The penultimate equality uses the connectedness of $X$.
	Rearranging yields $|E(F)|\leq |E(X)|$.
\end{proof}

\section{Triangulating the Selected Pockets}
\label{sec:triangle}
We now choose triangulations of the selected pockets to establish
the individual length and average insertion-cost bounds,
properties~(i) and~(iii) of \Cref{lem:augmentation-framework}.
The pockets are empty and have disjoint interiors, so they can
be triangulated independently.

\begin{lemma}[Length and insertion-cost bounds]
	\label{lem:ps-triangulation}
	The selected pockets admit triangulations whose union with $A$
	is a plane graph $X$ satisfying
	\[
	A\subseteq X\subseteq D_{\lambda R},
	\qquad
	w\bigl(E(X)\setminus E(A)\bigr)
	\le \gamma R\,|E(X)\setminus E(A)|.
	\]
\end{lemma}
For a selected one-chain $Q$ with center $a$ and boundary
\[
(x_0=u,\ldots,x_\ell=a,y_1,\ldots,y_r=v),
\qquad \ell,r\ge1,
\]
draw a fan from $y_1$ to $x_0,\ldots,x_{\ell-1}$.
If $r>1$, complete the remaining polygon by a fan from $u$.
Including the base, the resulting triangulation is
\[
T(Q)=
\{y_1x_j\mid 0\le j<\ell\}
\cup
\{uy_k\mid 2\le k\le r\}.
\]

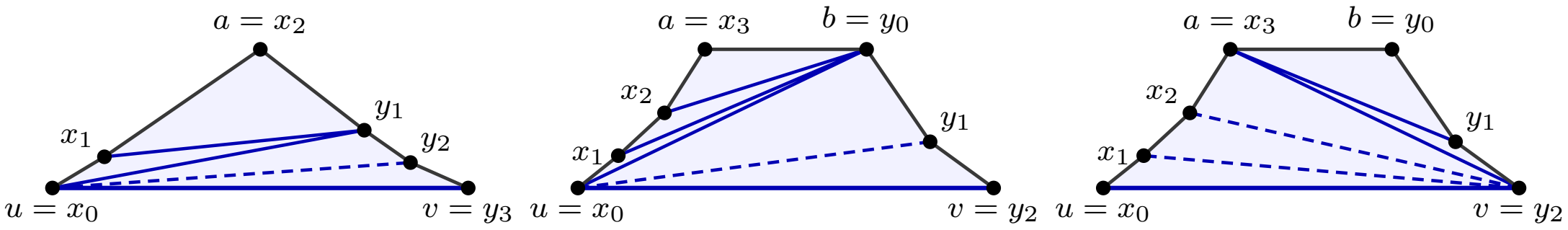
\begin{figure}[t]
	\centering
	\begin{tikzpicture}[
		scale=1.06,
		old/.style={black!78,line width=0.9pt},
		new/.style={blue!70!black,line width=0.85pt},
		base/.style={blue!70!black,line width=1.15pt},
		vtx/.style={circle,fill=black,inner sep=1.35pt},
		lab/.style={font=\scriptsize,inner sep=1pt}
		]
		\begin{scope}
			\coordinate (u)  at (-1.80,0);
			\coordinate (x1) at (-1.35,0.27);
			\coordinate (a)  at (0,1.20);
			\coordinate (y1) at (0.90,0.50);
			\coordinate (y2) at (1.30,0.22);
			\coordinate (v)  at (1.80,0);
			
			\fill[blue!5]
			(u)--(x1)--(a)--(y1)--(y2)--(v)--cycle;
			\draw[new] (y1)--(u) (y1)--(x1);
			\draw[new,densely dashed] (u)--(y2);
			\draw[base] (u)--(v);
			\draw[old] (u)--(x1)--(a)--(y1)--(y2)--(v);
			
			\foreach \p in {u,x1,a,y1,y2,v}
			\node[vtx] at (\p) {};
			\node[lab,below=3pt] at (u) {$u=x_0$};
			\node[lab,above left=2pt] at (x1) {$x_1$};
			\node[lab,above=3pt] at (a) {$a=x_2$};
			\node[lab,above right=2pt] at (y1) {$y_1$};
			\node[lab,above right=2pt] at (y2) {$y_2$};
			\node[lab,below=3pt] at (v) {$v=y_3$};
			\node[font=\small] at (0,-0.65) {(a) $T(Q)$};
		\end{scope}
		
		\foreach \offset/\choice in {4.55/0,9.10/1} {
			\begin{scope}[xshift=\offset cm]
				\coordinate (u)  at (-1.80,0);
				\coordinate (x1) at (-1.45,0.28);
				\coordinate (x2) at (-1.05,0.65);
				\coordinate (a)  at (-0.70,1.20);
				\coordinate (b)  at (0.70,1.20);
				\coordinate (y1) at (1.25,0.40);
				\coordinate (v)  at (1.80,0);
				
				\fill[blue!5]
				(u)--(x1)--(x2)--(a)--(b)--(y1)--(v)--cycle;
				\ifnum\choice=0
				\draw[new] (b)--(u) (b)--(x1) (b)--(x2);
				\draw[new,densely dashed] (u)--(y1);
				\node[font=\small] at (0,-0.65) {(b) $T_L(Q)$};
				\else
				\draw[new] (a)--(y1) (a)--(v);
				\draw[new,densely dashed] (v)--(x1) (v)--(x2);
				\node[font=\small] at (0,-0.65) {(c) $T_R(Q)$};
				\fi
				\draw[base] (u)--(v);
				\draw[old] (u)--(x1)--(x2)--(a)--(b)--(y1)--(v);
				
				\foreach \p in {u,x1,x2,a,b,y1,v}
				\node[vtx] at (\p) {};
				\node[lab,below=3pt] at (u) {$u=x_0$};
				\node[lab,left=2pt] at (x1) {$x_1$};
				\node[lab,above left=2pt] at (x2) {$x_2$};
				\node[lab,above=3pt] at (a) {$a=x_3$};
				\node[lab,above=3pt] at (b) {$b=y_0$};
				\node[lab,above right=2pt] at (y1) {$y_1$};
				\node[lab,below=3pt] at (v) {$v=y_2$};
			\end{scope}
		}
	\end{tikzpicture}
	\caption{The three pocket triangulations. 
		Black edges form the
		old boundary chain. Solid blue chords are support chords,
		dashed blue chords complete the triangulation from an outer
		endpoint, and the heavier blue segment is the base $uv$.
		Panels (b) and (c) show the same two-chain with the two
		choices of triangulation.}
	\label{fig:ps-pocket-fans}
\end{figure}

A selected two-chain $Q$ with centers $a,b$ and boundary
\[
(x_0=u,\ldots,x_\ell=a,y_0=b,y_1,\ldots,y_r=v),
\qquad \ell,r\ge1,
\]
offers two choices.
Triangulating from the left uses a fan from $b$, followed by
a fan from $u$; triangulating from the right uses a fan from
$a$, followed by a fan from $v$.
These give
\begin{align}
	T_L(Q)
	&=\{bx_j\mid 0\le j<\ell\}
	\cup\{uy_k\mid 1\le k\le r\},
	\label{eq:ps-fan-left}\\
	T_R(Q)
	&=\{ay_k\mid 1\le k\le r\}
	\cup\{vx_j\mid 0\le j<\ell\}.
	\label{eq:ps-fan-right}
\end{align}
In each construction, we call the chords in the first family
\emph{support chords}; the second family completes the
triangulation from an outer endpoint.
Both two-chain triangulations include the base $uv$ in their
second family.
\Cref{fig:ps-pocket-fans} illustrates these triangulations.

\begin{proof}[Proof of \Cref{lem:ps-triangulation}]
	Use $T(Q)$ for every selected one-chain.
	For each selected two-chain, choose $T_L(Q)$ when $\ell\ge r$
	and $T_R(Q)$ otherwise.
	These fans triangulate their pockets by
	\cref{lem:ps-pocket-fans}. By \cref{thm:ps-empty}, the pockets are
	empty and have disjoint interiors, 
	so the union of the triangulations
	with $A$ gives a plane augmentation $X$.
	We use the following bounds.
	
	\begin{claim}
		\label{clm:ps-two-chain-lengths}
		Every selected two-chain pocket $Q$ has diameter at most
		$\lambda R$.
		Moreover, every support chord in $T_L(Q)$ and $T_R(Q)$ has
		length at most $(1+\delta)R$.
	\end{claim}
	We now complete the proof using this claim, whose proof
	is deferred to \Cref{app:two-chain-lengths}.
	Every vertex of a one-chain lies within distance $R$ of its
	center, so every chord of $T(Q)$ has length at most $2R$.
	For a two-chain, the claim bounds every chord by $\lambda R$.
	Since $2\le\lambda$ and the old edges have length at most $R$,
	we obtain $X\subseteq D_{\lambda R}$.
	
	We next bound the insertion cost, counting each geometric edge
	only once.
	Emptiness and disjoint pocket interiors imply that only bases
	can already belong to $A$ or occur in more than one pocket
	triangulation.
	Omit bases already in $A$, and assign each remaining base to
	one pocket containing it.
	
	Every edge assigned to a one-chain has length at most
	$2R\le\gamma R$.
	For a two-chain, the claim bounds each support chord by
	$(1+\delta)R$, while every other chord has length at most
	$\lambda R$.
	The triangulation $T_L(Q)$ has $\ell$ support chords and $r$
	other chords, and $T_R(Q)$ reverses these counts.
	Our choice therefore makes support chords at least half
	of the chords.
	The base belongs to the second family, so omitting it
	preserves this property among the edges assigned to the pocket.
	Their average length is consequently at most
	$\frac{1+\delta+\lambda}{2}R=\gamma R$.
	Summing the contributions of all pockets gives 
	$w(E(X)\setminus E(A))
	\le \gamma R\,|E(X)\setminus E(A)|$ as required.
\end{proof}

\section{Derandomization and Running Time Analysis}
\label{sec:derandomization}

We now derandomize the bound in
Inequality~\eqref{ineq:random-phase-approximation}.
By Inequality~\eqref{ineq:bound-U}, the charge $U(u)$ is bounded by
\[
B(u):=\gamma\sum_{j=1}^N Q_u^+(\ell_j/\delta).
\]
The randomized analysis shows that the average of $B(u)$
over $u\in[0,1)$ is at most $\rho\,\mathrm{OPT}$.
We show that at most $\binom n2+1$ deterministic choices
of $u$ suffice to obtain the same guarantee.

We sample between consecutive potential changes in the
rounding indices.
Although the optimal edge lengths are unknown, each is an
input-pair distance, so considering all input pairs captures
every possible breakpoint.
For each unordered input pair $p,q$, write
\[
\frac{|pq|}{\delta}=\lambda^{j_{pq}+\beta_{pq}},
\qquad j_{pq}\in\mathbb Z,\quad \beta_{pq}\in[0,1).
\]
Sort the distinct values in
$\{0,1\}\cup\{\beta_{pq}\mid p,q\in P,\ p\ne q\}$ as
\[
0=\alpha_0<\alpha_1<\cdots<\alpha_M=1,
\qquad M\le\binom n2+1.
\]
For each interval $(\alpha_{r-1},\alpha_r)$, choose its midpoint
\[
\widehat u_r=\frac{\alpha_{r-1}+\alpha_r}{2},
\qquad 1\le r\le M.
\]
Run the algorithm at these phases and return the triangulation
with the smallest charge $U(\widehat u_r)$.
The following lemma shows that these choices preserve the
approximation guarantee.

\begin{lemma}[Deterministic phase selection]
	\label{lem:deterministic-phase-selection}
	The returned triangulation $T$ satisfies
	\[
	w(E(T))
	\le \frac{\gamma(\lambda-1)}{\delta\ln\lambda}\,
	\mathrm{OPT}
	=\rho\,\mathrm{OPT}.
	\]
\end{lemma}
The proof is given in \Cref{app:deterministic-phase-selection}.
We now prove \Cref{thm:main}.

\begin{proof}[Proof of \Cref{thm:main}]
Sections~\ref{sec:ps-selection}--\ref{sec:triangle} 
establish the three augmentation guarantees of \Cref{lem:augmentation-framework}, which extend to disconnected old graphs by \Cref{lem:connected-reduction}.

Scanning every scale makes the number of rounds depend on
$\log_\lambda(d_{\max}/d_{\min})$, which can be arbitrarily large
even for fixed $n$.
To make the running time independent of the spread, group the thresholds $|pq|/\delta$, starting a new group whenever consecutive thresholds differ by more than a factor of $\lambda^2$. Within each group, use a geometric grid anchored at that group, with the same phase across all groups, and retain only the first radius strictly above each threshold. This gives $O(n^2)$ rounds per phase, with consecutive radii separated by a factor of at least $\lambda$. The local rounding preserves the rank comparison and the rounding expectation, so the midpoint argument still gives approximation factor $\rho$.

There are $O(n^2)$ sampled phases, and each round costs $O(n^4)$, giving $O(n^8)$ arithmetic operations and comparisons. The implementation details and polynomial bit complexity for rational coordinates appear in \Cref{app:real-ram,app:turing-machine}.
\end{proof}

\section{Conclusion}
We presented a deterministic polynomial-time
$4.575$-approximation algorithm for Euclidean minimum-weight
triangulation. The resulting triangulation also provides
simultaneous constant-factor guarantees for the $\ell_q$ norms
of Euclidean edge lengths, including the minimax objective,
and for total length measured in planar $\ell_p$ norms.

The main algorithmic question is whether the approximation
factor can be improved further, and ultimately whether the
problem admits a polynomial-time approximation scheme.
The quasi-polynomial-time approximation scheme of Remy and
Steger~\cite{RemySteger09} leaves open the possibility of such a result.
Raghvendra and Wessels~\cite{RW18} suggested maintaining multiple partial
solutions at each scale and combining them through dynamic
programming as a possible direction toward a PTAS.
It would be interesting to determine whether this approach can
be developed into an algorithm with polynomially many states
while preserving compatibility between the partial solutions.
An FPTAS, however, is ruled out unless $\mathrm{P}=\mathrm{NP}$
by the approximation-hardness result of Mulzer and Rote~\cite{MulzerRote08}.

A separate longstanding question is whether the decision
version of Euclidean minimum-weight triangulation, for rational
input coordinates, belongs to $\mathrm{NP}$.
An obstacle to verifying a candidate triangulation is the
need to compare a sum of Euclidean lengths with a given
threshold exactly. Given NP-hardness, a positive answer would yield
NP-completeness.

\section*{AI Statement}
GPT-6 Astra was used extensively in the research leading to this paper, 
including the development of the approximation algorithm, 
geometric constructions, and mathematical proofs. 
The results emerged through an extended, iterative process of interaction with the model, 
rather than from a single prompt or one-shot generation. GPT-6 also assisted in organizing and writing the paper. 
We have sought to present the results and proofs from our own mathematical perspective, 
carefully reorganizing and refining the arguments to reflect our understanding of the underlying ideas, 
rather than reproducing the AI-generated material verbatim. 
The authors take full responsibility for the correctness of the results and the final contents of the paper.

\bibliographystyle{plain}
\bibliography{references}

\newpage
\appendix
\section{Local Geometry}\label{sec:local-geometry}

To use the order of occurrences around a face, we take its
\emph{disk representation}, obtained from a sufficiently thin
regular neighborhood of the embedded graph. The disk boundary
follows the facial walk and keeps repeated vertex occurrences
and the two sides of a bridge distinct. A crosscut is a simple
arc joining two boundary points through the disk interior. Two
crosscuts with alternating endpoints must intersect. Two with
nonalternating endpoints, when they meet transversely, have an
even number of crossings.

In the unit-scale arguments below, $A$ is an inclusion-wise maximal
plane subgraph of $D_1$. Thus every unobstructed segment of length
at most one joining two distinct input vertices is an edge of $A$.
To apply a unit-scale result at radius $R>0$, divide all coordinates by $R$.

The sweep lemma finds an unobstructed segment by holding one endpoint
fixed and sliding the other along a straight path, a technique we use
in the geometric arguments below.

\begin{figure}[!htbp]
  \centering
  \begin{tikzpicture}[scale=1.95]
    \coordinate (p) at (0,1.50);
    \coordinate (q0) at (-1.45,0);
    \coordinate (q1) at (1.45,0);
    \coordinate (qHit) at ($(q0)!0.55!(q1)$);
    \coordinate (z) at ($(p)!0.70!(qHit)$);
    \coordinate (w) at (0.64,0.65);

    \fill[gray!8] (p)--(qHit)--(q1)--cycle;
    \fill[pocket] (p)--(q0)--(qHit)--cycle;
    \draw[gray,dashed,line width=0.50pt] (p)--(q1);
    \draw[gray,line width=0.55pt] (q0)--(q1);
    \draw[base] (p)--(q0);
    \draw[new] (p)--(qHit);
    \draw[old] (z)--(w);
    \draw[new,-{Latex[length=1.7mm]}]
      ($(q0)!0.14!(qHit)$)--($(q0)!0.83!(qHit)$);

    \foreach \point in {p,z,w,q1}
      \node[vtx] at (\point) {};
    \node[ovtx] at (q0) {};
    \node[ovtx] at (qHit) {};
    \node[lab,above=2pt] at (p) {$p$};
    \node[lab,left=2pt] at (z) {$z$};
    \node[lab,below=2pt] at (q0) {$q_0$};
    \node[lab,below=2pt] at (qHit) {$q^*$};
    \node[lab,below=2pt] at (q1) {$q_1$};
    \node[font=\scriptsize,blue!70!black] at (-0.46,0.26) {swept};
    \node[font=\scriptsize,black!72] at (0.65,0.26) {unswept};
  \end{tikzpicture}
  \caption{The sweep stops at $z$. The old edge at $z$ extends into the unswept region.}
  \label{fig:sweep}
\end{figure}
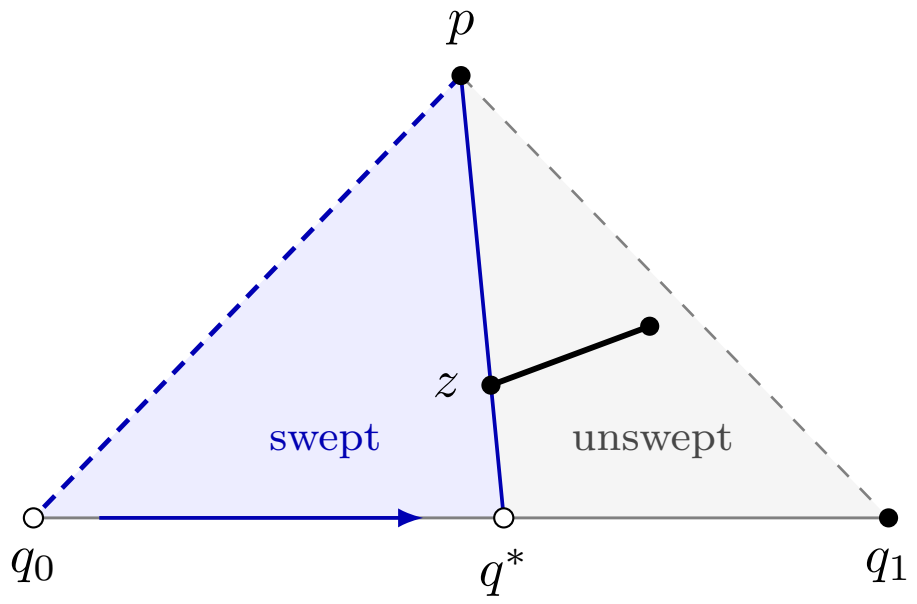

\begin{lemma}[Sweep]\label{lem:sweep}
Let $p$ and $q_1$ be input vertices. Choose $q_0$ so that the triangle
$pq_0q_1$ has positive area and the segments $pq_0$ and $q_0q_1$ are
unobstructed. Assume also that no old edge containing $q_0$ enters
the interior of this triangle.

Keep $p$ fixed and slide the other endpoint $q$ along $q_0q_1$. Stop
at the first position $q^*$ after $q_0$ where $pq$ meets an input
vertex $z$ other than $p$ (\cref{fig:sweep}).

The interior of the swept triangle $pq_0q^*$ contains no vertex and
meets no old edge. The segment $pz$ is unobstructed, and if $|pz|\le1$,
then $pz$ is an old edge.
\end{lemma}

\begin{proof}
There are finitely many contact positions after $q_0$, at most one
per vertex other than $p$. Since $q_1$ is one of them, a first contact exists.
Before $q$ reaches $q^*$, the moving segment $pq$ passes through every
point in the interior of the swept triangle $pq_0q^*$. Therefore, if
there were an input vertex in that interior, the sweep would have
stopped before $q^*$.

Suppose an old edge $e$ meets the interior of the swept triangle.
The portion of $e$ in the closed triangle has both ends on its
boundary, since an end in the interior would be an input vertex.

Neither end can lie strictly between the endpoints of the starting
side $pq_0$ or the side $q_0q^*$ traced by $q$. At such a point, $e$
would either end on the side or properly cross it, contrary to the
unobstructedness of $pq_0$ and $q_0q_1$. An end at $q_0$ would put part
of $e$ in the interior of the swept triangle and hence in the interior
of $pq_0q_1$, contrary to the assumption on edges containing $q_0$.
This leaves both ends on the final side $pq^*$. Since $e$ is straight,
the portion between them lies on that side, contradicting that $e$
meets the interior of the swept triangle.

A vertex between $p$ and $z$ would be collinear with them, which
general position excludes. An old edge properly crossing $pz$ would
enter the interior of the swept triangle because $pz$ lies on the
final side $pq^*$. We have ruled out such an edge, so $pz$ is
unobstructed. If $|pz|\le1$, maximality makes $pz$ an old edge.
\end{proof}

\begin{lemma}[Distance to a short edge]\label{lem:dist-short-edge}
Let $a,b$ be the endpoints of a segment of length at most one, and let $p$
be a point in the plane at distance at least one from both endpoints.
Then $\operatorname{dist}(p,ab)\ge\delta=\sqrt{3}/2$.
\end{lemma}

\begin{figure}[!htbp]
  \centering
  \begin{tikzpicture}[scale=2.65]
    \coordinate (a) at (-0.5,0);
    \coordinate (b) at (0.5,0);
    \coordinate (q) at ($(a)!0.32!(b)$);
    \coordinate (p) at ($(q)+(0,1.06)$);
    \foreach \point in {a,b} {
      \fill[gray!9] (\point) ++(0:1)
        arc[start angle=0,end angle=180,radius=1]--cycle;
    }
    \foreach \point in {a,b} {
      \draw[disk] (\point) ++(0:1)
        arc[start angle=0,end angle=180,radius=1];
    }
    \draw[new] (a)--(p)--(b);
    \draw[base] (p)--(q);
    \draw[old] (a)--(b);
    \draw[gray,line width=0.45pt] (q) ++(0.07,0)--++(0,0.07)--++(-0.07,0);

    \node[vtx] at (a) {};
    \node[vtx] at (b) {};
    \node[vtx] at (p) {};
    \node[ovtx] at (q) {};
    \node[lab,below=2pt] at (a) {$a$};
    \node[lab,below=2pt] at (b) {$b$};
    \node[lab,below=2pt] at (q) {$q$};
    \node[lab,above=2pt] at (p) {$p$};
    \node[lab,blue!70!black,right=2pt] at ($(p)!0.52!(q)$) {$|pq|$};
  \end{tikzpicture}
  \caption{The nearest point $q$ lies in the interior of $ab$.}
  \label{fig:dist-short-edge}
\end{figure}
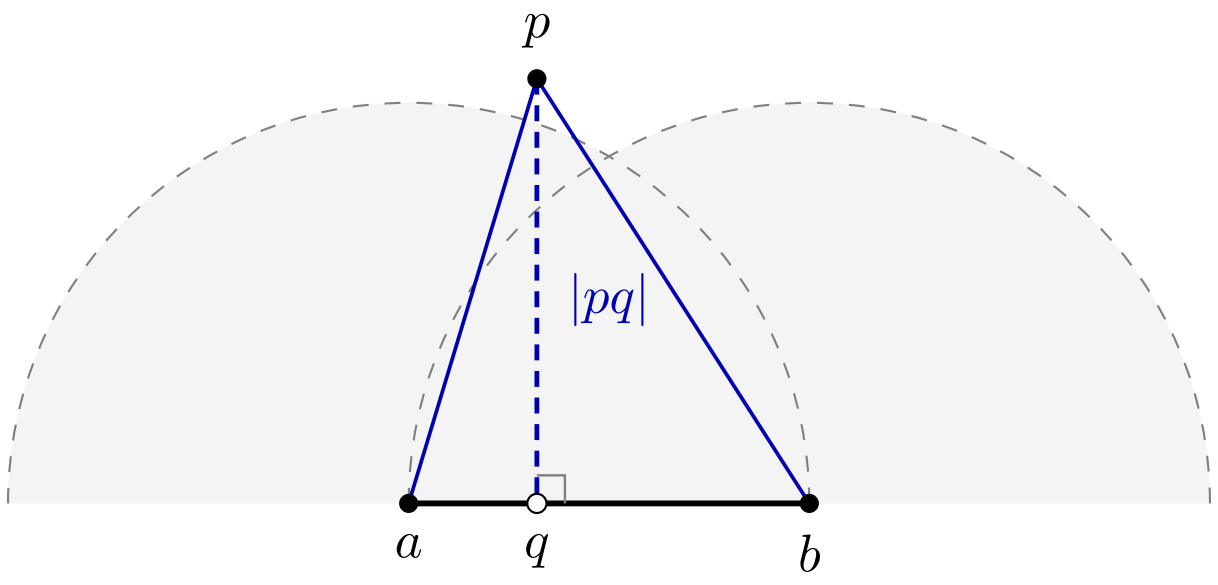

\begin{proof}
Let $q$ be the nearest point on $ab$ to $p$. If $q$ is an endpoint, then
$|pq|\ge1$. Otherwise $pq$ is perpendicular to $ab$
(see \cref{fig:dist-short-edge}). Without loss of generality, assume
$|aq|\le|bq|$. Then $|aq|\le |ab|/2\le 1/2$. By Pythagoras,
$|pq|^2=|pa|^2-|aq|^2\ge 1-1/4=3/4$, so $|pq|\ge\sqrt{3}/2$.
\end{proof}

\begin{lemma}[Separation of embedded components]\label{lem:separation}
Any two points on distinct connected components of $A$ are more than
$\delta=\sqrt{3}/2$ apart.
\end{lemma}

\begin{figure}[!htbp]
  \centering
  \begin{tikzpicture}[scale=2.65]
    \coordinate (a) at (-0.46,0);
    \coordinate (q) at (0,0);
    \coordinate (b) at (0.53,0);
    \coordinate (p) at (0,0.68);
    \coordinate (r) at (0.57,1.02);
    \coordinate (z) at (-0.345,0.08);

    \fill[gray!6] (p) circle[radius=1];
    \fill[pocket] (p)--(q)--(a)--cycle;
    \draw[disk] (p) circle[radius=1];
    \draw[old] (a)--(b) (p)--(r);
    \draw[base] (p)--(q);
    \draw[new] (p)--(a);
    \draw[gray,line width=0.45pt] ($(q)+(-0.067,0)$)
      --++(0,0.067)--++(0.067,0);
    \draw[new,-{Latex[length=1.2mm]}] (p) ++(-95:0.31)
      arc[start angle=-95,end angle=-116,radius=0.31];

    \foreach \point in {a,b,p,r,z}
      \node[vtx] at (\point) {};
    \node[ovtx] at (q) {};
    \foreach \point in {a,q,b}
      \node[lab,below=2pt] at (\point) {$\point$};
    \node[lab,above=2pt] at (p) {$p$};
    \node[lab,right=2pt] at (z) {$z$};
    \node[lab,right=2pt] at ($(p)!0.51!(q)$) {$h$};
    \node[lab,blue!70!black] at (-0.18,0.22) {$Q$};
    \node[lab,gray] at ($(p)+(-0.41,0.61)$) {$B(p,1)$};
  \end{tikzpicture}
  \caption{The sweep triangle $Q$ lies in the unit disk $B(p,1)$.}
  \label{fig:separation}
\end{figure}
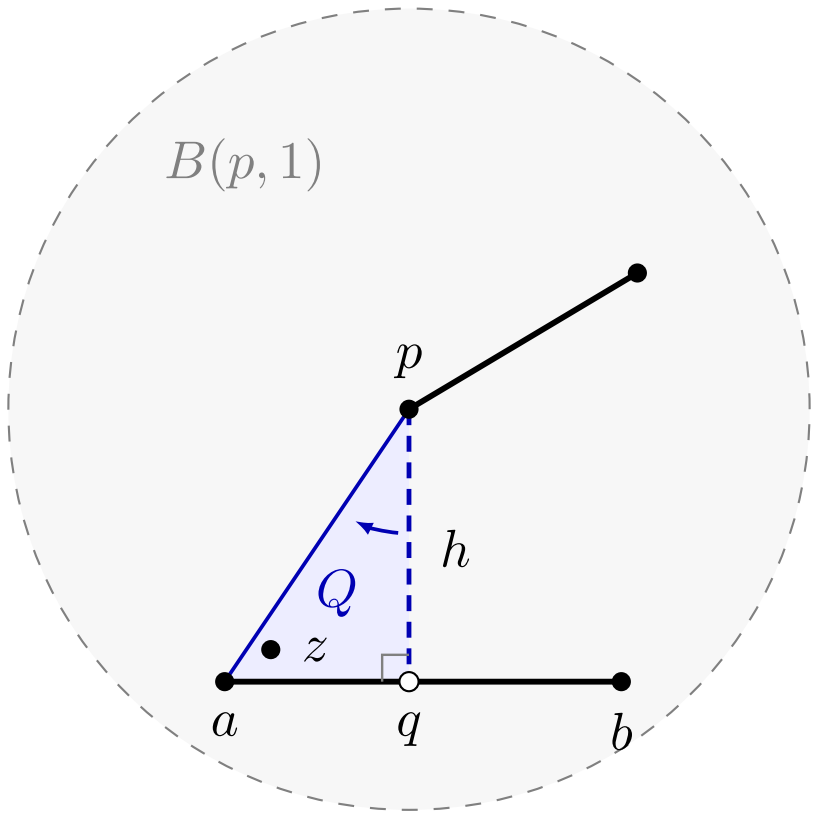

\begin{proof}
Assume $A$ has at least two components. We first show that among the
closest pairs of points on distinct components, at least one pair
includes a vertex. Take any closest pair. If both points lie in
edge interiors, the segment joining them must be perpendicular to both
edges, since otherwise moving one point a little along its edge would
shorten the segment. The two edges are therefore parallel. We can slide
both points together along the edges until one reaches a vertex, keeping
their distance fixed.

Choose such a closest pair $p,q$, with $p$ a vertex, and set $h=|pq|$.
There is no point of $A$ strictly between $p$ and $q$ on the segment
$pq$. Such a point would belong to a different component from at least
one of $p,q$ and would be closer than $h$ to that endpoint.

Suppose $h\le\delta$. If $q$ is a vertex, then $pq$ is unobstructed and
has length less than one, so maximality makes it an edge of $A$. This
would put $p$ and $q$ in the same component. Thus $q$ lies in the
interior of an old edge $ab$. Since $q$ is the closest point of $ab$
to $p$, we have $pq\perp ab$. Without loss of generality, assume
$|qa|\le |qb|$ (see \cref{fig:separation}). Then $|qa|\le |ab|/2\le 1/2$,
and
\[
  |pa|^2=h^2+|qa|^2\le \delta^2+\tfrac14=1.
\]
The points $p,q,a$ lie in $B(p,1)$ because $|pq|=h\le\delta<1$ and
$|pa|\le1$. The disk is convex, so it contains the whole triangle
$Q=\operatorname{conv}\{p,q,a\}$.

Apply \cref{lem:sweep} to the right triangle $Q$ with fixed vertex $p$,
$q_0=q$, and $q_1=a$. The segment $pq$ is unobstructed because no
point of $A$ lies strictly between its endpoints. The segment $qa$ is
part of the old edge $ab$, so it too is unobstructed. Since $q$ lies
in the interior of $ab$, planarity makes $ab$ the only old edge
containing $q$. That edge lies on the line of the side $qa$, so no
old edge containing $q$ enters the interior of $Q$, as required by
the sweep lemma.

The sweep finds a vertex $z\in Q$ distinct from $p$. Its perpendicular
projection onto $ab$ lies on $qa$. The distance from $z$ to that
projection is less than $h$, since $p$ is the only point of $Q$ at
height $h$ above $qa$. If $z$ belonged to a different component from
$a$ and $b$, then $z$ and its projection would be a pair on distinct
components closer than $p$ and $q$. Thus $z$ belongs to the component
containing $a$ and $b$.

Since $z\in B(p,1)$, the sweep lemma makes $pz$ an old edge. Hence $p$
belongs to the same component as $z$, and therefore to the component
containing $a$ and $b$. Since $q$ lies on $ab$, this contradicts our
choice of $p$ and $q$ from distinct components.
\end{proof}

\begin{lemma}[Convex ears]\label{lem:ears}
Let $x,v,y$ be consecutive boundary occurrences of a nontriangular face
$f$, with $v$ convex. Then the closed triangle $xvy$ contains $x,v,y$ as
its only input vertices, and no old edge meets its interior. The segment
$xy$ is visible through that face, and $|xy|>1$. In particular, the
angle at $v$ exceeds $\pi/3$.
\end{lemma}

\begin{figure}[!htbp]
  \centering
  \begin{tikzpicture}[scale=4.2]
    \coordinate (x) at (-0.68,0);
    \coordinate (v) at (0,0.68);
    \coordinate (y) at (0.68,0);
    \coordinate (qHit) at ($(v)!0.56!(y)$);
    \coordinate (z) at ($(x)!0.69!(qHit)$);

    \fill[pocket] (x)--(v)--(qHit)--cycle;
    \draw[gray,dashed,line width=0.45pt] (x)--(y);
    \draw[old] (x)--(v)--(y);
    \draw[new] (x)--(qHit);
    \draw[new,-{Latex[length=1.3mm]}] (x) ++(40:0.30)
      arc[start angle=40,end angle=23,radius=0.30];
    \draw[comp,densely dashed] (v)--(z);

    \foreach \point in {x,v,y,z}
      \node[vtx] at (\point) {};
    \node[ovtx] at (qHit) {};
    \node[lab,below=2pt] at (x) {$x$};
    \node[lab,above=2pt] at (v) {$v$};
    \node[lab,below=2pt] at (y) {$y$};
    \node[lab,below=2pt] at (z) {$z$};
    \node[lab,above right=1pt] at (qHit) {$q^*$};
  \end{tikzpicture}
  \caption{An early hit at $z$ would force the old edge $vz$ through
    the empty swept triangle.}
  \label{fig:ears}
\end{figure}
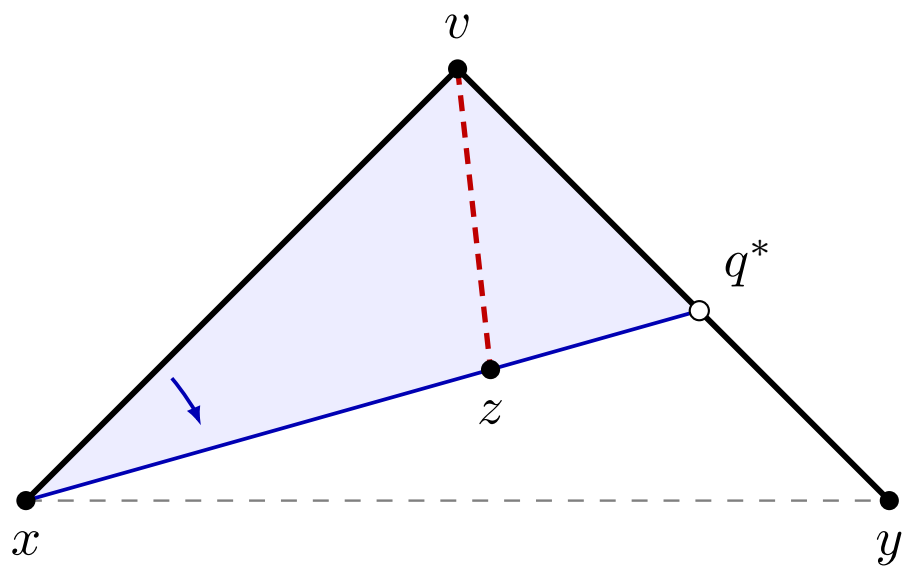

\begin{proof}
Write $T$ for the closed triangle $xvy$. The old edges $vx$ and $vy$
have length at most one. Therefore all three corners of $T$ lie in
$B(v,1)$, so $T\subseteq B(v,1)$.

In \cref{lem:sweep}, take $x$ as the fixed vertex and set $q_0=v$
and $q_1=y$. The sides $xv$ and $vy$ are old edges and hence
unobstructed. Since $v$ is convex, the interior angle of $T$ at $v$ is
the face wedge between these consecutive edges. Thus no old edge
containing $v$ enters the interior of $T$.

Suppose the sweep stops at $q^*$ before reaching $y$ (\cref{fig:ears}).
Since $q^*$ lies strictly between the ends of the old edge $vy$, it
cannot be an input vertex. The first vertex $z$ therefore lies strictly
between $x$ and $q^*$ on the stopping segment. The segment $vz$ lies in the
interior of the swept triangle $xvq^*$ between its endpoints. The sweep
lemma guarantees that no vertex or old edge meets that interior, so
$vz$ is unobstructed. Also, $|vz|\le1$ because $z\in T\subseteq B(v,1)$.

Since $v$ and $z$ are input vertices and $|vz|\le1$, the segment $vz$
is an edge of $D_1$. If it were missing from $A$, we could add it
without violating planarity because it is unobstructed. Maximality
therefore forces $vz$ to be an old edge. The sweep lemma guarantees
that no old edge meets the interior of the swept triangle. Therefore
an early stop is impossible, and the sweep reaches $y$.

General position excludes a third vertex on the stopping segment $xy$,
so $y$ is the first vertex met there. The sweep lemma now gives that $xy$
is unobstructed and that the interior of $T$ contains no vertex and
meets no old edge. The sides $vx$ and $vy$ are unobstructed as well, so
the only input vertices in the closed triangle are its three corners.

The interior of $T$ lies in $f$ because it meets the face wedge at $v$.
The edge $xy$ cannot be old, since the three sides of $T$ would then
bound $f$ as a triangle, contradicting the lemma's assumption that $f$
is nontriangular.

Unobstructedness rules out vertices and proper crossings between the
endpoints of $xy$, and general position rules out overlap with another
old edge. The open segment therefore lies in $f$ along the boundary
of $T$. At $x$ and $y$, its direction lies in the same wedge as the
nearby interior of $T$, on the face side of $xv$ and $vy$, respectively.
These are the wedges at the two occurrences adjacent to $v$ on the
walk. If $|xy|\le1$, maximality would force $xy$ to be an old edge,
so $|xy|>1$.

Let $a=|vx|$ and $b=|vy|$, and assume without loss of generality that
$a\ge b$. If $\theta=\angle xvy\le\pi/3$, then $\cos\theta\ge1/2$.
The law of cosines gives
\[
  |xy|^2=a^2+b^2-2ab\cos\theta\le a^2+b^2-ab\le a^2\le1,
\]
where the penultimate inequality uses $b\le a$. This contradicts
$|xy|>1$, so $\angle xvy>\pi/3$.
\end{proof}

\begin{lemma}[Clipped unit triangle]\label{lem:clipped}
Let $Q$ be the closed triangle with corners $a,x,y$, where $|ax|\le1$
and $|ay|\le1$. Then every point of $Q$ at least as close to $x$ as to $y$
lies in $B(x,1)$, and the same holds with $x$ and $y$ interchanged.
Thus the two disks cover $Q$. Moreover, each of $Q\cap B(x,1)$ and
$Q\cap B(y,1)$ has diameter at most one.
\end{lemma}

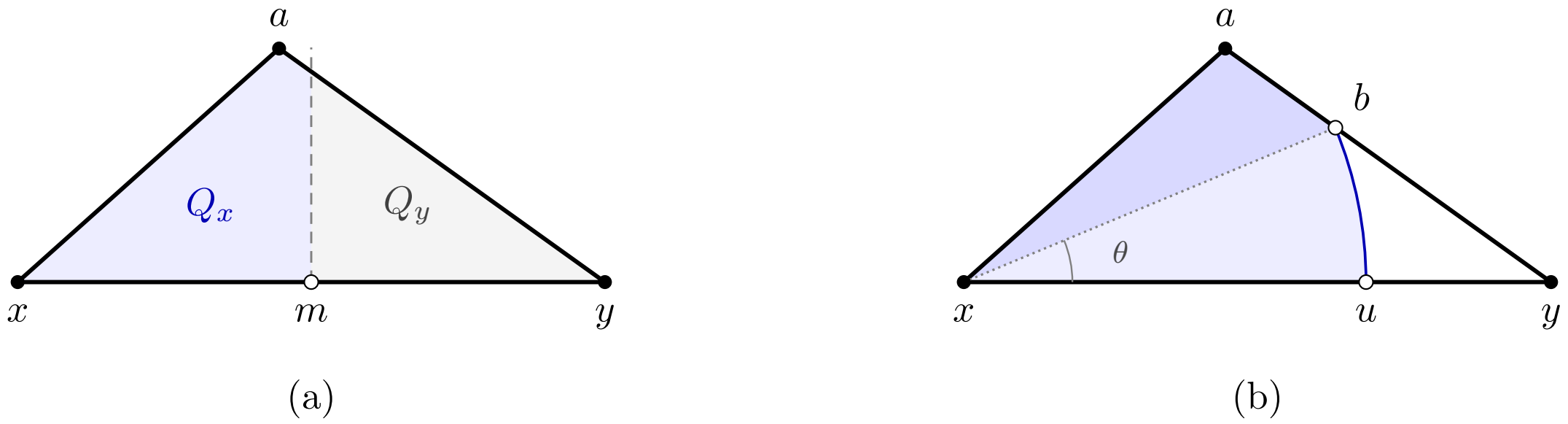
\begin{figure}[!htbp]
  \centering
  \begin{minipage}[b]{0.48\linewidth}
    \centering
    \begin{tikzpicture}[scale=3.65]
      \path (-0.10,-0.37) rectangle (1.56,0.78);
      \coordinate (x) at (0,0);
      \coordinate (y) at (1.46,0);
      \coordinate (a) at (0.65,0.58);
      \coordinate (m) at ($(x)!0.5!(y)$);
      \path[overlay,name path=bisector] (m)--++(0,1);
      \path[name path=side] (a)--(y);
      \path[name intersections={of=bisector and side,by=cut}];

      \fill[pocket] (x)--(a)--(cut)--(m)--cycle;
      \fill[gray!9] (m)--(cut)--(y)--cycle;
      \draw[old] (x)--(a)--(y)--cycle;
      \draw[gray,densely dashed,line width=0.55pt]
        (m)--($(cut)+(0,0.06)$);

      \foreach \point in {x,y,a}
        \node[vtx] at (\point) {};
      \node[ovtx] at (m) {};
      \node[lab,below=2pt] at (x) {$x$};
      \node[lab,below=2pt] at (m) {$m$};
      \node[lab,below=2pt] at (y) {$y$};
      \node[lab,above=2pt] at (a) {$a$};
      \node[lab,blue!70!black] at (0.48,0.19) {$Q_x$};
      \node[lab,black!75] at (0.97,0.19) {$Q_y$};
      \node[lab] at (0.73,-0.29) {(a)};
    \end{tikzpicture}
  \end{minipage}\hfill
  \begin{minipage}[b]{0.48\linewidth}
    \centering
    \begin{tikzpicture}[scale=3.65]
      \path (-0.10,-0.37) rectangle (1.56,0.78);
      \coordinate (x) at (0,0);
      \coordinate (y) at (1.46,0);
      \coordinate (a) at (0.65,0.58);
      \coordinate (u) at (1,0);
      \path[overlay,name path=unit-circle] (x) circle[radius=1];
      \path[name path=side] (a)--(y);
      \path[name intersections={of=unit-circle and side,by=b}];

      \begin{scope}
        \clip (x)--(a)--(y)--cycle;
        \fill[pocket] (x) circle[radius=1];
      \end{scope}
      \fill[blue!15] (x)--(a)--(b)--cycle;
      \draw[old] (x)--(a)--(y)--cycle;
      \draw[vis,gray] (x)--(b);
      \draw[new] let \p1=($(b)-(x)$), \n1={atan2(\y1,\x1)} in
        (u) arc[start angle=0,end angle=\n1,radius=1];
      \draw[gray,line width=0.45pt]
        let \p1=($(b)-(x)$), \n1={atan2(\y1,\x1)} in
        (x) ++(0:0.27) arc[start angle=0,end angle=\n1,radius=0.27];

      \foreach \point in {x,y,a}
        \node[vtx] at (\point) {};
      \foreach \point in {b,u}
        \node[ovtx] at (\point) {};
      \node[lab,below=2pt] at (x) {$x$};
      \node[lab,below=2pt] at (u) {$u$};
      \node[lab,below=2pt] at (y) {$y$};
      \node[lab,above=2pt] at (a) {$a$};
      \node[lab,above right=1pt] at (b) {$b$};
      \node[font=\scriptsize,black!72] at (0.39,0.075) {$\theta$};
      \node[lab] at (0.73,-0.29) {(b)};
    \end{tikzpicture}
  \end{minipage}
  \caption{$Q_x\subseteq B(x,1)$ and $Q_y\subseteq B(y,1)$ (a).
    The blue arc bounds $Q\cap B(x,1)$ (b).}
  \label{fig:clipped}
\end{figure}

\begin{proof}
Write $L=|xy|$. If $L\le1$, the longest side of $Q$ has length at most
one, so all points of $Q$ are within distance one of each other. Both
claims follow in this case. Assume from now on that $L>1$.

Let $Q_x$ consist of the points of $Q$ at least as close to $x$ as to
$y$, and let $Q_y$ consist of those at least as close to $y$ as to $x$.
The perpendicular bisector of $xy$ divides $Q$ into $Q_x$ and $Q_y$
(\cref{fig:clipped}(a)). We first show that $Q_x$ lies in $B(x,1)$.
Every corner of $Q_x$ lies on a side of $Q$.
A corner on $xa$ lies within distance one of $x$. Similarly, a corner
on $ay$ lies within distance one of $y$, and because it belongs to
$Q_x$, it is at least as close to $x$. A corner on $xy$ lies between $x$ and
the midpoint $m$, so its distance from $x$ is at most
$L/2\le (|xa|+|ay|)/2\le1$.
Therefore all corners of $Q_x$ lie in $B(x,1)$, and so does $Q_x$.
Interchanging $x$ and $y$ shows that the other part $Q_y$ lies in
$B(y,1)$. Together the two disks cover $Q$.

The case where $a,x,y$ are collinear is easy. Since $L>1$ and
$|ax|,|ay|\le1$, the triangle reduces to $xy$, and each disk cuts out
a subsegment of length one.

Assume that $a,x,y$ are not collinear. Let $b$ be the last point of
$ay$ in $B(x,1)$ as we move from $a$ toward $y$. Let $u$ be the point
of $xy$ at distance one from $x$ (\cref{fig:clipped}(b)).
The segment $xb$ divides $Q$ into $xab$ and $xby$. The entire triangle
$xab$ lies in $B(x,1)$ because its three corners do.

Every point of $by$ is at least one unit from $x$ by the choice of $b$.
Take a segment from $x$ to any point $c$ on $by$. The first unit of
length along $xc$ lies in the disk, and everything beyond it lies
outside. As $c$ moves from $y$ to $b$, those unit segments fill the
sector between $xu$ and $xb$, bounded by the blue arc from $u$ to $b$
in \cref{fig:clipped}(b). This is exactly the part of $xby$ inside the
disk.

Thus the clipped region consists of the darker triangle $xab$ and
the sector. Every point of $xab$ is a convex combination of $x,a,b$,
and every point of the sector lies on a segment from $x$ to the arc.
Since the clipped region is convex and contains $x$, $a$, and the
arc, it is exactly their convex hull.

We now bound the distance between two points on the arc. Set
$\theta=\angle yxb$. Since $b$ lies on $ay$, we have $|yb|\le |ya|\le1$.
Using $|xb|=1$, the law of cosines gives
\[
  \cos\theta=\frac{L^2+1-|yb|^2}{2L}\ge\frac{L}{2}>\frac12.
\]
Therefore any two points on the arc subtend an angle of less than
$\pi/3$ at $x$, so their distance is at most $2\sin(\pi/6)=1$.
Each point on the arc is one unit from $x$. The disk $B(a,1)$
contains all three corners of $Q$, so it contains the arc as well.
We also have $|xa|\le1$. Therefore any two points chosen from
$x$, $a$, and the arc are at most one unit apart.

A set and its convex hull have the same diameter. Since
$Q\cap B(x,1)$ is the convex hull of $x$, $a$, and the arc from $b$
to $u$, its diameter is at most one. Interchanging $x$ and $y$ gives
the other bound.
\end{proof}

\begin{figure}[!htbp]
  \centering
  \begin{tikzpicture}[scale=6.1]
    \coordinate (x) at (0,0);
    \coordinate (y) at (1,0);
    \coordinate (z) at (0.33,0);
    \coordinate (v) at (-0.27,-0.53);
    \coordinate (s1) at (0.15,0);
    \coordinate (r1) at ($(v)!{21/53}!(s1)$);
    \coordinate (r2) at (-0.027,-0.155);

    \fill[pocket] (v)--(x)--(z)--cycle;
    \draw[vis] (v)--(z);
    \draw[base] (v)--(y);
    \draw[old] (v)--(r1)--(r2)--(x)--(y);

    \foreach \point in {v,r1,r2,x,y}
      \node[vtx] at (\point) {};
    \node[ovtx] at (z) {};
    \node[lab,below left=1pt] at (v) {$v$};
    \node[lab,left=2pt] at (r1) {$r_1$};
    \node[lab,left=2pt] at (r2) {$r_2$};
    \node[lab,above=2pt] at (x) {$x$};
    \node[lab,above=2pt] at (z) {$z$};
    \node[lab,above=2pt] at (y) {$y$};
  \end{tikzpicture}
  \caption{The one-sided chain from $v$ to $y$, with its part up to $x$
    in the shaded triangle $vxz$.}
  \label{fig:short-vis}
\end{figure}
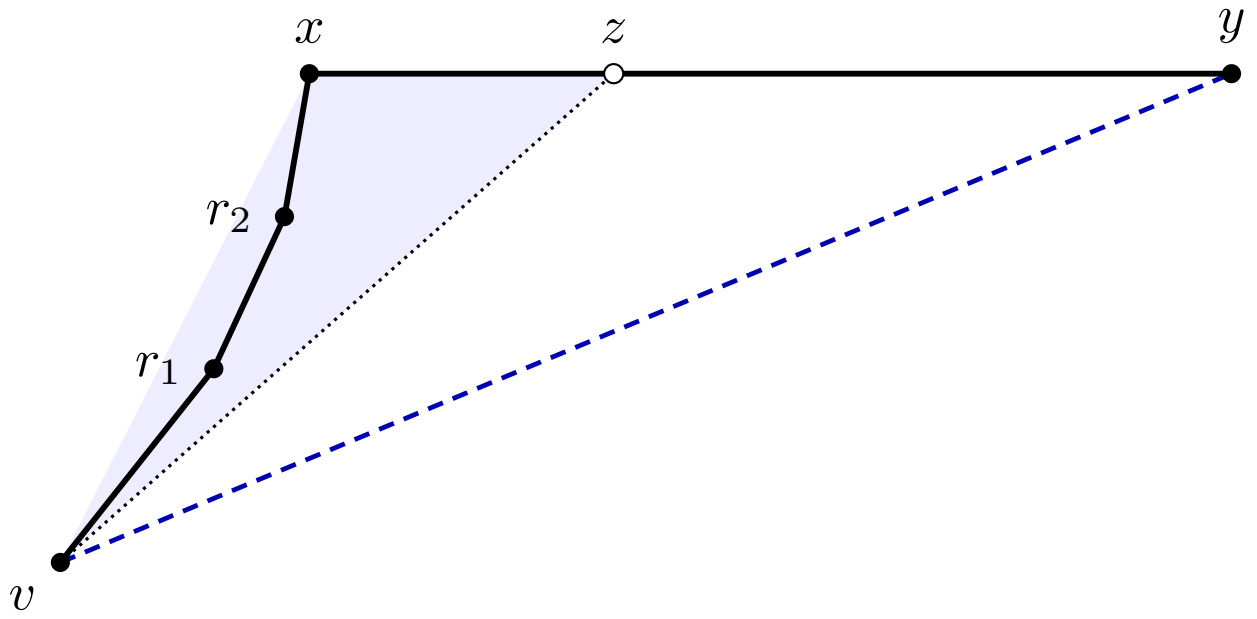

\begin{lemma}[Short visibility]\label{lem:short-vis}
Let $A$ be maximal at radius $R$, and let $f$ be a nontriangular face
of $A$. Suppose a boundary occurrence of $v$ sees an interior point
$z$ of an old edge $xy$, with
$v\notin\{x,y\}$ and $|vz|\le R$.

If $|vx|\le R$, then the given occurrence of $v$ and the occurrence of
$y$ on the approached side of $xy$ are strictly visible to each other,
and $|vy|>R$. These occurrences are the endpoints of a proper one-sided
chain centered at $x$ that uses that side of $xy$. The part of the
chain from $v$ to $x$ lies in the closed triangle $vxz$
(\cref{fig:short-vis}).

Also, if $|vz|<\delta R$, then exactly one endpoint of $xy$
is within distance $R$ of $v$.
\end{lemma}

\begin{proof}
Scale to $R=1$ and assume $|vx|\le1$. We first show that $v$ sees $y$.
Keep $v$ fixed and sweep from $z$ toward $y$ along $xy$. The starting segment $vz$ is
unobstructed because its open part lies in $f$. The segment $zy$ is
part of the old edge $xy$. That edge is the only old edge containing
$z$. It runs along a side of the sweep triangle $vzy$, so no old edge
containing $z$ enters the interior, as required by \cref{lem:sweep}.

Suppose the sweep stops before reaching $y$. Call the stopping
point $q^*$ and the first vertex $w$. Since $q^*$ is in the interior of
$xy$, where there are no input vertices, $w$ lies strictly between
$v$ and $q^*$. The sweep leaves the interior of $vzq^*$ empty of
vertices and old edges. In particular, the open segment from $w$ to
$z$ lies in that empty interior (\cref{fig:short-vis-early}(a)).

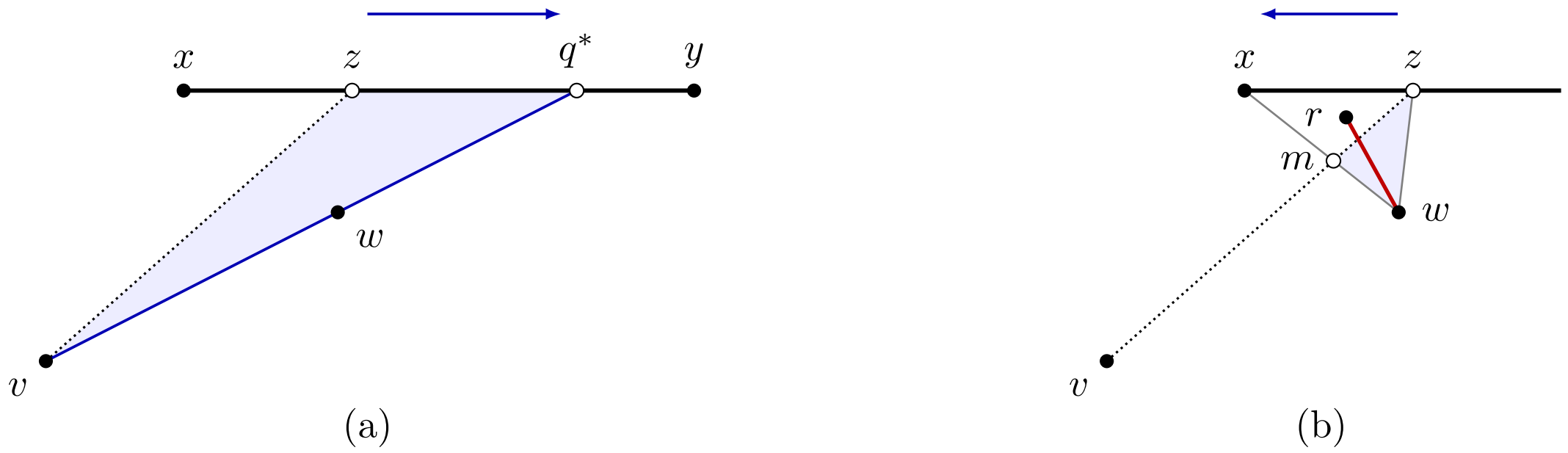
\begin{figure}[!htbp]
  \centering
  \begin{minipage}[b]{0.48\linewidth}
    \centering
    \begin{tikzpicture}[scale=4.6]
      \path (0,-0.72)--(0,0.22);
      \coordinate (x) at (0,0);
      \coordinate (y) at (1,0);
      \coordinate (z) at (0.33,0);
      \coordinate (qHit) at (0.77,0);
      \coordinate (v) at (-0.27,-0.53);
      \coordinate (w) at ($(v)!0.55!(qHit)$);

      \fill[pocket] (v)--(z)--(qHit)--cycle;
      \draw[old] (x)--(y);
      \draw[vis] (v)--(z);
      \draw[new] (v)--(qHit);
      \draw[new,-{Latex[length=1.4mm]}]
        ($(z)+(0.03,0.15)$)--($(qHit)+(-0.03,0.15)$);

      \foreach \point in {v,x,y,w}
        \node[vtx] at (\point) {};
      \foreach \point in {z,qHit}
        \node[ovtx] at (\point) {};
      \node[lab,above=2pt] at (x) {$x$};
      \node[lab,above=2pt] at (z) {$z$};
      \node[lab,above=2pt] at (qHit) {$q^*$};
      \node[lab,above=2pt] at (y) {$y$};
      \node[lab,below left=1pt] at (v) {$v$};
      \node[lab,below right=1pt] at (w) {$w$};
      \node[lab] at (0.36,-0.66) {(a)};
    \end{tikzpicture}
  \end{minipage}\hfill
  \begin{minipage}[b]{0.48\linewidth}
    \centering
    \begin{tikzpicture}[scale=4.6]
      \path (0,-0.72)--(0,0.22);
      \coordinate (x) at (0,0);
      \coordinate (z) at (0.33,0);
      \coordinate (qHit) at (0.77,0);
      \coordinate (v) at (-0.27,-0.53);
      \coordinate (w) at ($(v)!0.55!(qHit)$);
      \coordinate (reverseStop) at (0.17,0);
      \coordinate (r) at ($(w)!0.78!(reverseStop)$);
      \path[name path=sight-line] (v)--(z);
      \path[name path=side] (w)--(x);
      \path[name intersections={of=sight-line and side,by=m}];

      \fill[pocket] (w)--(z)--(m)--cycle;
      \draw[old] (x)--(0.62,0);
      \draw[gray,line width=0.5pt] (x)--(w)--(z);
      \draw[vis] (v)--(z);
      \draw[comp] (w)--(r);
      \draw[new,-{Latex[length=1.4mm]}]
        ($(z)+(-0.03,0.15)$)--($(x)+(0.03,0.15)$);

      \foreach \point in {v,x,w,r}
        \node[vtx] at (\point) {};
      \foreach \point in {z,m}
        \node[ovtx] at (\point) {};
      \node[lab,above=2pt] at (x) {$x$};
      \node[lab,above=2pt] at (z) {$z$};
      \node[lab,below left=1pt] at (v) {$v$};
      \node[lab,right=2pt] at (w) {$w$};
      \node[lab,left=1pt] at (m) {$m$};
      \node[lab,left=2pt] at (r) {$r$};
      \node[lab] at (0.15,-0.66) {(b)};
    \end{tikzpicture}
  \end{minipage}
  \caption{An early stop at $w$ (a) would force an old edge $wr$
    across the sight line $vz$ (b).}
  \label{fig:short-vis-early}
\end{figure}

Now keep $w$ fixed and sweep from $z$ toward $x$. The starting segment
$wz$ is unobstructed by the empty triangle just found, and $zx$ is
part of $xy$. Again $xy$ is the only old edge containing $z$, and it
runs along a side of the sweep triangle $wzx$. Thus \cref{lem:sweep}
applies and gives a first vertex $r$ in $wzx$.

We claim that $wr$ crosses the original sight line $vz$
(\cref{fig:short-vis-early}(b)). The points $w$ and $x$ are on opposite
sides of the line through $v$ and $z$ (the sweep finds $w$
on $vq^*$, with $q^*$ on $zy$).
The segment $wx$ crosses this line inside the triangle $vxy$, so
their intersection $m$ lies strictly between $v$ and $z$. The part of
$wzx$ on $w$'s side of the line is the triangle $wzm$, including its
boundary. Its side $zm$ is part of the original sight line, and all
its other points except $w$ lie in the interior of the first swept
triangle $vzq^*$. Therefore $w$ is its only input vertex.

The new vertex $r$ must therefore be across the line from $w$. The
segment $wr$ stays in $wzx$, so it crosses the line along $zm$.
Since $z$ is a corner of $wzx$, it cannot lie strictly between $w$
and $r$. Thus $wr$ crosses $vz$ strictly between $v$ and $z$.

To bound the length of $wr$, note that $w$ lies in both $vxy$ and $vzy$.
The corners of $vxy$ lie in $B(x,1)$ since $|vx|,|xy|\le1$, and the
corners of $vzy$ lie in $B(z,1)$ since $|vz|,|zy|\le1$. By convexity,
both disks contain $w$. Thus $x$ and $z$ are within distance one of
$w$, so $B(w,1)$ contains the whole triangle $wzx$, including $r$.
The sweep lemma makes $wr$ an old edge, which contradicts that the
open sight line $vz$ lies inside $f$.

The sweep from $v$ therefore reaches $y$. It leaves the interior of
$vzy$ empty and shows that $vy$ is unobstructed. This empty interior
lies in $f$, next to the original sight line $vz$. If $vy$ were an old
edge, the empty angle between $yx$ and $yv$ on that side of $xy$ would
be a convex corner of $f$ at $y$. Its neighbors would be $x$ and $v$,
so \cref{lem:ears} would give $|vx|>1$, contrary to the hypothesis.

The open segment from $v$ to $y$ therefore lies in $f$ along the
boundary of $vzy$. Unobstructedness excludes any vertex or proper
crossing along the open segment, and general position excludes
overlap with another old edge. The empty triangle puts $vy$ in the
same face wedge as $vz$ at $v$, and in the corner next to the
approached side of $xy$ at $y$. This gives the required strict
visibility. Since $vy$ is unobstructed and missing from $A$, maximality
gives $|vy|>1$.

We next find the boundary edges from $v$ to $x$ by sweeping toward $x$.
Write $Q$ for the closed triangle $vxz$. All three sides have length
at most one, so $Q$ has diameter at most one.

Start with $r_0=v$. Whenever $r_i$ sees $z$, fix $r_i$ and sweep from
$z$ toward $x$ to find the next vertex $r_{i+1}$
(\cref{fig:short-vis-sweeps}(a)). The starting segment $r_i z$ is
unobstructed, and the only old edge through $z$ is $xy$, which runs
along the side $zx$. The sweep takes place in $Q$, since $r_i,z,x$
all lie in $Q$. Hence $|r_i r_{i+1}|\le1$, and \cref{lem:sweep} makes
$r_i r_{i+1}$ an old edge. No old edge enters the interior of the swept
triangle, so $r_i r_{i+1}$ bounds the face wedge at $r_i$ on the side
of $r_i z$ toward $x$.

If $r_{i+1}\ne x$, general position forces the stopping point
$s_{i+1}$ to lie strictly between $z$ and $x$. Since $s_{i+1}$ is
inside the old edge $xy$, the new vertex lies strictly between
$r_i$ and $s_{i+1}$. The open segment from $r_{i+1}$ to $z$ is
inside the swept triangle, so it gives the next sight line in $f$.
Each new vertex is strictly closer to the line $xy$ than the
previous one, since it lies along a segment toward $xy$. Therefore
no vertex repeats, and the process ends at $x$.

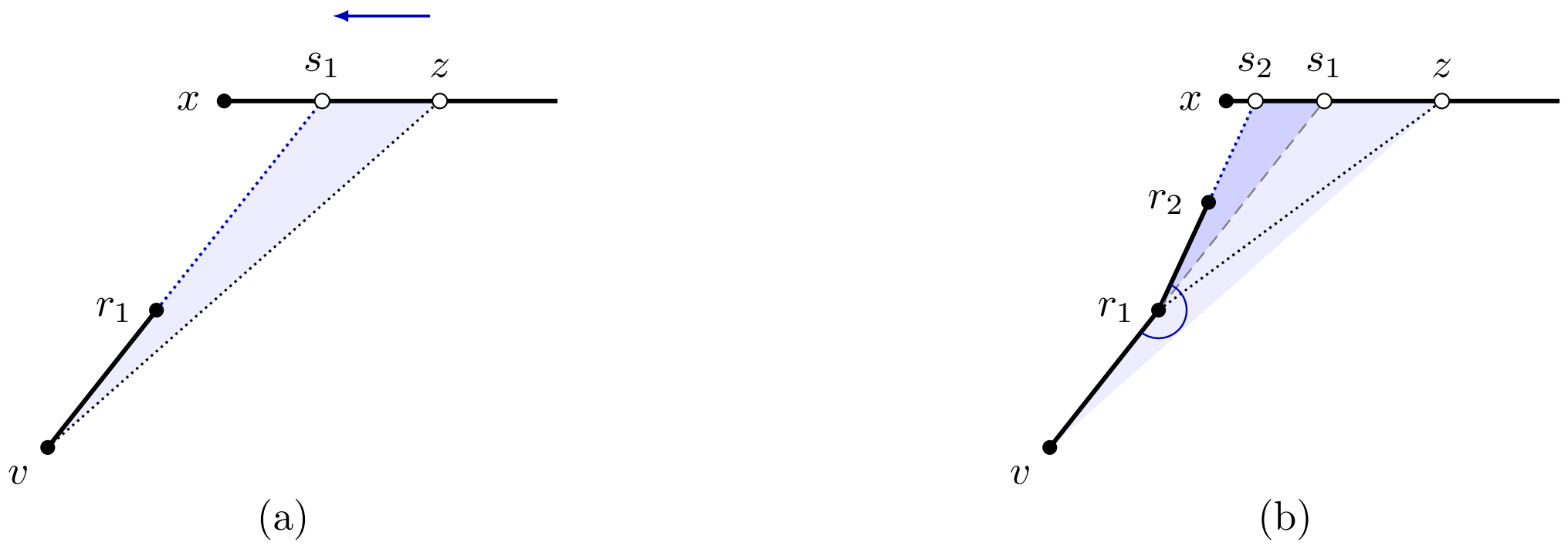
\begin{figure}[!htbp]
  \centering
  \begin{minipage}[b]{0.48\linewidth}
    \centering
    \begin{tikzpicture}[scale=5.6]
      \path (-0.35,-0.69) rectangle (0.54,0.20);
      \coordinate (x) at (0,0);
      \coordinate (z) at (0.33,0);
      \coordinate (v) at (-0.27,-0.53);
      \coordinate (s1) at (0.15,0);
      \coordinate (r1) at ($(v)!{21/53}!(s1)$);

      \fill[pocket] (v)--(s1)--(z)--cycle;
      \draw[old] (x)--(0.51,0) (v)--(r1);
      \draw[vis] (v)--(z);
      \draw[new,densely dotted] (r1)--(s1);
      \draw[new,-{Latex[length=1.4mm]}]
        ($(z)+(-0.015,0.13)$)--($(s1)+(0.015,0.13)$);

      \foreach \point in {v,r1,x}
        \node[vtx] at (\point) {};
      \foreach \point in {z,s1}
        \node[ovtx] at (\point) {};
      \node[lab,left=2pt] at (x) {$x$};
      \node[lab,above=2pt] at (s1) {$s_1$};
      \node[lab,above=2pt] at (z) {$z$};
      \node[lab,below left=1pt] at (v) {$v$};
      \node[lab,left=2pt] at (r1) {$r_1$};
      \node[lab] at (0.09,-0.64) {(a)};
    \end{tikzpicture}
  \end{minipage}\hfill
  \begin{minipage}[b]{0.48\linewidth}
    \centering
    \begin{tikzpicture}[scale=5.6]
      \path (-0.35,-0.69) rectangle (0.54,0.20);
      \coordinate (x) at (0,0);
      \coordinate (z) at (0.33,0);
      \coordinate (v) at (-0.27,-0.53);
      \coordinate (s1) at (0.15,0);
      \coordinate (r1) at ($(v)!{21/53}!(s1)$);
      \coordinate (r2) at (-0.027,-0.155);
      \path[name path=track] (x)--(z);
      \path[overlay,name path=second-sweep] (r1)--($(r1)!2.15!(r2)$);
      \path[name intersections={of=track and second-sweep,by=s2}];

      \fill[pocket] (v)--(s1)--(z)--cycle;
      \fill[blue!18] (r1)--(s1)--(s2)--cycle;
      \draw[old] (x)--(0.51,0) (v)--(r1)--(r2);
      \draw[vis] (r1)--(z);
      \draw[gray,densely dashed,line width=0.45pt] (r1)--(s1);
      \draw[new,densely dotted] (r2)--(s2);
      \draw[blue!65!black,line width=0.45pt]
        let \p1=($(v)-(r1)$), \p2=($(r2)-(r1)$),
            \n1={atan2(\y1,\x1)}, \n2={atan2(\y2,\x2)} in
        (r1) ++(\n1:0.043) arc[start angle=\n1,end angle=\n2,radius=0.043];

      \foreach \point in {v,r1,r2,x}
        \node[vtx] at (\point) {};
      \foreach \point in {z,s1,s2}
        \node[ovtx] at (\point) {};
      \node[lab,left=2pt] at (x) {$x$};
      \node[lab,above=2pt] at (s1) {$s_1$};
      \node[lab,above=2pt] at (s2) {$s_2$};
      \node[lab,above=2pt] at (z) {$z$};
      \node[lab,below left=1pt] at (v) {$v$};
      \node[lab,left=2pt] at (r1) {$r_1$};
      \node[lab,left=2pt] at (r2) {$r_2$};
      \node[lab] at (0.09,-0.64) {(b)};
    \end{tikzpicture}
  \end{minipage}
  \caption{The first sweep finds $r_1$ (a). The second finds $r_2$ and
    shows the reflex corner at $r_1$ (b).}
  \label{fig:short-vis-sweeps}
\end{figure}

At an intermediate vertex $r_i$, the previous sweep stopped on the
line through $r_{i-1},r_i,s_i$. Since $r_i$ lies in the interior of
that stopped segment, a small half-disk at $r_i$ on the side toward
$z$ is inside the previous swept triangle. This whole half-disk is
empty. The edge back to $r_{i-1}$ therefore borders the face wedge
containing $r_i z$ on one side.

The next sweep finds the other boundary of that wedge. Indeed, $r_i$
lies between $r_{i-1}$ and $s_i$, so $r_{i-1}$ is on the opposite side
of the line $r_i z$ from $s_i$ and $x$. The next sweep turns toward
$x$, away from the incoming edge. The wedge thus contains the empty
half-disk and has angle at least $\pi$. Its two boundary rays cannot
be collinear by general position, so the corner is reflex
(\cref{fig:short-vis-sweeps}(b)). At $x$, the final swept triangle
has an empty interior between the incoming edge and $xy$, giving
the convex corner at $x$ on the approached side of $xy$.

The resulting boundary arc goes from $v$ through $x$ to $y$. Its
vertices through $x$ lie in $Q\subseteq B(x,1)$, and $|xy|\le1$.
Every vertex before $x$ sees $z$ and is within distance one of
both $z$ and $x$, since these vertices lie in $Q$. The first part
of the proof therefore shows that each of them sees $y$ from its
corner on the arc. By symmetry of strict visibility, $y$ also sees
the neighbor of $x$ on the $v$-side of the arc.

The visible chord $vy$ closes the arc into a simple polygon because
the arc has distinct vertices and the chord meets the old boundary
only at its ends. The polygon lies on the approached side of $xy$,
the side on the right in the facial walk. Thus the polygon is
clockwise in face-walk order. These are the conditions of
\cref{def:proper-one-chain}. The chain is one-sided because its
center $x$ is adjacent to its endpoint $y$.

Finally, suppose $|vz|<\delta$. Since $z$ lies on $xy$, the distance
from $v$ to $xy$ is less than $\delta$. By \cref{lem:dist-short-edge},
at least one endpoint of $xy$ is within distance one of $v$. Name
that endpoint $x$. The preceding argument gives $|vy|>1$, so $x$ is
the only endpoint within distance one.
\end{proof}

\FloatBarrier

\section{Omitted Pocket Selection Proofs}\label{app:pockets}
We first prove geometric lemmas on containment, distance, and emptiness
for one-chain and two-chain pockets. We use them to show that the scan of
\cref{sec:ps-selection} produces a valid partition with empty, compatible
pockets (\cref{lem:ps-valid,thm:ps-empty}). We also prove that input
segments shorter than $\delta R$ meet nontriangular residual faces
only in corner cuts (\cref{prop:ps-corners}).

\subsection{Geometry and Emptiness of Pockets}\label{sec:pockets}

We use the chain definitions and cap tests of \cref{sec:ps-selection}.
When a proof uses unit distances, we divide coordinates by $R$ so that
$A$ is maximal in $D_1$. Scaling back gives the bounds at radius $R$.

\begin{lemma}[Shape and restriction of one-chains]
\label{lem:ps-restrict}
The pocket of a proper one-chain $C(s,c,t)$ lies in the triangle
with corners $p_s,p_c,p_t$. The one-sided restrictions
$C(i,c,c+1)$ for $s\le i<c$ and $C(c-1,c,j)$ for $c<j\le t$ are
proper, and their pockets lie in the original pocket. Shortening
a capped one-sided chain preserves its directional cap. In
particular, the center of a capped one-sided chain is active.
\end{lemma}

\begin{proof}
The pocket lies on the right along its chain. At an internal vertex
its angle is the face wedge, so only the endpoints and the center
can be convex corners. Every vertex of the convex hull of a simple
polygon is a convex corner of the polygon. Hence the hull of this
pocket is the triangle $p_sp_cp_t$.

Consider $C(i,c,c+1)$ when it differs from the full chain. Its
closing chord $p_ip_{c+1}$ is strictly visible by
\cref{def:proper-one-chain}. At least one endpoint is internal to
the full chain, so the chord starts inside the full pocket there.
Its open segment avoids the old chain by visibility. It also
avoids the full base, since the containing triangle places both
endpoints on the same closed side of that base, with at least one
strictly on that side. The chord therefore cuts off a clockwise
subpocket. The restriction inherits the distinctness, angles,
radius bound, and required sight lines. Thus it is proper. For
$C(c-1,c,j)$, the same argument uses the chord $p_{c-1}p_j$.

For a right-capped chain $C(c-1,c,t)$, each retained vertex $p_j$
lies in the triangle $p_{c-1}p_cp_t$. Consequently
\[
 |p_{c-1}p_j|
 \le \max\{|p_{c-1}p_c|,|p_{c-1}p_t|\}
 \le \delta R+|p_{c-1}p_c|.
\]
The left case is symmetric. The restriction to the ear satisfies
the corresponding cap, so its center is active.
\end{proof}

Two proper one-sided chains are compatible for a
same-center merger if they have the form $C(s,a,a+1)$ and $C(a-1,a,t)$ on the same facial walk.
Their common occurrences $a-1,a,a+1$ refer to the same positions of that walk.
They are compatible for an adjacent-center merger
if they have the form $C(s,a,b)$ and $C(a,b,t)$,
where $b=a+1$, on the same lifted facial walk.
Their common occurrences $a,b$ refer to the same
positions of that walk.

\begin{lemma}[Merging one-sided chains]
\label{lem:ps-merge}
Compatible proper chains $C(s,c,c+1)$ and
$C(c-1,c,t)$ merge into the proper one-chain
$C(s,c,t)$.
Compatible proper chains $C(s,c,c+1)$
and $C(c,c+1,t)$ merge into a
simple clockwise two-chain $C_2(s,c,c+1,t)$,
whose pocket is contained in the convex quadrilateral with vertices $p_s,p_c,p_{c+1},p_t$.
Apart from the common occurrences specified by compatibility,
the constituents share no physical vertex, and the merged
boundary has no repeated physical vertex.
\end{lemma}

\begin{proof}
By \cref{lem:ps-restrict}, each constituent pocket lies in the
triangle spanned by its endpoints and center, and its one-sided
restrictions are proper.

For a same-center merger, put $u=p_s$, $v=p_t$,
$g=p_c$, $x=p_{c-1}$, and $y=p_{c+1}$. Triangle
containment gives
\[
 x\in\operatorname{conv}\{u,g,y\},
 \qquad
 y\in\operatorname{conv}\{x,g,v\}.
\]
Substitution shows that both constituent chains lie
in $\operatorname{conv}\{u,g,v\}$. If a physical
vertex $p$ appeared on both sides outside their common
part, applying the same containment to restrictions
ending at $p$ would give
\[
 x\in\operatorname{conv}\{p,g,y\},
 \qquad
 y\in\operatorname{conv}\{x,g,p\}.
\]
Substitution would force either $x=y$ or
$x,y,p,g$ to be collinear, contrary to general
position. Thus the merged boundary is simple.
Its base $uv$ is a side of its containing triangle,
and the turn, disk, and support conditions are
inherited. Hence $C(s,c,t)$ is proper.

For adjacent centers, scale so that $R=1$ and write
$u=p_s$, $v=p_t$, $a=p_c$, and $b=p_{c+1}$.
Every vertex of the left constituent before $a$ lies in
$B(a,1)\setminus B(b,1)$. It lies in the first
disk by properness and outside the second because it
sees $b$, so maximality excludes a missing edge of
length at most $1$. Every vertex of the right constituent after $b$
lies in $B(b,1)\setminus B(a,1)$. These
disjoint sets rule out repeated physical vertices
across the two sides.
The two constituent pockets lie on the same face side of
the old edge $ab$, so $u$ and $v$ lie strictly on that
side of its supporting line. Let $d=|ab|\le1$.
The same disk inequalities
and the cosine rule give
\[
 \angle bav<\arccos(d/2)
 <\angle bau,
 \qquad
 \angle abu<\arccos(d/2)
 <\angle abv.
\]
Thus $av$ and $ub$ cross, making
$u,a,b,v$ a convex quadrilateral. Each
constituent lies in its corresponding half of this
quadrilateral. Their noncrossing old boundary closes
with the quadrilateral side $uv$ to form a simple
clockwise two-chain pocket.
\end{proof}

\FloatBarrier

To analyze what can lie inside a pocket, we first bound how
far a point of the pocket can be from the chain.

\begin{lemma}[Distance to the chain]\label{lem:thin}
Let $C$ be a proper one-chain or a two-chain, and let $p$ be a point
in its pocket. Then there are consecutive vertices $x,y$ of $C$
such that the distance from $p$ to the segment $xy$ is at most
$R/2$ for a one-chain and at most $\delta R$ for a two-chain.
\end{lemma}

\begin{proof}
Scale to $R=1$ and let $uv$ be the base. For a one-chain with center
$a$, the pocket lies in the triangle $uav$. For a two-chain with centers $a,b$,
\cref{lem:ps-merge} places the pocket in the convex quadrilateral
$uabv$. In the triangle, $|ua|,|av|\le1$ because
$u$ and $v$ are within distance one of the center $a$ by
\cref{def:proper-one-chain}. In the quadrilateral, the same condition
gives $|ua|,|ab|\le1$ in the first one-sided chain and $|bv|\le1$
in the second. We call these the short sides.

Any pocket point on a short side lies on the boundary of the pocket,
since the pocket lies in the containing polygon. The short sides
meet the base only at its endpoints, so such a point is on an edge
of $C$. If $p$ lies on an edge of $C$, its distance to that edge is
zero. Otherwise $p$ lies in the interior of the containing polygon
or on the open base. In the interior, the angles subtended at $p$ by
all sides sum to $2\pi$, and the base accounts for at most $\pi$.
On the open base, the short sides together subtend
the straight angle on the polygon side of the base.
Thus at least one short side subtends
an angle of at least $\pi/2$ in the triangle or $\pi/3$ in the
quadrilateral.

Let $de$ be such a side, with length $\ell\le1$ and midpoint $q$.
Write $r=|pq|$ and $\theta=\angle dpe$ (\cref{fig:pocket-thin}(a)).
The midpoint identity and the law of cosines give
\[
  |pd|^2+|pe|^2=2r^2+\frac{\ell^2}{2},
  \qquad
  |pd|\,|pe|\cos\theta=r^2-\frac{\ell^2}{4}.
\]
For a one-chain, the chosen side gives $\theta\ge\pi/2$. Thus
$\cos\theta\le0$, which gives $r\le\ell/2\le1/2$.

For a two-chain, the chosen side gives $\theta\ge\pi/3$. Thus
$\cos\theta\le1/2$, and
\[
  r^2-\frac{\ell^2}{4}
  \le \frac{|pd|\,|pe|}{2}
  \le \frac{|pd|^2+|pe|^2}{4}
  =\frac{r^2+\ell^2/4}{2}.
\]
Hence $r\le\delta\ell\le\delta$.

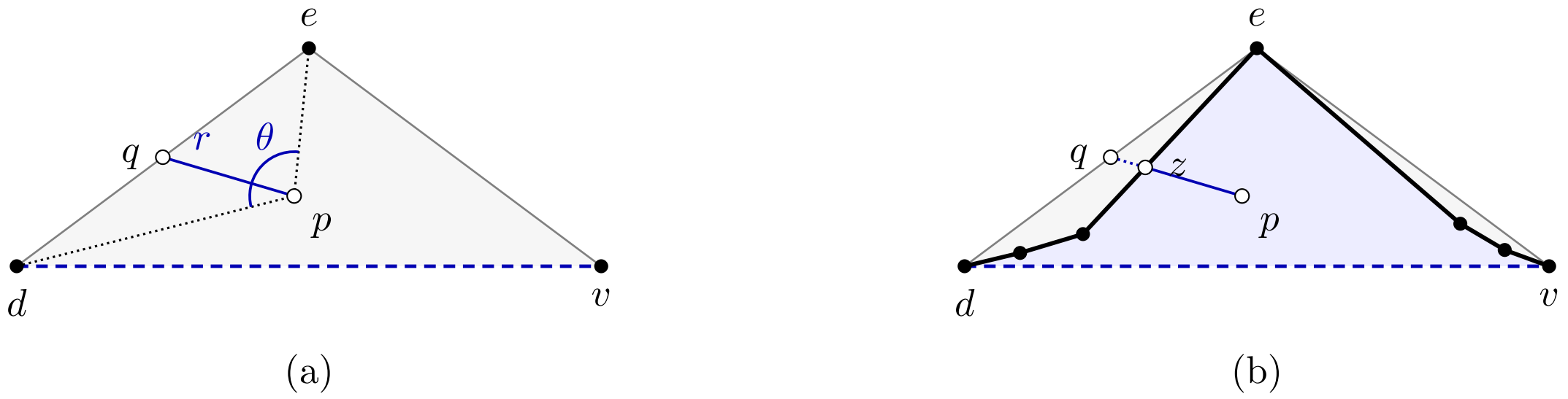
\begin{figure}[!htbp]
  \centering
  \begin{minipage}[b]{0.48\linewidth}
    \centering
    \begin{tikzpicture}[scale=3.35]
      \path (-0.98,-0.35) rectangle (0.98,0.76);
      \coordinate (d) at (-0.79,0);
      \coordinate (e) at (0,0.59);
      \coordinate (v) at (0.79,0);
      \coordinate (p) at (-0.04,0.19);
      \coordinate (q) at ($(d)!0.5!(e)$);

      \fill[gray!7] (d)--(e)--(v)--cycle;
      \draw[gray,line width=0.5pt] (d)--(e)--(v);
      \draw[base] (d)--(v);
      \draw[vis] (d)--(p)--(e);
      \draw[new] (p)--(q)
        node[lab,blue!70!black,pos=0.70,above=1pt] {$r$};
      \draw[new] let \p1=($(e)-(p)$), \p2=($(d)-(p)$),
        \n1={atan2(\y1,\x1)}, \n2={360+atan2(\y2,\x2)} in
        (p) ++(\n1:0.12) arc[start angle=\n1,end angle=\n2,radius=0.12];

      \foreach \point in {d,e,v}
        \node[vtx] at (\point) {};
      \foreach \point in {p,q}
        \node[ovtx] at (\point) {};
      \node[lab,below=2pt] at (d) {$d$};
      \node[lab,above=2pt] at (e) {$e$};
      \node[lab,below=2pt] at (v) {$v$};
      \node[lab,below right=1pt] at (p) {$p$};
      \node[lab,left=2pt] at (q) {$q$};
      \node[lab,blue!70!black] at ($(p)+(116:0.18)$) {$\theta$};
      \node[lab] at (0,-0.29) {(a)};
    \end{tikzpicture}
  \end{minipage}\hfill
  \begin{minipage}[b]{0.48\linewidth}
    \centering
    \begin{tikzpicture}[scale=3.35]
      \path (-0.98,-0.35) rectangle (0.98,0.76);
      \coordinate (d) at (-0.79,0);
      \coordinate (l) at (-0.64,0.036);
      \coordinate (x) at (-0.47,0.087);
      \coordinate (e) at (0,0.59);
      \coordinate (y) at (0.55,0.115);
      \coordinate (r) at (0.67,0.044);
      \coordinate (v) at (0.79,0);
      \coordinate (p) at (-0.04,0.19);
      \coordinate (q) at ($(d)!0.5!(e)$);
      \path[name path=to-midpoint] (p)--(q);
      \path[name path=old-side] (x)--(e);
      \path[name intersections={of=to-midpoint and old-side,by=z}];

      \fill[gray!7] (d)--(e)--(v)--cycle;
      \fill[pocket] (d)--(l)--(x)--(e)--(y)--(r)--(v)--cycle;
      \draw[gray,line width=0.5pt] (d)--(e)--(v);
      \draw[base] (d)--(v);
      \draw[old] (d)--(l)--(x)--(e)--(y)--(r)--(v);
      \draw[new] (p)--(z);
      \draw[new,densely dotted] (z)--(q);

      \foreach \point in {d,l,x,e,y,r,v}
        \node[vtx] at (\point) {};
      \foreach \point in {p,q,z}
        \node[ovtx] at (\point) {};
      \node[lab,below=2pt] at (d) {$d$};
      \node[lab,above=2pt] at (e) {$e$};
      \node[lab,below=2pt] at (v) {$v$};
      \node[lab,below right=1pt] at (p) {$p$};
      \node[lab,left=2pt] at (q) {$q$};
      \node[lab,right=2pt] at (z) {$z$};
      \node[lab] at (0,-0.29) {(b)};
    \end{tikzpicture}
  \end{minipage}
  \caption{The side $de$ has length $\ell$ and midpoint $q$ (a).
    The segment $pq$ meets the chain at $z$ (b).}
  \label{fig:pocket-thin}
\end{figure}

The segment from $p$ to $q$ starts inside the pocket. This is also
true when $p$ is on the open base, since $q$ lies strictly on the
pocket side of the line $uv$. The segment stays on that side after
it leaves $p$, so it cannot meet the base. Since $q$ is on the
boundary of the containing polygon, it cannot be interior to the
pocket. The segment therefore meets an edge $xy$ of $C$ at a point
$z$ at or before $q$ (\cref{fig:pocket-thin}(b)). It follows that
$\operatorname{dist}(p,xy)\le |pz|\le |pq|$.
\end{proof}

\begin{lemma}[One-sided emptiness]\label{lem:one-sided-empty}
The pocket of a proper one-sided chain contains only the chain
vertices among the input points, and no old edge meets its interior.
\end{lemma}

\begin{proof}
Scale to $R=1$ and let $u,v$ be the endpoints of the chain. Since the
chain is one-sided, at least one endpoint is next to the center. By
\cref{def:proper-one-chain}, that endpoint is strictly visible from
the other. Thus the open base $uv$ lies in the face and enters the
face wedge at each of the two endpoint occurrences.

An old edge cannot enter the pocket through the open base, which
lies in the face, or across an old side, since $A$ is plane. At any
internal chain vertex, the pocket angle agrees with the face wedge,
by the clockwise orientation of the pocket. At each endpoint, the
base ray splits the face wedge, and the part next to the chain edge
on the pocket side is the pocket angle. Thus at every chain vertex
the pocket angle has no old edge in its interior.

It follows that any connected component of $A$ that meets the pocket
interior lies entirely inside it. A path out of the interior would
have to cross a side or reach a chain vertex from inside the pocket,
and the preceding argument excludes both. Such a component is
different from the component containing the chain.

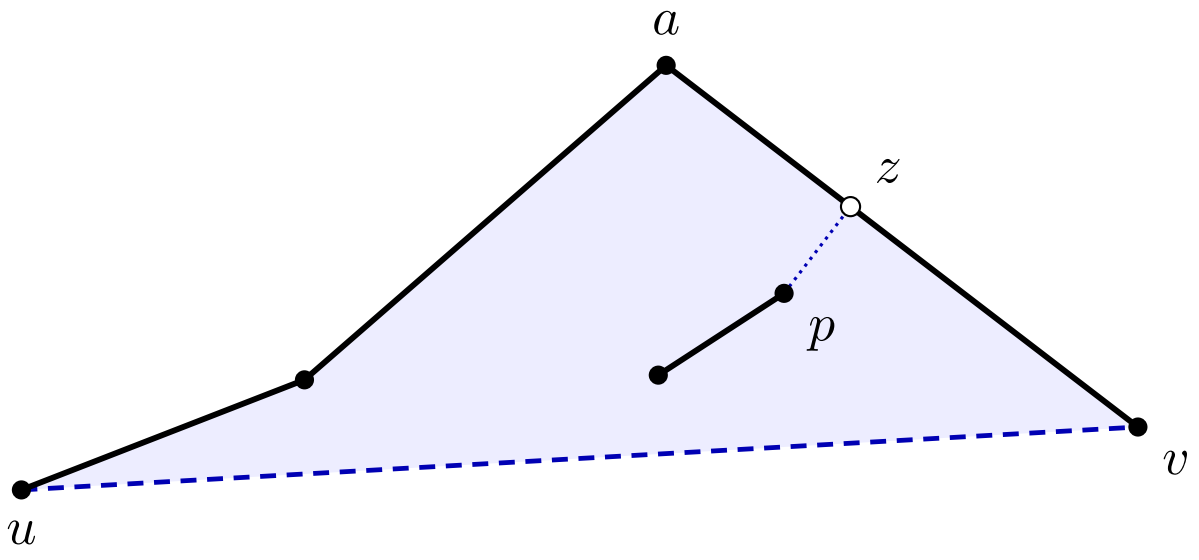
\begin{figure}[!htbp]
  \centering
  \begin{tikzpicture}[scale=5.2]
    \coordinate (u) at (-0.82,0);
    \coordinate (x) at (-0.46,0.14);
    \coordinate (a) at (0,0.54);
    \coordinate (v) at (0.60,0.08);
    \coordinate (p) at (0.15,0.25);
    \coordinate (w) at (-0.01,0.146);
    \coordinate (z) at ($(a)!(p)!(v)$);

    \fill[pocket] (u)--(x)--(a)--(v)--cycle;
    \draw[base] (u)--(v);
    \draw[old] (u)--(x)--(a)--(v) (w)--(p);
    \draw[vis,blue!70!black] (p)--(z);

    \foreach \point in {u,x,a,v,p,w}
      \node[vtx] at (\point) {};
    \node[ovtx] at (z) {};
    \node[lab,below=2pt] at (u) {$u$};
    \node[lab,above=2pt] at (a) {$a$};
    \node[lab,below right=1pt] at (v) {$v$};
    \node[lab,below right=1pt] at (p) {$p$};
    \node[lab,above right=1pt] at (z) {$z$};
  \end{tikzpicture}
  \caption{A hypothetical interior component comes within $1/2$ of a chain edge.}
  \label{fig:pocket-one-sided-empty}
\end{figure}

If $p$ is a point of such a component, \cref{lem:thin} gives a point
$z$ on an edge of the chain with $|pz|\le1/2$
(\cref{fig:pocket-one-sided-empty}). This contradicts
\cref{lem:separation}, which puts points of different components more
than $\delta>1/2$ apart. Hence the pocket interior contains no points
of $A$. Its boundary has no additional input vertices, by strict
visibility along the base and general position along the old sides.
\end{proof}

\FloatBarrier

We next prove that every proper one-chain pocket is empty.

\begin{lemma}[One-chain emptiness]\label{lem:ps-one-empty}
Let $Q$ be the pocket of a proper one-chain. Then the only input
vertices in $Q$ are the vertices of the chain, and no old edge meets
the interior of $Q$.
\end{lemma}

\begin{proof}
Scale to $R=1$ and write the chain as $u,\ldots,x,a,y,\ldots,v$,
where $a$ is the center and $x,y$ are its neighbors. If $u=x$ or $v=y$, the chain is
one-sided and \cref{lem:one-sided-empty} applies. Assume
$u\ne x$ and $v\ne y$.

The restrictions from $u$ to $y$ and from $x$ to $v$ are proper
one-sided chains whose pockets lie in $Q$, by \cref{lem:ps-restrict}.
Their interiors are empty by \cref{lem:one-sided-empty}. Their bases
$uy$ and $xv$ lie inside $Q$ between their endpoints. By the
visibility condition in \cref{def:proper-one-chain}, both open
segments also lie in the face.

Cutting $Q$ along $uy$ puts $x$ and $v$ on the boundaries of different
pieces. The chord $xv$ runs between those pieces through the interior
of $Q$, so it crosses the cut at a point $o$. The two one-sided
pockets cover $Q$ outside the triangle $uov$
(\cref{fig:one-chain-gap}). Thus every point of $A$ in the interior
of $Q$ lies in that triangle.

\colorlet{pocketgap}{green!55!black!23}
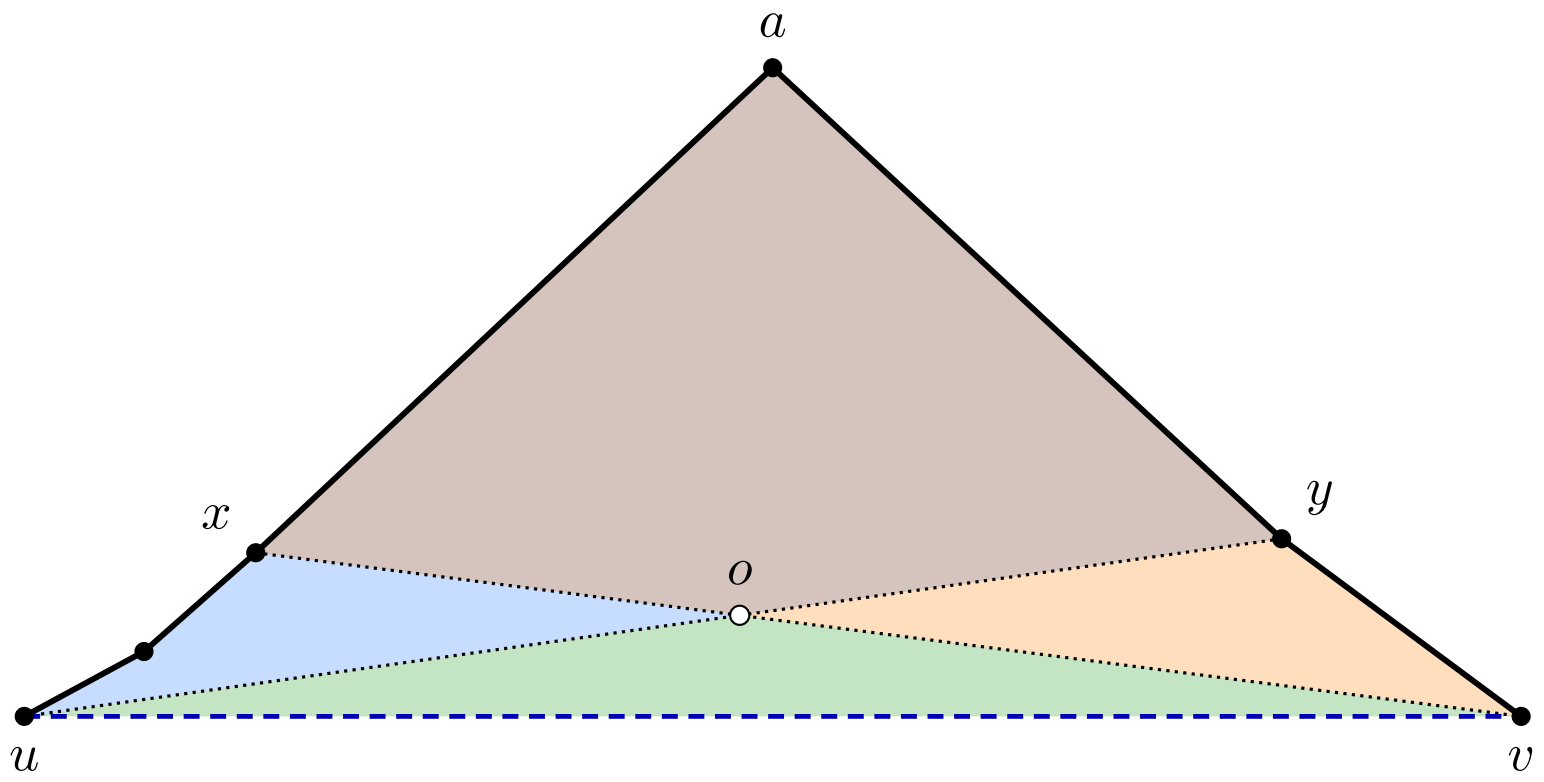
\begin{figure}[!htbp]
  \centering
  \begin{tikzpicture}[scale=6.6]
    \coordinate (u) at (-0.75,0);
    \coordinate (w) at (-0.63,0.065);
    \coordinate (x) at (-0.518,0.164);
    \coordinate (a) at (0,0.65);
    \coordinate (y) at (0.51,0.178);
    \coordinate (v) at (0.75,0);
    \path[name path=left-chord] (u)--(y);
    \path[name path=right-chord] (x)--(v);
    \path[name intersections={of=left-chord and right-chord,by=o}];

    \fill[pocketgap] (u)--(o)--(v)--cycle;
    \fill[blue!60!cyan,opacity=0.22] (u)--(w)--(x)--(a)--(y)--cycle;
    \fill[orange,opacity=0.26] (x)--(a)--(y)--(v)--cycle;
    \draw[vis] (u)--(y) (x)--(v);
    \draw[base] (u)--(v);
    \draw[old] (u)--(w)--(x)--(a)--(y)--(v);

    \foreach \point in {u,w,x,a,y,v}
      \node[vtx] at (\point) {};
    \node[ovtx] at (o) {};
    \node[lab,below=2pt] at (u) {$u$};
    \node[lab,above left=1pt] at (x) {$x$};
    \node[lab,above=2pt] at (a) {$a$};
    \node[lab,above right=1pt] at (y) {$y$};
    \node[lab,below=2pt] at (v) {$v$};
    \node[lab,above=2pt] at (o) {$o$};
  \end{tikzpicture}
  \caption{The left pocket is blue, the right pocket is orange, and the triangle $uov$ is green.}
  \label{fig:one-chain-gap}
\end{figure}

Let $S$ be the set of input vertices in the interior of $Q$, and
therefore in the triangle $uov$. Set
$H=\operatorname{conv}(S\cup\{u,v\})$. Consider an old edge $e$
meeting the interior of $Q$. It can meet the boundary of $uov$ only
on $uv$, because the proof of \cref{lem:one-sided-empty} shows that
the open bases $uy$ and $xv$ lie in the face.
If neither endpoint of $e$ were in $S$, the part of $e$ in the
triangle would run between two points of $uv$. That segment would
lie along $uv$ and could not reach the interior of $Q$.
Thus at least one endpoint of $e$ lies in $S$.

We claim that $H$ contains the portion of every old edge in the
interior of $Q$.
Write $e=bc$ with $b\in S$. If the other endpoint $c$
also belongs to $S$, then the whole edge $bc$ lies in $H$.
Otherwise, let $q$ be where $bc$ meets $uv$. The part of $bc$ in
the triangle is then the segment $bq$ (\cref{fig:one-chain-hull}(a)).
Since $b\in S$ and the entire base $uv$ belongs to $H$, both $b$
and $q$ belong to $H$. By convexity, $bq$ lies in $H$.

Suppose $S$ is nonempty. The segment $uv$ is a side of $H$ because
$S$ lies strictly on the pocket side of its line. Follow the rest of
the hull boundary from $u$ to $v$. Let $p$ be the first vertex after
$u$ and $r$ the last vertex before $v$. The two may coincide.

\begin{figure}[!htbp]
  \centering
  \begin{minipage}[b]{0.48\linewidth}
    \centering
    \begin{tikzpicture}[scale=8.7]
      \path (-0.34,-0.223) rectangle (0.37,0.341);
      \coordinate (u) at (-0.75,0);
      \coordinate (v) at (0.75,0);
      \coordinate (p) at (-0.22,0.062);
      \coordinate (r) at (0.24,0.056);
      \coordinate (b) at (0.05,0.041);
      \coordinate (c) at (0.28,-0.071);
      \path[name path=old-edge] (b)--(c);
      \path[overlay,name path=hull-base] (u)--(v);
      \path[name intersections={of=old-edge and hull-base,by=q}];

      \begin{scope}
        \clip (-0.30,-0.085) rectangle (0.34,0.11);
        \fill[pocketgap] (u)--(p)--(r)--(v)--cycle;
        \draw[base] (u)--(v);
        \draw[gray,line width=0.55pt] (u)--(p)--(r)--(v);
      \end{scope}
      \draw[old] (b)--(c);

      \node[vtx] at (b) {};
      \node[vtx] at (c) {};
      \node[ovtx] at (q) {};
      \node[lab,above left=1pt] at (b) {$b$};
      \node[lab,right=2pt] at (c) {$c$};
      \node[lab,above right=1pt] at (q) {$q$};
      \node[lab] at (-0.13,0.03) {$H$};
      \node[lab,below=1pt] at (-0.24,0) {$uv$};
      \node[lab] at (0.015,-0.202) {(a)};
    \end{tikzpicture}
  \end{minipage}\hfill
  \begin{minipage}[b]{0.48\linewidth}
    \centering
    \begin{tikzpicture}[scale=3.65]
      \path (-0.88,-0.53) rectangle (0.88,0.81);
      \coordinate (u) at (-0.75,0);
      \coordinate (v) at (0.75,0);
      \coordinate (a) at (0,0.65);
      \coordinate (p) at (-0.53,0.142);
      \coordinate (r) at (-0.32,0.229);
      \coordinate (m) at ($(u)!0.5!(v)$);

      \fill[pocketgap] (u)--(p)--(r)--(v)--cycle;
      \draw[gray,line width=0.55pt] (u)--(a)--(v);
      \draw[disk,gray!70!black,line width=0.55pt]
        (u) ++(-14:1) arc[start angle=-14,end angle=34,radius=1];
      \draw[disk,gray!70!black,line width=0.55pt]
        (v) ++(146:1) arc[start angle=146,end angle=194,radius=1];
      \draw[gray,densely dotted,line width=0.5pt]
        ($(m)+(0,-0.11)$)--($(m)+(0,0.51)$);
      \draw[base] (u)--(v);
      \draw[gray,line width=0.55pt] (p)--(r)--(v);
      \draw[new] (u)--(p);

      \foreach \point in {u,p,r,v,a}
        \node[vtx] at (\point) {};
      \node[lab,above=2pt] at (a) {$a$};
      \node[lab,below=2pt] at (u) {$u$};
      \node[lab,below right=1pt] at (p) {$p$};
      \node[lab,above=2pt] at (r) {$r$};
      \node[lab,below=2pt] at (v) {$v$};
      \node[lab] at (-0.10,0.080) {$H$};
      \node[lab,black!75,below left=1pt] at ($(v)+(194:1)$) {$B(v,1)$};
      \node[lab,black!75,below right=1pt] at ($(u)+(-14:1)$) {$B(u,1)$};
      \node[lab] at (0,-0.48) {(b)};
    \end{tikzpicture}
  \end{minipage}
  \caption{$bq$ lies in $H$ (a). In (b), $r$ lies outside $B(v,1)$,
    and $|up|\le1$.}
  \label{fig:one-chain-hull}
\end{figure}
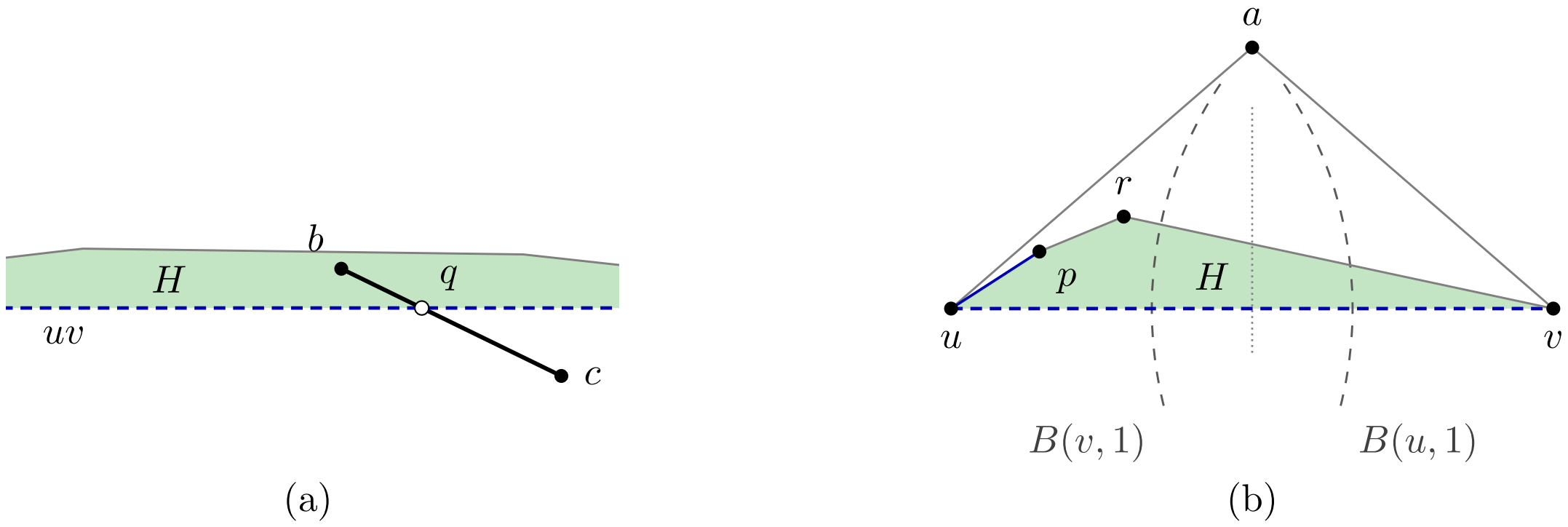

We claim that at least one of the hull edges $up$ and $rv$ has
length at most one.
The perpendicular bisector of $uv$ meets the convex polygon $H$ in
a segment with one endpoint at the midpoint of $uv$. The boundary
path of $H$ from $u$ to $v$ away from the base therefore
crosses the bisector just once.
Since $H$ lies in the triangle $uav$ and $|ua|,|av|\le1$, we can
apply \cref{lem:clipped} to that triangle. If $p$ is at least as
close to $u$ as to $v$, the lemma gives $|up|\le1$. Otherwise the
path has crossed to the $v$-side of the bisector by the time it
reaches $p$. Since $r$ is $p$ or follows it along the path, $r$ is
on the same side and the lemma gives $|rv|\le1$
(\cref{fig:one-chain-hull}(b) illustrates the first case).

Without loss of generality, assume $|up|\le1$.
We show that $up$ is unobstructed. Since $p\in S$, the segment $up$
lies inside the triangle $uov$ between its endpoints.
Suppose an old edge $e=bc$ properly crosses $up$. The crossing lies
inside $Q$, so the earlier argument gives an endpoint $b\in S$.
Let $\ell$ be the line through $up$. Since $up$ is a side of $H$,
the hull lies in the closed half-plane bounded by $\ell$ that
contains $v$.

If $c\in S$, the crossing puts $b$ and $c$ on opposite sides
of $\ell$. Since $b\in H$, the vertex $c$ lies on the other side of
$\ell$ from $v$.

If $c\notin S$, the portion of $bc$ in $uov$ is $bq$, where
$q$ is the point where $bc$ meets $uv$. The crossing with $up$ lies
between $b$ and $q$, since it occurs inside the triangle. As $q$ is
on the base $uv$ in $H$, the vertex $b$ lies on the other side of
$\ell$ from $v$ (\cref{fig:one-chain-crossing}).

In either case a vertex of $S$ lies on the other side of
$\ell$ from $v$, contradicting $S\subseteq H$. General position
also excludes an input vertex between $u$ and $p$. Thus $up$ is
unobstructed, and maximality makes it an old edge.

\begin{figure}[!htbp]
  \centering
  \begin{tikzpicture}[scale=2.2]
    \coordinate (u) at (0,0);
    \coordinate (a) at (2.02,1.58);
    \coordinate (p) at (1.60,0.63);
    \coordinate (h1) at (2.17,0.75);
    \coordinate (h2) at (2.78,0.75);
    \coordinate (v) at (4.30,0);
    \coordinate (b) at (0.98,0.60);
    \coordinate (c) at (1.65,-0.43);
    \coordinate (line-left) at ($(u)!-0.20!(p)$);
    \coordinate (line-right) at ($(u)!2.17!(p)$);

    \begin{scope}
      \clip (-0.02,-0.02) rectangle (3.45,0.83);
      \fill[pocketgap] (u)--(p)--(h1)--(h2)--(v)--cycle;
      \draw[gray!70!black,line width=0.7pt] (p)--(h1)--(h2)--(v);
      \draw[base] (u)--(v);
    \end{scope}
    \draw[gray,line width=0.6pt] (u)--(a);
    \draw[gray!75!black,densely dashed,line width=0.55pt]
      (line-left)--(line-right);
    \foreach \t in {1.53,1.64,1.75,1.86,1.97,2.08}
      \draw[gray!75!black,line width=0.45pt]
        ($(u)!\t!(p)$)--++(-60:0.17);
    \draw[new,line width=0.95pt] (u)--(p);
    \draw[comp] (b)--(c) node[lab,red!75!black,pos=0.48,right=2pt] {$e$};

    \foreach \point in {u,p,a,h1,h2}
      \node[vtx] at (\point) {};
    \foreach \point in {b,c}
      \node[vtx,fill=red!75!black] at (\point) {};
    \node[lab,below left=1pt] at (u) {$u$};
    \node[lab,above=2pt] at (a) {$a$};
    \node[lab,above left=1pt] at (p) {$p$};
    \node[lab,red!75!black,above right=1pt] at (b) {$b$};
    \node[lab,red!75!black,below right=1pt] at (c) {$c$};
    \node[lab,above right=1pt] at (line-right) {$\ell$};
    \node[lab,below=2pt] at (2.92,0) {$uv$};
    \node[lab] at (2.24,0.36) {$H$};
  \end{tikzpicture}
  \caption{The edge $e=bc$ crosses $uv$ and $up$. The hatching marks
    the half-plane containing $H$.}
  \label{fig:one-chain-crossing}
\end{figure}
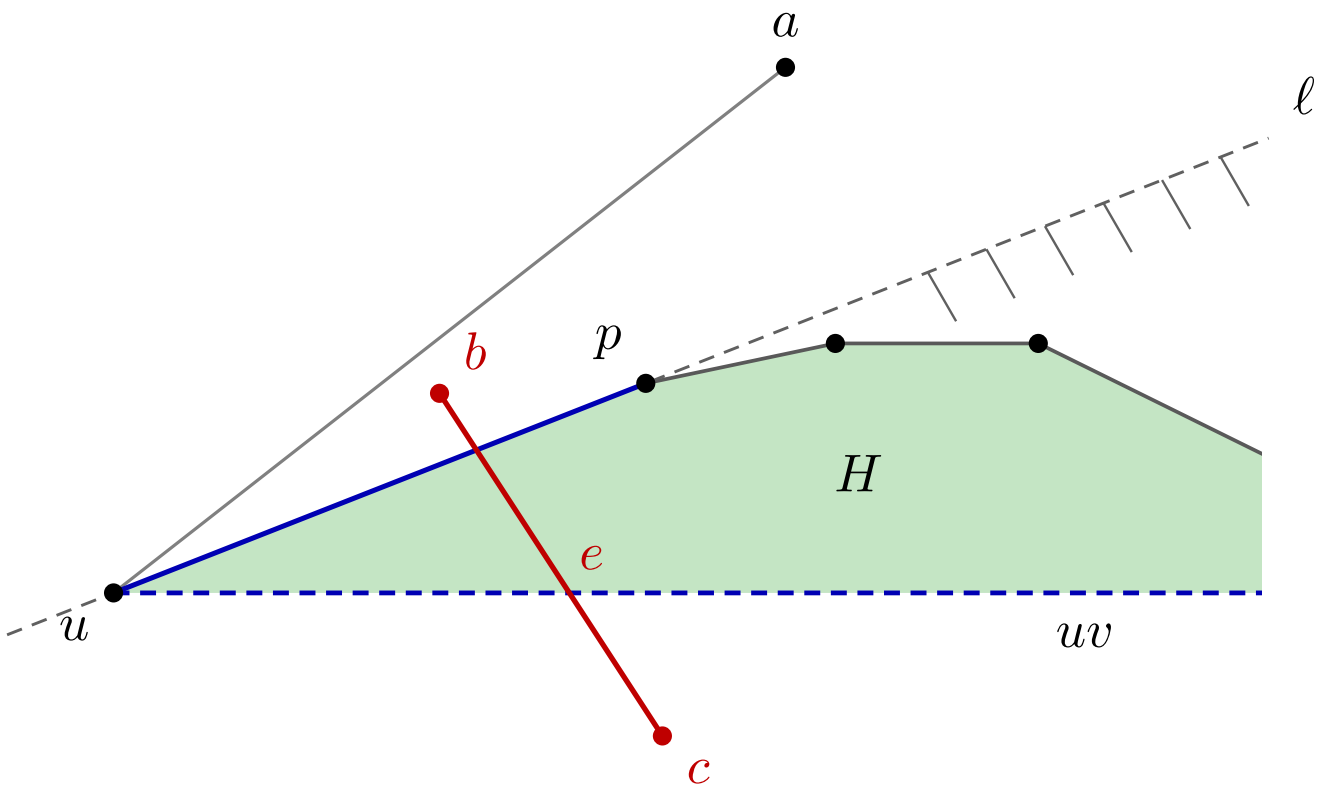

We now use the edge $up$ to show that no vertex lies in the interior
of $Q$.
Let $w$ be the successor of $u$ on the chain. The pocket angle at
$u$ is convex because $Q$ fits inside the triangle $uav$. Inside
that angle, the rays from $u$ toward $v$, $p$, $y$, and $w$ occur in
that order (\cref{fig:one-chain-corner}(a)).
Indeed, the chord $uy$ runs into the pocket and $p$ lies
inside the triangle $uov$. The sector between $up$ and $uw$ is
therefore inside the pocket near $u$ and on the opposite side of
the line through $up$ from $H$. We showed that every portion of an
old edge in the interior of $Q$ lies in $H$, so no old edge can
leave $u$ into this sector.

The sector lies to the right of the directed chain edge $uw$, on
the side of the chain's face. Since $up$ is an old edge and no other
edge leaves $u$ into the sector, the boundary walk of this face
enters $u$ along $pu$ and leaves along $uw$. The sector lies inside
the convex pocket angle, so the face angle at $u$ is less than $\pi$.
Applying \cref{lem:ears} to the consecutive vertices $p,u,w$ of this
nontriangular face gives $|pw|>1$.

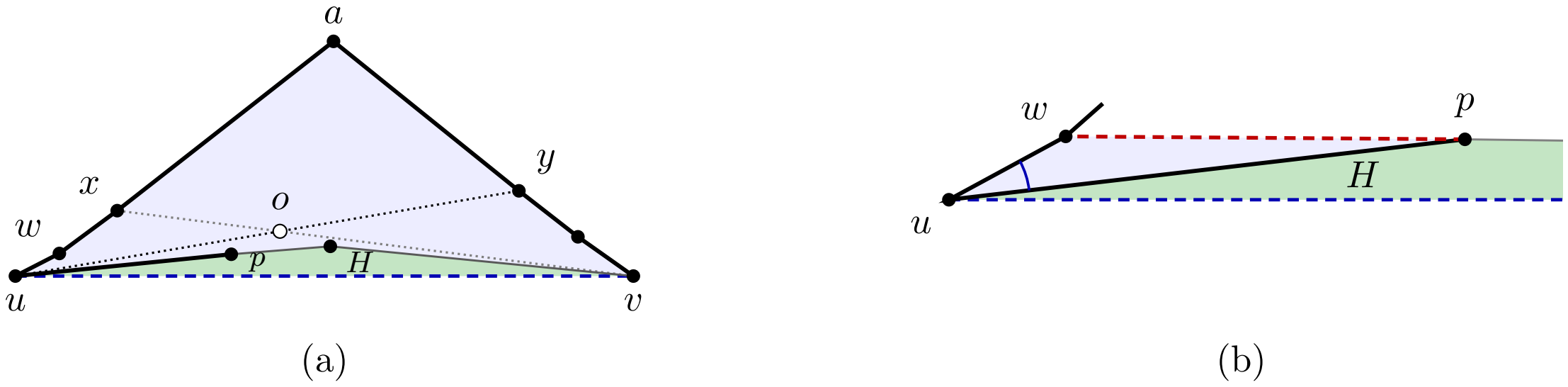
\begin{figure}[!htbp]
  \centering
  \begin{minipage}[b]{0.48\linewidth}
    \centering
    \begin{tikzpicture}[scale=3.7]
      \path (-0.88,-0.25) rectangle (0.88,0.72);
      \coordinate (u) at (-0.78,0);
      \coordinate (w) at (-0.669,0.057);
      \coordinate (x) at (-0.523,0.165);
      \coordinate (a) at (0.023,0.592);
      \coordinate (y) at (0.491,0.215);
      \coordinate (t) at (0.64,0.099);
      \coordinate (v) at (0.78,0);
      \coordinate (p) at (-0.235,0.055);
      \coordinate (r) at (0.015,0.075);
      \path[name path=left-chord] (u)--(y);
      \path[name path=right-chord] (x)--(v);
      \path[name intersections={of=left-chord and right-chord,by=o}];

      \fill[pocket] (u)--(w)--(x)--(a)--(y)--(t)--(v)--cycle;
      \fill[pocketgap] (u)--(p)--(r)--(v)--cycle;
      \draw[base] (u)--(v);
      \draw[vis,gray] (x)--(v);
      \draw[vis] (u)--(y);
      \draw[gray!70!black,line width=0.55pt] (p)--(r)--(v);
      \draw[old] (u)--(w)--(x)--(a)--(y)--(t)--(v) (u)--(p);

      \foreach \point in {u,w,x,a,y,t,v,p,r}
        \node[vtx] at (\point) {};
      \node[ovtx] at (o) {};
      \node[lab,below=1pt] at (u) {$u$};
      \node[lab,above left=1pt] at (w) {$w$};
      \node[lab,above left=1pt] at (x) {$x$};
      \node[lab,above=1pt] at (a) {$a$};
      \node[lab,above right=1pt] at (y) {$y$};
      \node[lab,below=1pt] at (v) {$v$};
      \node[lab,above=2pt] at (o) {$o$};
      \node[lab,font=\scriptsize] at ($(p)+(0.066,-0.020)$) {$p$};
      \node[lab,font=\scriptsize] at (0.09,0.035) {$H$};
      \node[lab] at (0,-0.217) {(a)};
    \end{tikzpicture}
  \end{minipage}\hfill
  \begin{minipage}[b]{0.48\linewidth}
    \centering
    \begin{tikzpicture}[scale=9.1]
      \path (-0.06,-0.18) rectangle (0.665,0.213);
      \coordinate (u) at (0,0);
      \coordinate (w) at (0.12,0.065);
      \coordinate (x) at (0.232,0.164);
      \coordinate (p) at (0.53,0.062);
      \coordinate (r) at (0.99,0.056);
      \coordinate (v) at (1.50,0);

      \begin{scope}
        \clip (0,-0.015) rectangle (0.63,0.15);
        \fill[pocketgap] (u)--(p)--(r)--(v)--cycle;
        \draw[base] (u)--(v);
        \draw[gray,line width=0.55pt] (p)--(r);
      \end{scope}
      \fill[pocket] (p)--(u)--(w)--cycle;
      \draw[old] (p)--(u)--(w)--($(w)!0.34!(x)$);
      \draw[comp,densely dashed] (p)--(w);
      \draw[new] let \p1=($(p)-(u)$), \p2=($(w)-(u)$),
        \n1={atan2(\y1,\x1)}, \n2={atan2(\y2,\x2)} in
        (u) ++(\n1:0.083) arc[start angle=\n1,end angle=\n2,radius=0.083];

      \foreach \point in {p,u,w}
        \node[vtx] at (\point) {};
      \node[lab,below left=1pt] at (u) {$u$};
      \node[lab,above left=1pt] at (w) {$w$};
      \node[lab,above=2pt] at (p) {$p$};
      \node[lab] at (0.425,0.026) {$H$};
      \node[lab] at (0.30,-0.1665) {(b)};
    \end{tikzpicture}
  \end{minipage}
  \caption{The ray order at $u$ in the pocket (a) and the convex corner with $|pw|\le1$ (b).}
  \label{fig:one-chain-corner}
\end{figure}

The triangle $uav$ contains both $p$ and $w$. We chose $p$ with
$|up|\le1$, and $|uw|\le1$ because $uw$ is an old edge. Thus both
vertices lie in $uav\cap B(u,1)$, which has diameter at most one by
\cref{lem:clipped}. This gives $|pw|\le1$
(\cref{fig:one-chain-corner}(b)), contradicting $|pw|>1$.

It follows that $S$ is empty. An old edge meeting the interior of $Q$
would have an endpoint in $S$, so no old edge meets that interior.
By general position the chain vertices are the only input vertices
on the boundary of $Q$.
\end{proof}

\FloatBarrier

\begin{lemma}[Boundary obstruction to emptiness]
\label{lem:ps-obstruction}
Suppose a two-chain $C_2(s,c,c+1,t)$ contains an input point in its interior.
Then the endpoint between $p_s,p_t$ that is farther from the line $p_cp_{c+1}$ must be active.
If it is $p_s$, its predecessor in the old facial walk is reflex, and
if it is $p_t$, its successor is reflex.
In a tie, either endpoint may be chosen.
\end{lemma}

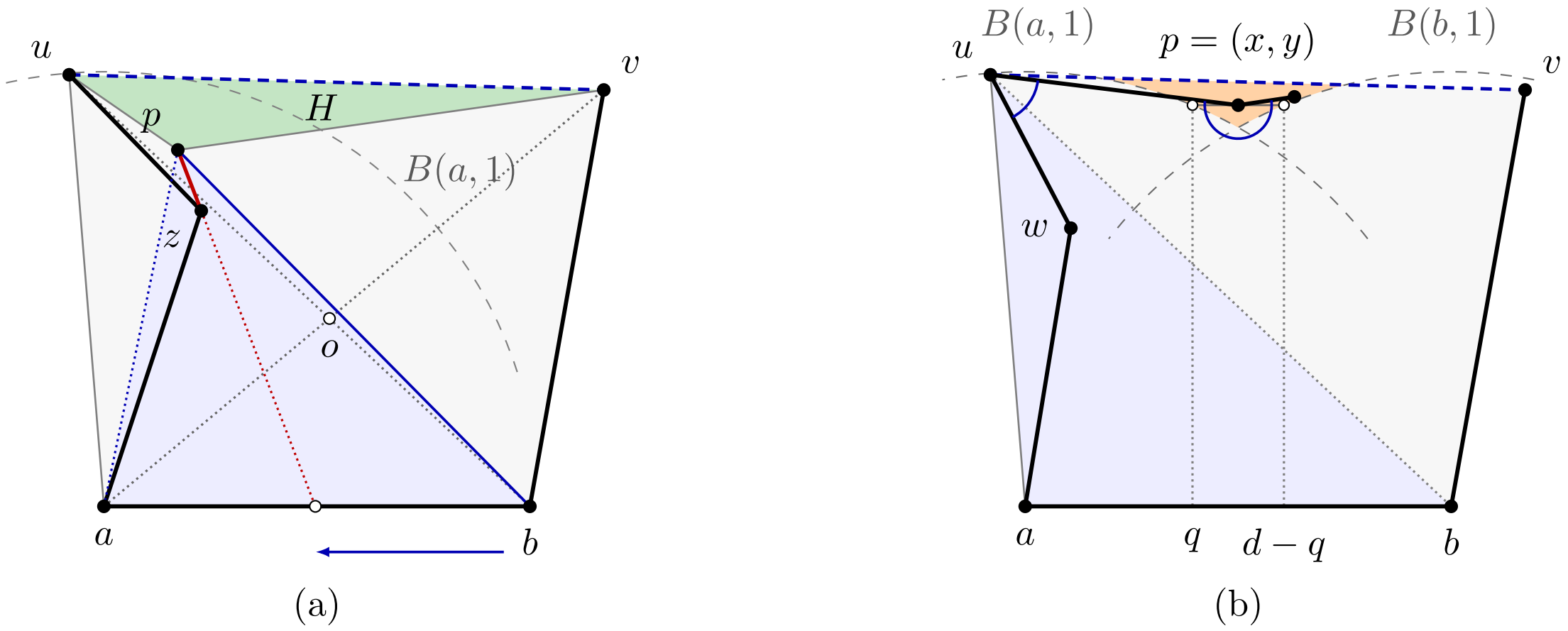
\begin{figure}[!htbp]
  \centering
  \begin{minipage}[b]{0.48\linewidth}
    \centering
    \begin{tikzpicture}[scale=4.05]
      \path (-0.26,-0.27) rectangle (1.34,1.18);
      \coordinate (a) at (0,0);
      \coordinate (b) at (0.98,0);
      \coordinate (u) at (-0.08,0.993);
      \coordinate (v) at (1.15,0.958);
      \coordinate (p) at (0.17,0.82);
      \coordinate (z) at (0.224,0.68);
      \path[name path=left-base] (u)--(b);
      \path[name path=right-base] (a)--(v);
      \path[name intersections={of=left-base and right-base,by=o}];
      \path[name path=center-edge] (a)--(b);
      \path[name path=stopping-ray] (p)--($(p)!7!(z)$);
      \path[name intersections={of=center-edge and stopping-ray,by=stop}];

      \fill[gray!6] (u)--(a)--(b)--(v)--cycle;
      \fill[pocket] (a)--(b)--(p)--cycle;
      \fill[green!55!black!23] (u)--(p)--(v)--cycle;
      \draw[disk] (a) ++(18:1) arc[start angle=18,end angle=104,radius=1];
      \draw[gray,line width=0.5pt] (u)--(a) (u)--(p)--(v);
      \draw[vis,gray!80!black] (u)--(b) (a)--(v);
      \draw[base] (u)--(v);
      \draw[old] (u)--(z)--(a)--(b)--(v);
      \draw[new] (b)--(p);
      \draw[vis,blue!70!black] (a)--(p);
      \draw[comp] (p)--(z);
      \draw[vis,red!75!black] (z)--(stop);
      \draw[new,-{Latex[length=1.3mm]}]
        ($(b)+(-0.06,-0.105)$)--($(stop)+(0,-0.105)$);

      \foreach \point in {a,b,u,v,p,z}
        \node[vtx] at (\point) {};
      \node[ovtx,minimum size=3pt] at (o) {};
      \node[ovtx,minimum size=3pt] at (stop) {};
      \node[lab,below=2pt] at (a) {$a$};
      \node[lab,below=2pt] at (b) {$b$};
      \node[lab,above left=1pt] at (u) {$u$};
      \node[lab,above right=1pt] at (v) {$v$};
      \node[lab,above left=1pt] at (p) {$p$};
      \node[lab,below left=2pt] at (z) {$z$};
      \node[lab,below=2pt] at (o) {$o$};
      \node[lab] at (0.50,0.918) {$H$};
      \node[lab,gray!70!black] at (0.82,0.77) {$B(a,1)$};
      \node[lab] at (0.49,-0.23) {(a)};
    \end{tikzpicture}
  \end{minipage}\hfill
  \begin{minipage}[b]{0.48\linewidth}
    \centering
    \begin{tikzpicture}[scale=4.05]
      \path (-0.26,-0.27) rectangle (1.34,1.18);
      \def\centerdistance{0.98}
      \def\sliceheight{0.923}
      \pgfmathsetmacro{\slicehalfwidth}{sqrt(1-\sliceheight^2)}
      \pgfmathsetmacro{\diskcrossingangle}{acos(\centerdistance/2)}
      \coordinate (a) at (0,0);
      \coordinate (b) at (\centerdistance,0);
      \coordinate (u) at (-0.08,0.993);
      \coordinate (v) at (1.15,0.958);
      \coordinate (p) at (0.49,\sliceheight);
      \coordinate (w) at (0.105,0.64);
      \coordinate (qmark) at (\slicehalfwidth,0);
      \coordinate (dqmark) at ({\centerdistance-\slicehalfwidth},0);
      \coordinate (left-cut) at ($(qmark)+(0,\sliceheight)$);
      \coordinate (right-cut) at ($(dqmark)+(0,\sliceheight)$);
      \coordinate (hull-side) at ($(p)!0.34!(v)$);
      \coordinate (ray-end) at ($(hull-side)!0.12!(u)$);

      \fill[gray!6] (u)--(a)--(b)--(v)--cycle;
      \fill[pocket] (u)--(a)--(b)--cycle;
      \begin{scope}
        \clip (u)--(a)--(b)--(v)--cycle;
        \fill[orange!35] (a) ++(\diskcrossingangle:1)
          arc[start angle=\diskcrossingangle,end angle=90,radius=1]
          -- ($(b)+(0,1)$)
          arc[start angle=90,end angle={180-\diskcrossingangle},radius=1]
          -- cycle;
      \end{scope}
      \draw[disk,gray!85!black] (a) ++(38:1)
        arc[start angle=38,end angle=101,radius=1];
      \draw[disk,gray!85!black] (b) ++(79:1)
        arc[start angle=79,end angle=142,radius=1];
      \draw[gray,line width=0.5pt] (u)--(a);
      \draw[vis,gray] (u)--(b) (left-cut)--(qmark) (right-cut)--(dqmark);
      \draw[gray!80!black,line width=0.5pt] (left-cut)--(right-cut);
      \draw[base] (u)--(v);
      \draw[old] (u)--(w)--(a)--(b)--(v) (u)--(p)--(ray-end);
      \draw[new] let \p1=($(w)-(u)$), \p2=($(p)-(u)$),
        \n1={atan2(\y1,\x1)}, \n2={atan2(\y2,\x2)} in
        (u) ++(\n1:0.11) arc[start angle=\n1,end angle=\n2,radius=0.11];
      \draw[new] let \p1=($(u)-(p)$), \p2=($(ray-end)-(p)$),
        \n1={atan2(\y1,\x1)}, \n2={atan2(\y2,\x2)+360} in
        (p) ++(\n1:0.077) arc[start angle=\n1,end angle=\n2,radius=0.077];

      \foreach \point in {a,b,u,v,p,w,ray-end}
        \node[vtx] at (\point) {};
      \foreach \point in {left-cut,right-cut}
        \node[ovtx,minimum size=2.7pt] at (\point) {};
      \node[lab,below=2pt] at (a) {$a$};
      \node[lab,below=2pt] at (b) {$b$};
      \node[lab,below=2pt] at (qmark) {$q$};
      \node[lab,below=2pt] at (dqmark) {$d-q$};
      \node[lab,above left=1pt] at (u) {$u$};
      \node[lab,above right=1pt] at (v) {$v$};
      \node[lab,above=8pt] at (p) {$p=(x,y)$};
      \node[lab,left=2pt] at (w) {$w$};
      \node[lab,gray!70!black] at (0.03,1.105) {$B(a,1)$};
      \node[lab,gray!70!black] at (0.96,1.105) {$B(b,1)$};
      \node[lab] at (0.49,-0.23) {(b)};
    \end{tikzpicture}
  \end{minipage}
  \caption{Black edges are old, and dashed blue $uv$ is the base.
    In (a), the dotted chords $ub$ and $av$ meet at $o$. The green hull
    $H\subseteq\triangle uov$ has first exposed vertex $p$ after $u$,
    and the light blue triangle $abp$ lies in $B(a,1)$. The arrow shows
    the endpoint sliding from $b$ toward $a$. The sweep first hits $z$
    on the left chain, with $pz$ shown in red.
    In (b), $p=(x,y)$ lies in the orange gap between the unit
    disks. The slice at height $y$ has endpoints at $x$-coordinates
    $q=\sqrt{1-y^2}$ and $d-q$. The blue arcs mark the convex corner
    $puw$ and the reflex corner at $p$ along the old edge $up$.}
  \label{fig:two-chain-obstruction}
\end{figure}

\begin{proof}
Let $a = p_c$, $b = p_{c+1}$, $u = p_s$ and $v = p_t$.
Scale so that $R=1$, and orient the central edge with
$a=(0,0)$ and $b=(d,0)$, where $0<d\le 1$. The outer endpoints
$u,v$ lie above the line $ab$. Suppose first that $u$ is at least
as high as $v$. Let $o$ be the intersection of the lines $ub$ and $av$.

Let $S$ be the input points inside the pocket and put $H=\operatorname{conv}(S\cup\{u,v\})$.
Since $C(s,c,c+1)$ and $C(c,c+1,t)$ are proper one-sided chains,
their pockets are empty by \Cref{lem:one-sided-empty},
and hence all points in $S$ lie in the triangle $uov$.

On the boundary of $H$ facing the old chain,
let $p$ be the first exposed vertex after $u$ on the $u$-to-$v$ boundary of $H$.
We claim that $p$ lies outside both unit disks centered at $a$ and $b$.
Because $p$ lies in $uov$, both $a$ and $b$ must lie on the same side of the line $pu$
with the rest of $H$ lying on the other side.
Since old edges cannot cross the chain or enter through its
internal occurrences, every old-edge portion inside the pocket
has endpoints in $S\cup uv$ and therefore lies in $H$.
Thus, the segments $ap$ and $bp$ are unobstructed by $H$.

Suppose first that $|ap|\le 1$.
We already know that $bp$ is unobstructed by $H$.
Since the chain connected to $a$ lies on the opposite side of $ub$ to $p$,
$bp$ must be unobstructed by this chain.
Every right-chain vertex other than $b$
is outside $B(a,1)$, whereas
$\operatorname{conv}\{a,b,p\}\subseteq B(a,1)$.
A right-chain edge crossing $bp$ would have to leave
this triangle across $ap$ or the old edge $ab$.
It cannot cross $ap$, since the right chain lies on the
$b$ side of the line $av$, while the open segment $ap$
lies on the opposite side. It cannot cross $ab$ because
$ab$ is already an edge of the plane old graph.
Hence the interior of $bp$ meets neither boundary chain, so $bp$ is
unobstructed in the pocket.

We may now sweep the segment $bp$ toward $pa$,
keeping its other endpoint on the old edge $ba$.
If the sweep reaches $a$ without meeting an old vertex,
then $pa$ is unobstructed.
Since $|pa|\le 1$, maximality gives a contradiction.
Otherwise, let $z$ be the first old vertex encountered
(\cref{fig:two-chain-obstruction}(a)).
It lies on the left constituent, and the sweep makes $bz$ a visible support chord.
Thus $|bz|>1$ by maximality.
\Cref{lem:clipped} in  $\operatorname{conv}\{a,b,p\}$ now gives $|pz|\le 1$.
The first-contact choice of $z$ makes $pz$ unobstructed, again contradicting maximality.
Hence $|ap|>1$.
Exchanging $a$ and $b$ proves $|bp|>1$.

Write $u=(\xi,h)$ and $p=(x,y)$. The disk-gap
geometry gives $0<x<d$ and $0<y\le h\le1$.
Put $r=\sqrt{1-h^2}$ and $q=\sqrt{1-y^2}$.
Since $u$ is in the disk about $a$, we have $|\xi|\le r\le q$.
Since $p$ lies inside the containing quadrilateral but
outside both unit disks, its horizontal position satisfies $q<x<d-q\le1-q$
(\cref{fig:two-chain-obstruction}(b)).
In particular, $0<x-\xi<1-q+r$.
Also,
$(1+r)(1-q)\le(1+q)(1-q)=y^2\le hy$.
Expanding the last inequality gives $(1-q+r)^2+(h-y)^2\le1$.
Therefore
\[
|up|^2=(x-\xi)^2+(h-y)^2
      <(1-q+r)^2+(h-y)^2\le1.
\]
The exposed hull edge $up$ is unobstructed, since every old-edge
portion inside the pocket lies in $H$. As $|up|<1$, maximality
forces $up$ to be an old edge.
At the indicated facial occurrence,
this edge immediately precedes the old chain edge $uw$, where $w$ is the vertex following $u$.
The occurrence at $u$ is convex, while the occurrence at $p$ preceding it is reflex.
This is because no old ray lies between $up$ and $uw$ on the pocket side,
since it would enter the pocket outside $H$. 
Thus these edges are consecutive and bound a convex face angle contained in $\angle auv$. 
At $p$, all old rays lie in the hull angle of $H$,
which is less than $\pi$, so the adjacent face angle outside
$H$ is reflex.

It remains to check that $u$ is active. The disk-gap geometry
places $p=(x,y)$ with $0<x<d$ and $0<y\le 1$.
Hence $|pa|<\sqrt{2}$ and $|pb|<\sqrt{2}$.
The one-sided chain $C(s,c,c+1)$ is contained in $\operatorname{conv}\{u,a,b\}$,
so $w$ lies in that triangle.
Consequently,
\[
 |pw|
 \le \max\{|pu|,|pa|,|pb|\}
 <\sqrt{2}<2\delta.
\]
On the other hand, the triangle inequality gives
$|pw|\le |pu|+|uw|\le 2\max\{|pu|,|uw|\}$.
Averaging these two inequalities implies
\[
 |pw|<\delta+\max\{|pu|,|uw|\},
\]
which is exactly the activity condition at the convex occurrence $u$.
The preceding occurrence at $p$ is reflex, as claimed.

If $v$ is higher, we may reflect the argument, exchanging the two constituents.
It shows that $v$ is active and that its successor is reflex.
When the endpoints have equal height, either orientation applies.
Scaling back proves the claim for general $R$.
\end{proof}

\FloatBarrier

\subsection{Correctness of Pocket Selection}
\label{sec:pocket-selection-proofs}

Fix a connected old graph $A$, maximal at radius $R$, as in
\cref{sec:ps-selection}. All indices and block adjacencies in the
scan arguments refer to occurrences on the same facial walk.
The pseudocode of the pocket selection algorithm is given in \Cref{alg:pocket-selection}.
Recall that a block record $([s,t],C)$ covers consecutive old edge sides
$p_sp_{s+1},\ldots,p_{t-1}p_t$ with the list $C$ recording the zero, one, or two
centers for a trivial block, a one-chain, or a two-chain, respectively.

\begin{algorithm}[t]
\caption{Pocket selection on a mixed-activity walk}
\label{alg:pocket-selection}
\begin{algorithmic}[1]
\REQUIRE A periodically indexed walk of length $m$,
        with $0$ inactive and $1$ active.

\STATE $\mathcal B\gets[\,]$; $s\gets0$
\WHILE{$s<m$}
   \STATE $i\gets$ next convex index after $s$; $j\gets i+1$

   \IF{$\neg\operatorname{Start}(s,i)$}
       \STATE Append $([s,s+1],[\,])$ to $\mathcal B$;
              $s\gets s+1$

   \ELSIF{$i\ge m$}
       \STATE Remove the first block $([0,J],C_0)$
              from $\mathcal B$
       \STATE Append $([s,m+J],[\,m+c:c\in C_0\,])$
              to $\mathcal B$
       \RETURN $\mathcal B$

   \ELSE
       \STATE $t\gets j$;
              $z\gets j$ if $j$ is convex, and $z\gets i$ otherwise
       \WHILE{$t+1$ is inactive and $\operatorname{RightCap}(z,t+1)$ holds}
           \STATE $t\gets t+1$
           \IF{$t$ is convex}
               \STATE \textbf{break}
           \ENDIF
       \ENDWHILE
       \STATE $C\gets[i,j]$ if $j$ is convex and $t>j$,
              and $[i]$ otherwise
       \STATE Append $([s,t],C)$ to $\mathcal B$; $s\gets t$
   \ENDIF
\ENDWHILE
\RETURN $\mathcal B$
\end{algorithmic}
\end{algorithm}

\begin{proof}[Proof of \Cref{lem:ps-valid}]
If no occurrence is active, the algorithm returns every old
edge as a trivial block, so the claim is immediate.

Suppose first that the walk has both active and inactive
occurrences. The chosen start has $0$ inactive and $1$
active. The initial ear $C(0,1,2)$ therefore passes
$\operatorname{Start}(0,1)$, and it is proper by \Cref{lem:ears}. 
More generally, every accepted initial chain is proper. 
A chain accepted through $\operatorname{LeftCap}(s,i)$ is
proper by the definition of $\operatorname{LeftCap}$, while a chain accepted
through the activity exception is a proper ear.

Each accepted extension passes its right-cap test and is a proper one-sided chain.
When the extension has the same center $i$, it joins
$C(s,i,i+1)$ and $C(i-1,i,t)$. The same-center merging
assertion of \Cref{lem:ps-merge} shows that their union
$C(s,i,t)$ is a proper one-chain.
If the centers are adjacent, it gives a proper two-chain. 
\Cref{lem:ps-restrict} shows that successful
right-cap tests form a prefix, so the extension stops at
the first failed test or at an inactive convex endpoint.
An unsuccessful initial test records one trivial edge.
In every ordinary iteration, the new value of $s$ is
strictly larger than the old one. Hence the ordinary
blocks cover consecutive old edges without overlap.

Let $[0,J]$ be the first block. It has center list $[1]$
or $[1,2]$. Its endpoint satisfies $J<m$, since a
proper block beginning at $0$ cannot also contain the
physical vertex $p_m=p_0$. No ordinary extension passes
$m$. If occurrence $0$ is convex, an extension stops
when it reaches its copy at $m$. If occurrence $0$ is
reflex, the active occurrence at $m+1$ prevents an
extension from reaching that index.

Consider a successful initial test at the end of the
walk. Its center cannot be $m$ when occurrence $0$ is
convex. Indeed, restricting the accepted chain to its
ear would make occurrence $0$ active. Thus occurrence
$0$ is reflex and the center is $m+1$. Since the current
start satisfies $s<m$, this is a long initial chain, so
the accepted tail $C(s,m+1,m+2)$ satisfies its left cap.

The tail merges with the first block's right one-sided
constituent. If the first block has center list $[1]$,
the merger has one center. If it has center list $[1,2]$,
the merger has two adjacent centers. Both mergers are
proper by \Cref{lem:ps-merge}. Properness also gives $s>J$.
Otherwise the lifted interval $[s,m+J]$ would repeat a
physical vertex. The wrap therefore replaces exactly
the first block and the final tail, leaving the
intervening blocks in place. The resulting records form
a cyclic partition.

Now suppose every occurrence is active. The algorithm
pairs successive edges into proper ears. If $m$ is even,
these ears already form a cyclic partition. If $m$ is
odd, the remaining edge and the first ear form the
stated two-chain by \Cref{lem:ps-merge}.
The ear centered at $0$ satisfies its left cap. Indeed,
$p_0p_1$ is a longest old edge, so activity at $0$
gives
\[
 |p_{m-1}p_1|
 \le \delta R+
 \max\{|p_{m-1}p_0|,|p_0p_1|\}
 =\delta R+|p_0p_1|.
\]
Finally, consider the cap condition for each selected
two-chain. An ordinary two-chain has a right-capped
right constituent because its extension passed the
right-cap test. Its left constituent is left-capped
unless it is the single active ear admitted by
$\operatorname{Start}$. A two-chain formed by a mixed
wrap has a left-capped tail and retains the
right-capped constituent of the first block. The
all-active wrap has the left-capped ear centered at
$0$ and the active ear centered at $1$. These are all
the possible two-chains, proving the cap claim.

For a selected two-chain with endpoints $u,v$ and centers $a,b$,
\cref{lem:ps-merge} gives the containing convex quadrilateral $uabv$.
By \cref{lem:ps-restrict}, the left and right constituent pockets lie
in $uab$ and $abv$, respectively. Finally, \cref{lem:thin} puts each
point in a selected pocket within $\delta R$ of a chain edge, since
$R/2\le\delta R$. A trivial block has an empty pocket.
\end{proof}

\begin{lemma}[Surviving endpoints]
\label{lem:ps-endpoints}
On a mixed-activity walk, every selected two-chain ends inactive,
and no active occurrence with a reflex predecessor is a block
endpoint.
\end{lemma}

\begin{proof}
Consider first an ordinary selected two-chain $[s,t]$.
It has two centers only if the scan accepts an extension past the second center.
Every accepted extension endpoint is inactive, so $t$ is inactive.
In the mixed-activity case, a wrap produces a two-chain only when the first block was already a two-chain.
The wrap retains that block's final endpoint $J$, which is inactive by the same argument.

Now let $k$ be an endpoint in the final partition,
and suppose the occurrence at $k$ is active while its predecessor on the old facial walk is reflex.
An ordinary block cannot end at $k$ after an extension,
because accepted extension endpoints are inactive.
It cannot be an unextended nontrivial block,
because such a block ends immediately after its convex center,
so the predecessor of $k$ would be convex.

Nor can it be a trivial block $[k-1,k]$.
Since $k$ is active, it is convex,
and the ear centered at $k$ passes $\operatorname{Start}(k-1,k)$.
The scan would therefore select a nontrivial block instead.
The chosen starting occurrence $0$ is inactive.
A wrap removes $0$ as a block endpoint and retains the first block's final endpoint,
which has already been covered by the preceding cases.
Hence no such $k$ survives.
\end{proof}

\begin{proof}[Proof of \Cref{thm:ps-empty}]
Every selected one-chain pocket is empty by \Cref{lem:ps-one-empty}.
Suppose a selected two-chain pocket contains an input point.
On a mixed-activity walk, \Cref{lem:ps-obstruction} makes its higher endpoint active.
If that endpoint is the start of the block, its preceding occurrence is reflex, contradicting \Cref{lem:ps-endpoints}.
If it is the end, this contradicts the fact that every selected two-chain ends inactive.
On an all-active walk, every occurrence is convex, whereas \Cref{lem:ps-obstruction} produces a reflex occurrence.
When no occurrence is active, the algorithm selects only trivial blocks.
Thus no selected pocket contains an input point.
No old edge can enter the pocket through its old boundary
chain or issue into it at a chain vertex.
An edge crossing the base into the pocket would then have to end at an
interior input point or cross the straight base a second time. Both are impossible.
Thus every base is unobstructed.

Within each old face, different blocks occupy disjoint arcs
of its facial walk, counting repeated vertex occurrences
separately. Their bases cannot cross, since crossing chords
would have alternating endpoints on the face boundary.
The bases therefore cut off pockets with disjoint interiors.
If a base is already an old edge, its block arc together
with that edge bounds the entire old face, so there is no
other pocket in that face to conflict with it. We may
therefore triangulate every pocket within its own interior
and insert any shared geometric edge only once.
\end{proof}

\begin{lemma}[Retention by the scan]
\label{lem:ps-retention}
The final blocks have the following properties.
\begin{enumerate}
\item If a left-capped proper chain $C(s,i,i+1)$ starts at a
surviving block endpoint $s$, then the block starting at $s$
contains the edge $p_ip_{i+1}$.
\item If $\operatorname{RightCap}(x,k)$ holds, the block containing the edge
occurrence $p_{x-1}p_x$ contains all occurrences from $x$ through $k-1$.
If $k$ is inactive, the block also contains $k$.
\end{enumerate}
\end{lemma}

\begin{proof}
On an all-active walk, every proper one-sided chain is an ear.
Thus $i=s+1$ in the first claim, and the prescribed ear or
odd-length wrap starting at $s$ contains $p_ip_{i+1}$.
For the second claim, properness forces $k=x+1$.
Since $k$ is active, only $x\in B$ is required, which holds
because $B$ contains the edge occurrence $p_{x-1}p_x$.
We may now focus on the mixed case.

For the first claim, $i$ is the next convex occurrence after $s$,
so $\operatorname{LeftCap}(s,i)$ passes the initial test. Extensions retain that
initial chain. A wrap retains it as part of the merged block.

For the second claim, let $B$ be the block containing the edge occurrence
$p_{x-1}p_x$. By \Cref{lem:ps-restrict}, $x$ is active and $\operatorname{RightCap}(x,r)$
holds for every $x<r\le k$. Suppose first that $x+1$ is active. Then
$x+1$ is convex, whereas properness of $C(x-1,x,k)$ makes every
occurrence strictly between $x$ and $k$ reflex. Hence $k=x+1$. The
required prefix ends at $k-1=x$, which belongs to $B$ by its choice.

Now suppose that $x+1$ is inactive. A trivial block cannot end at $x$,
because $\operatorname{Start}(x-1,x)$ succeeds. An accepted extension
cannot end at $x$ either, since every accepted extension endpoint is
inactive. If the initial chain ends at $x$, its center is $x-1$.
Since $x$ is convex, line~11 of \Cref{alg:pocket-selection} sets $z=x$, and line~12
accepts $x+1$ because it is inactive and $\operatorname{RightCap}(x,x+1)$
holds. Thus $B$ contains $x+1$ in this case as well as when $x$ is
already internal to $B$. If $k>x+1$, then $x+1$ is reflex and the scan
uses $x$ as its extension center. Each occurrence strictly between $x$
and $k$ is reflex and hence inactive, and each right-cap test succeeds
by \Cref{lem:ps-restrict}. The scan therefore continues through $k-1$ and also
accepts $k$ if $k$ is inactive.

The wrap retains the first block's right constituent, so the
same reasoning applies across the chosen index $0$. On an
all-active walk there is no reflex prefix, and the prescribed
odd-length wrap retains the closing ear when one is needed.
\end{proof}

\begin{lemma}[Localization of short visibility]
\label{lem:ps-localization}
Suppose an occurrence $v$ sees an interior point of an old
edge-side occurrence $\alpha$ at distance less than $\delta R$.
If $v$ is internal to a final block $B$, then $\alpha$ belongs
to $B$ or a neighboring block. If $v$ survives as a block
endpoint, then $\alpha$ belongs to one of its two incident
blocks.
\end{lemma}

\begin{proof}
By \Cref{lem:short-vis}, the visibility gives a proper
one-sided chain. The triangle inequality gives its
directional cap, since a sightline from $v$ to $z\in xy$
satisfies
\[
 |vy|\le |vz|+|zy|<\delta R+|xy|.
\]

First suppose this chain runs forward as
$v,\ldots,x,y$, with $\alpha=xy$. If $v$ survives,
\Cref{lem:ps-retention}(1) puts $xy$ in the block starting
there. If $v$ is internal to $B$ and $xy\notin B$, let $t$
be the end of $B$. Then $t\le x$. If $t=x$, the next block
contains $xy$. If $t<x$, shortening the left chain to
$C(t,x,y)$ preserves its cap by \Cref{lem:ps-restrict}, and
\Cref{lem:ps-retention}(1) puts $xy$ in the next block.

For backward visibility, write the chain as
$y,x,\ldots,v$, with $\alpha=yx$, and let $B$ contain $yx$.
By \Cref{lem:ps-retention}(2), a reflex or inactive convex
$v$ belongs to $B$. If $v$ is active convex, $B$ either
contains $v$ or ends at $v-1$. In the latter case the active
ear centered at $v$ passes the next initial test and puts
$v$ internally in the following block. This also covers the
ear case $v=x+1$. Thus $v$ lies in $B$ or internally in its
successor. If $v$ survives as an endpoint, it must be an
endpoint of $B$, as required.
\end{proof}

The passage from vertex-to-edge visibility to two edge contacts
uses a parallel sweep. The occurrence in its conclusion is
essential when a facial walk visits the same physical vertex
more than once.

\begin{lemma}[Parallel sweep]
\label{lem:ps-sweep}
Let a segment of length less than $\delta R$ join interior
points of two distinct old edges, with its open segment in one old face.
After a perturbation preserving
the approached edge sides, it can be translated parallel to
itself, without increasing its length, until one of the
following events occurs.
\begin{enumerate}
\item Its interior first meets an old vertex. Both rays at
that vertex enter the same reflex face occurrence.
\item One endpoint reaches an old vertex. Its free ray enters
the face occurrence adjacent to the approached side of its
fixed edge.
\item The segment collapses at a common endpoint of its fixed
edges. Those edges are consecutive at the approached occurrence.
\end{enumerate}
In the first two cases, each positive limiting subsegment is
short-visible through the indicated occurrence.
\end{lemma}

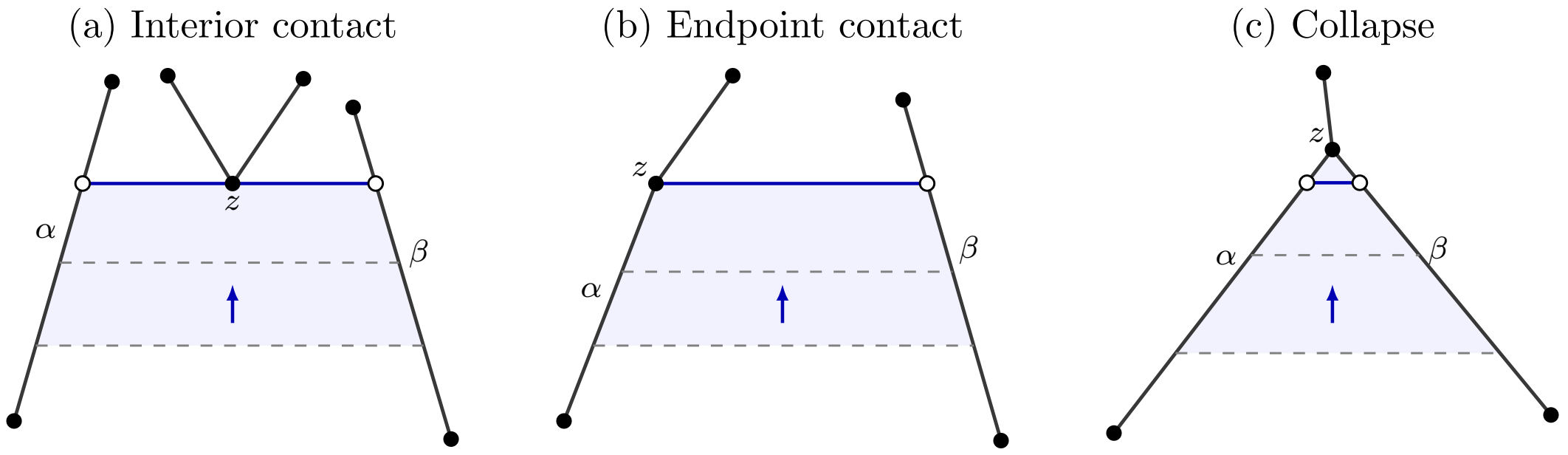
\begin{figure}[!htbp]
  \centering
  \begin{tikzpicture}[
    scale=1.35,
    old/.style={black!78,line width=0.9pt},
    new/.style={blue!70!black,line width=0.85pt},
    vtx/.style={circle,fill=black,inner sep=1.4pt},
    ovtx/.style={circle,draw=black,fill=white,
                 line width=0.55pt,inner sep=1.3pt},
    lab/.style={font=\scriptsize,inner sep=1pt}
  ]
    \begin{scope}
      \coordinate (l0) at (0,0);
      \coordinate (l1) at (0.65,2.25);
      \coordinate (r0) at (2.90,-0.12);
      \coordinate (r1) at (2.25,2.08);
      \coordinate (la) at ({0.65*0.50/2.25},0.50);
      \coordinate (ra) at ({2.90-0.65*(0.50+0.12)/2.20},0.50);
      \coordinate (lb) at ({0.65*1.05/2.25},1.05);
      \coordinate (rb) at ({2.90-0.65*(1.05+0.12)/2.20},1.05);
      \coordinate (lc) at ({0.65*1.575/2.25},1.575);
      \coordinate (rc) at ({2.90-0.65*(1.575+0.12)/2.20},1.575);
      \coordinate (z) at (1.45,1.575);
      \coordinate (wL) at (1.02,2.29);
      \coordinate (wR) at (1.92,2.27);

      \fill[blue!5] (la)--(ra)--(rc)--(lc)--cycle;
      \draw[old] (l0)--(l1) (r0)--(r1)
                 (z)--(wL) (z)--(wR);
      \draw[gray,dashed,line width=0.55pt]
        (la)--(ra) (lb)--(rb);
      \draw[new] (lc)--(rc);
      \draw[new,-{Latex[length=1.5mm]}]
        (1.45,0.65)--(1.45,0.91);

      \foreach \p in {l0,l1,r0,r1,z,wL,wR}
        \node[vtx] at (\p) {};
      \foreach \p in {lc,rc}
        \node[ovtx] at (\p) {};
      \node[lab,left=2pt] at ($(l0)!0.56!(l1)$) {$\alpha$};
      \node[lab,right=2pt] at ($(r0)!0.56!(r1)$) {$\beta$};
      \node[lab,below=2pt] at (z) {$z$};
      \node[font=\small] at (1.45,2.61)
        {(a) Interior contact};
    \end{scope}

    \begin{scope}[shift={(3.65,0)}]
      \coordinate (l0) at (0,0);
      \coordinate (z) at (0.61,1.575);
      \coordinate (w) at (1.12,2.29);
      \coordinate (r0) at (2.90,-0.13);
      \coordinate (r1) at (2.25,2.13);
      \coordinate (la) at ({0.61*0.50/1.575},0.50);
      \coordinate (ra) at ({2.90-0.65*(0.50+0.13)/2.26},0.50);
      \coordinate (lb) at ({0.61*0.99/1.575},0.99);
      \coordinate (rb) at ({2.90-0.65*(0.99+0.13)/2.26},0.99);
      \coordinate (rc) at ({2.90-0.65*(1.575+0.13)/2.26},1.575);

      \fill[blue!5] (la)--(ra)--(rc)--(z)--cycle;
      \draw[old] (l0)--(z)--(w) (r0)--(r1);
      \draw[gray,dashed,line width=0.55pt]
        (la)--(ra) (lb)--(rb);
      \draw[new] (z)--(rc);
      \draw[new,-{Latex[length=1.5mm]}]
        (1.45,0.65)--(1.45,0.91);

      \foreach \p in {l0,z,w,r0,r1}
        \node[vtx] at (\p) {};
      \node[ovtx] at (rc) {};
      \node[lab,left=2pt] at ($(l0)!0.55!(z)$) {$\alpha$};
      \node[lab,right=2pt] at ($(r0)!0.56!(r1)$) {$\beta$};
      \node[lab,above left=1pt] at (z) {$z$};
      \node[font=\small] at (1.45,2.61)
        {(b) Endpoint contact};
    \end{scope}

    \begin{scope}[shift={(7.30,0)}]
      \coordinate (l0) at (0,-0.08);
      \coordinate (r0) at (2.90,0.04);
      \coordinate (z) at (1.45,1.80);
      \coordinate (w) at (1.39,2.31);
      \coordinate (la) at ({1.45*(0.45+0.08)/1.88},0.45);
      \coordinate (ra) at ({2.90-1.45*(0.45-0.04)/1.76},0.45);
      \coordinate (lb) at ({1.45*(1.10+0.08)/1.88},1.10);
      \coordinate (rb) at ({2.90-1.45*(1.10-0.04)/1.76},1.10);
      \coordinate (lc) at ({1.45*(1.58+0.08)/1.88},1.58);
      \coordinate (rc) at ({2.90-1.45*(1.58-0.04)/1.76},1.58);

      \fill[blue!5] (la)--(ra)--(z)--cycle;
      \draw[old] (l0)--(z)--(r0) (z)--(w);
      \draw[gray,dashed,line width=0.55pt]
        (la)--(ra) (lb)--(rb);
      \draw[new] (lc)--(rc);
      \draw[new,-{Latex[length=1.5mm]}]
        (1.45,0.65)--(1.45,0.91);

      \foreach \p in {l0,r0,z,w}
        \node[vtx] at (\p) {};
      \foreach \p in {lc,rc}
        \node[ovtx] at (\p) {};
      \node[lab,left=2pt] at ($(l0)!0.62!(z)$) {$\alpha$};
      \node[lab,right=2pt] at ($(r0)!0.62!(z)$) {$\beta$};
      \node[lab,above left=1pt] at (z) {$z$};
      \node[font=\small] at (1.45,2.61) {(c) Collapse};
    \end{scope}
  \end{tikzpicture}
  \caption{The three first events of the parallel sweep of \Cref{lem:ps-sweep}.
  Dashed connectors precede the solid blue connector, and the
  shaded region has been swept. The solid connector is the limit
  in (a) and (b), and a short predecessor of the collapse in (c).
  At the interior contact in (a), the old rays at $z$ leave a
  reflex face occurrence below the contact line.}
  \label{fig:ps-parallel-sweep}
\end{figure}

\begin{proof}
Choose the perturbed direction $d$ parallel to no line through
two input vertices, and let $n$ be a normal to $d$. The
intersections $a(h),b(h)$ of $n\cdot p=h$ with the two fixed
edge lines vary affinely with $h$. Orient $d$ from $a(h)$ to $b(h)$.
Then $b(h)-a(h)=\ell(h)d$ for an affine function $\ell$.
Translate in a direction in which $\ell$ does not increase,
stopping at the first event where an endpoint leaves its fixed edge,
$\ell=0$, or the open segment meets the old graph.

A first interior contact with an old-edge interior cannot be
transverse, since that crossing would also occur immediately
before the first event. Hence an interior first contact is at
a vertex. The chosen direction ensures that no other old
vertex lies on that contact line. Every old ray from the
vertex must point away from the half-plane containing the
preceding translated segments, or it would have met one of
them. The gap containing both limiting rays is therefore one
reflex face occurrence.

At an endpoint contact, an old ray between the approached
fixed-edge side and the limiting free ray would likewise have
met an earlier segment. This identifies the adjacent
occurrence. The same argument in the shrinking sector at a
collapse shows that the two fixed edges are consecutive.
Lengths never increase, and no positive limiting subsegment
has another old contact.
Intuitive figures for this proof are illustrated in \Cref{fig:ps-parallel-sweep}.
\end{proof}

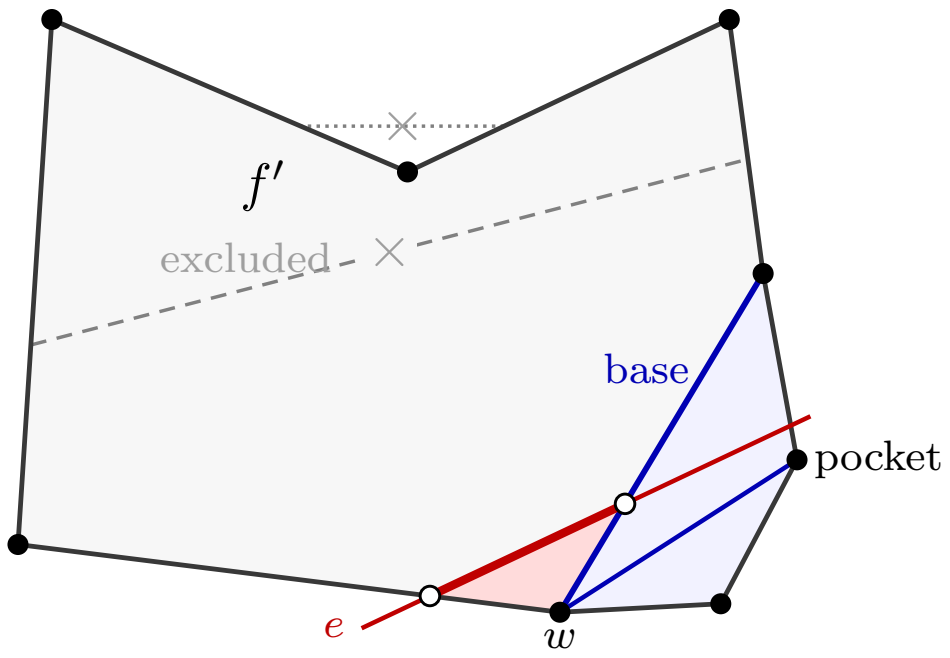
\begin{figure}[t]
\centering
\begin{tikzpicture}[
  scale=1.12,
  old/.style={black!78,line width=0.9pt},
  new/.style={blue!70!black,line width=0.85pt},
  base/.style={blue!70!black,line width=1.1pt},
  comp/.style={red!75!black,line width=0.85pt},
  vtx/.style={circle,fill=black,inner sep=1.4pt},
  ovtx/.style={circle,draw=black,fill=white,
               line width=0.55pt,inner sep=1.3pt},
  lab/.style={font=\scriptsize,inner sep=1pt}
]
  \coordinate (A) at (0,0);
  \coordinate (B) at (3.2,-0.4);
  \coordinate (C) at (4.4,1.6);
  \coordinate (D) at (4.2,3.1);
  \coordinate (E) at (2.3,2.2);
  \coordinate (F) at (0.2,3.1);
  \coordinate (q1) at (4.15,-0.35);
  \coordinate (q2) at (4.6,0.5);

  \coordinate (P) at ($(A)!0.76!(B)$);
  \coordinate (Q) at ($(B)!0.32!(C)$);
  \coordinate (X1) at ($(F)!0.62!(A)$);
  \coordinate (X2) at ($(C)!0.45!(D)$);
  \coordinate (Y1) at ($(E)!0.30!(D)$);
  \coordinate (Y2) at ($(E)!0.30!(F)$);

  \fill[blue!5] (B)--(q1)--(q2)--(C)--cycle;
  \fill[gray!6] (A)--(B)--(C)--(D)--(E)--(F)--cycle;
  \fill[red!14] (P)--(B)--(Q)--cycle;

  \draw[gray,densely dashed,line width=0.65pt] (X1)--(X2);
  \node[gray!75,font=\normalsize,fill=gray!6,inner sep=1pt]
    at ($(X1)!0.5!(X2)$) {$\times$};

  \draw[gray,densely dotted,line width=0.65pt] (Y1)--(Y2);
  \node[gray!75,font=\normalsize,inner sep=0pt]
    at ($(Y1)!0.5!(Y2)$) {$\times$};

  \draw[old] (A)--(B) (C)--(D)--(E)--(F)--(A);
  \draw[old] (B)--(q1)--(q2)--(C);
  \draw[new] (B)--(q2);
  \draw[base] (B)--(C);

  \draw[comp] ($(P)!-0.35!(Q)$)--($(P)!1.95!(Q)$);
  \draw[comp,line width=1.6pt] (P)--(Q);

  \foreach \p in {A,B,C,D,E,F,q1,q2}
    \node[vtx] at (\p) {};
  \foreach \p in {P,Q}
    \node[ovtx] at (\p) {};

  \node[lab,below=2pt] at (B) {$w$};
  \node[lab,left=2pt,red!75!black]
    at ($(P)!-0.35!(Q)$) {$e$};
  \node[font=\small] at (1.45,2.12) {$f'$};
  \node[lab,blue!70!black,left=2pt]
    at ($(B)!0.72!(C)$) {base};
  \node[lab,right=2pt] at (q2) {pocket};
  \node[lab,gray!75,above=2pt]
    at ($(X1)!0.30!(X2)$) {excluded};
\end{tikzpicture}
\caption{Corner cuts in a residual face $f'$. The short
competing segment $e$ crosses two sides incident to the convex
corner $w$. The blue base bounds a triangulated pocket. The long
dashed connector is ruled out by localization, while the dotted
chord at the reflex notch lies outside $f'$.}
\label{fig:corner}
\end{figure}

\begin{proof}[Proof of \Cref{prop:ps-corners}]
Let $e=uv$ be an input segment with $|e|<\delta R$, and let
$f'$ be a nontriangular residual face of $X$ contained in an
old face $f$ of $A$. Fix a nonempty connected component $I$
of $e\cap f'$. Orient $e$ from $u$ to $v$, and let $r,s$ be
the endpoints of $\overline I$ in that order. We show that
$e$ properly crosses two sides incident to a common convex
occurrence of $f'$ at $r$ and $s$.
Every input point is a vertex of $X$.
By general position, $e$ contains no input point other than $u,v$.
Thus if $r$ or $s$ differs from $u,v$, it lies in the relative interior of a boundary edge of $f'$,
which $e$ crosses properly.

We first show that $r\ne u$. Suppose instead that $r=u$.
If $s=v$, the open segment $e$ lies in $f'$ and hence avoids $A$.
Since $e\notin A$ and $|e|<R$, this contradicts maximality.
Otherwise $e$ crosses a boundary edge $\sigma$ of $f'$ at $s$.

Each boundary edge of $f'$ is either the base of a
nontrivial block or the old edge of a trivial block.
Let $B$ be the block containing $\sigma$.
If $B$ is trivial, put $t=s$.
If $B$ is nontrivial,
follow $e$ from $s$ into its pocket until it first meets the old boundary chain of $B$,
and call that point $t$.
This point exists because the pocket contains no input point
and $e$ cannot cross this same base a second time.

If $t$ is a vertex, general position makes it $v$.
The whole open segment $uv$ then avoids $A$, again
contradicting maximality. Hence $t$ lies in the
relative interior of an old edge-side $\alpha$ belonging
to $B$. The segment $ut$ lies in $f$, avoids $A$ in
its interior, and has length less than $\delta R$.
This gives short visibility from the occurrence of $u$ on $f$ to $\alpha$.
That occurrence of $u$ is a block endpoint, so \Cref{lem:ps-localization}
puts $\alpha$ in one of its two incident blocks.
Since $\alpha$ belongs to $B$, the boundary edge $\sigma$ has endpoint $u$.
A straight segment from $u$ cannot cross $\sigma$ properly at the different point $s$.
This contradiction proves $r\ne u$.
Reversing $e$ also proves $s\ne v$.

Thus $r$ and $s$ are proper crossings with boundary edges $\sigma_r$ and $\sigma_s$.
Let $B_r$ and $B_s$ be the blocks contributing those edges.
They are distinct since if they were the same block,
$e$ would properly cross that block's single boundary edge twice.

Starting at $r$, follow $e$ away from $I$ through
the pocket of $B_r$ until reaching its old boundary
chain. If $B_r$ is trivial, stop at $r$ itself. Do
the same at $s$ for $B_s$. Call the resulting points
$a$ and $b$. The open segment $ab$ lies in the old
face $f$, avoids $A$, and has length less than
$\delta R$.

If both $a$ and $b$ are vertices, general position
makes them $u$ and $v$. Then $e$ is an unobstructed
edge missing from $A$, contrary to maximality.

Suppose exactly one is a vertex, say $a=z$.
Its block $B_r$ is nontrivial,
since a trivial block would give an old-edge interior point.
Moreover, $z$ is internal to $B_r$.
It cannot be a base endpoint because the line of $e$ has already crossed that base properly at $r$.
The other point $b$ lies in an old edge-side
of $B_s$. Applying the internal case of \Cref{lem:ps-localization}
at $z$ shows that $B_s$ is $B_r$ or a neighboring block.
They are distinct, so they are neighbors.

It remains to consider the case in which $a$ and $b$ both lie in old-edge interiors.
Let $\alpha$ and $\beta$ be their respective old edge-side occurrences.
They are distinct geometric edges,
since the line of $e$ cannot meet one straight old edge twice.
Apply \Cref{lem:ps-sweep} to $ab$,
preserving the approached sides of $\alpha$ and $\beta$.

If the sweep collapses, $\alpha$ and $\beta$ are
consecutive at one old facial occurrence.
Their blocks are therefore equal or neighboring.
If a sweeping endpoint reaches a vertex $z$ of, say, $\alpha$,
the positive segment from $z$ to $\beta$ is short-visible through the occurrence specified by the sweep.
That occurrence is either internal to $B_r$ or an endpoint of $B_r$.
The appropriate case of \Cref{lem:ps-localization} again places
$B_s$ in $B_r$ or next to it.

Finally, suppose the interior of the sweeping segment first meets an old vertex $z$.
The two segments from $z$ to $\alpha$ and $\beta$ are short-visible through the same reflex occurrence.
If that occurrence is a block endpoint, endpoint localization puts both edge sides in its two incident blocks.
If it is internal to $B_r$ or $B_s$, internal localization puts the other edge side in that block or a neighbor.

The only remaining possibility is that this reflex occurrence is internal to a third block $B_0$.
Near $z$, its face wedge is the wedge inside the pocket of $B_0$.
Both short-visible segments therefore start inside that pocket.
Their interiors cannot cross its old boundary chain,
and their target edge sides belong to other blocks.
Each segment would have to leave the pocket across its straight base.
But the two segments are opposite parts of one line,
which cannot cross that base at two distinct points.
This possibility is excluded.

In every case, $B_r$ and $B_s$ are equal or neighboring.
They are distinct, so $\sigma_r$ and $\sigma_s$ are
consecutive boundary edges of $f'$. Let $w$ be their
common occurrence. If its face angle exceeded $\pi$,
the straight segment $rs$ would leave $f'$ immediately
after crossing one of these edges, through the smaller
angle between them. This contradicts $(r,s)\subset f'$.
General position excludes a straight angle. At a
$2\pi$ tip the two sides are the same geometric edge,
which $e$ cannot cross twice. Hence the occurrence
at $w$ is convex (see \cref{fig:corner}).
\end{proof}

\FloatBarrier

\section{Edge Count and Connectivity}
We construct the auxiliary multigraph used in the edge-count bound
(\cref{clm:corner-cut-auxiliary}). The construction assigns each
nontriangular face of the augmented graph $X$ a distinct face of the
multigraph with at least as many boundary sides. We then show that
augmenting the connected components separately gives a plane union
satisfying all three augmentation guarantees (\cref{lem:connected-reduction}).

\subsection{Auxiliary Multigraph Construction}
\label{sec:edge-count-proof}

\begin{proof}[Proof of \Cref{clm:corner-cut-auxiliary}]
Fix $X$ and $F$ as in the proof of \cref{lem:corner-cut-reduction}.
We construct $M$ in three steps:
\begin{enumerate}
	\item For each nontriangular face $f$ of $X$, remove the corner triangles cut off by $F$, leaving a core $T_f$ and a central interval of every boundary side.
	\item Starting from $F$, add copies of these intervals and auxiliary curves beside the cutting $F$-edges, introducing temporary vertices to form a graph $H$.
	\item Contract auxiliary paths toward original input vertices to obtain $M$.
\end{enumerate}
After describing the construction, we verify that $M$ is a loopless plane multigraph on $P$ containing $F$, with the distinct marked faces required by the claim.

For the first step, consider a nontriangular $X$-face $f$ in its disk representation (\cref{sec:local-geometry}).
Every intersection interval of an $F$-edge with $f$ is a corner cut.
Since $F$ is plane, cuts at the same corner occurrence are nested, so retain only the outermost one.
The retained corner triangles have disjoint interiors, and every original side retains a nonempty central interval.
Removing these triangles from $f$ leaves a connected, nonempty open region $T_f$, which we call the \emph{core}; see \Cref{fig:corner-cut-marked-faces} (a).

For clarity, we describe the second step using the pentagonal face in \Cref{fig:corner-cut-marked-faces}.
Panel~(b) shows the intermediate construction after the second step, and panel~(c) shows the result after the third step.
Start with $F$, whose edges are drawn in red.
Copy the central interval of each black side slightly inside the core, giving five side copies.
Each copy, including its extensions below, forms a single added edge.
At the uncut corners $x_1,x_3,x_5$, extend the neighboring copies to the corresponding original vertex.
At the cut corner $x_2$, orient the cutting $F$-edge with the core on its right, as drawn toward $h_1$.
Draw an auxiliary curve beside that edge on the same side, joining its original tail to $h_1$.
Choose two points $p,q$, in that order along this curve, near the ends of the cut but shifted slightly toward the cut's interior.
Extend the neighboring side copies to the corresponding points $p,q$, and declare these points to be temporary vertices.
The portion of the auxiliary curve between $p$ and $q$ then connects the copies.
Repeat this construction at $x_4$, using temporary attachment points $r,s$ on an auxiliary curve directed toward $h_2$.
Apply the same construction to every nontriangular $X$-face, with one side copy for each boundary-side occurrence.
Cuts using the same oriented $F$-edge share one auxiliary curve, while opposite orientations use separate curves on opposite sides of the edge.
Subdivide the auxiliary curves at their attachment points, and let $H$ be the intermediate construction consisting of $F$, all copied edges, and all subdivided auxiliary curves.

For the third step, consider an auxiliary curve directed from an original vertex $a$ to an original vertex $b$, with temporary vertices $p_1,\ldots,p_k$ in order.
Contract the path from $p_1$ through $p_k$ to $b$, leaving the initial segment $ap_1$ uncontracted.
Perform these contractions on every auxiliary curve, without contracting any original $F$-edge or copied side, and call the resulting graph $M$.
In the example, $p,q$ are identified with $h_1$ and $r,s$ with $h_2$, giving the copied boundary shown in panel~(c).

We now verify the required properties.
Choosing the added curves sufficiently close to their prescribed sides and within the appropriate face wedges gives a plane graph $H$, with distinct faces $R_f\subset f$ bounded by the copied sides and auxiliary subpaths.
The contracted paths form a forest on the set of original and temporary vertices whose trees each contain exactly one original vertex.
Their contraction therefore preserves planarity and distinct faces, leaving the vertex set $P$ and $F$ unchanged.
Since every auxiliary boundary subpath is contracted and every copied side survives,
\[
s_M(h(f))=s_X(f).
\]
Now we show that no copied side becomes a loop.
If both endpoint corners are cut, their replacement heads lie on opposite sides of the supporting line of the original side.
If only one is cut, its image lies off that line while the other lies on it.
Uncut endpoints remain distinct.
Every other surviving edge joins the distinct endpoints of an $F$-edge.
Thus $M$ is loopless and satisfies the claim.
\end{proof}

\subsection{Reduction to the Connected Case}
\label{app:connected-reduction}

\connectedreduction*

\begin{proof}
	Let $A$ be maximal at radius $R$, 
	and let $A_1,\ldots,A_c$ be its connected components, with vertex sets $P_1,\ldots,P_c$, respectively.
	We regard each component as its entire embedded set of vertices and edges.
	By \Cref{lem:separation}, after rescaling,
	\[
	\operatorname{dist}(A_j,A_k)>\delta R
	\qquad\text{for }j\ne k.
	\]
	First, each $A_j$ is maximal at radius $R$ on $P_j$.
	Indeed, consider a segment $pq$ with $p,q\in P_j$ and
	$|pq|\leq R$.
	Every point $z\in pq$ satisfies
	\[
	\min\{|pz|,|qz|\}\leq \frac{R}{2}<\delta R.
	\]
	Thus $pq$ cannot meet another component of $A$.
	Removing the other components therefore cannot make a
	previously blocked segment of length at most $R$ addable.
	Maximality of $A$ consequently implies maximality of $A_j$.
	
	Apply the connected augmentation procedure independently
	to each $A_j$ with at least three vertices, using $P_j$ as
	the input point set, and denote the resulting graph by $X_j$.
	For components with one or two vertices, set $X_j=A_j$.
	By \Cref{thm:ps-empty}, the selected pockets within each
	component are empty and can be triangulated simultaneously,
	so each $X_j$ is plane.
	We show that their union
	\[
	X=\bigcup_{j=1}^{c}X_j
	\]
	is also plane.
	
	By \Cref{lem:ps-valid}, every point of a selected closed pocket
	of $A_j$ is within distance $\delta R$ of its chain and hence of $A_j$.
	Together with \Cref{lem:separation}, this implies that
	the pocket avoids every other old component.
	In particular, its emptiness with respect to $P_j$ implies
	its emptiness with respect to the full point set $P$.
	
	Consider pockets $Q_j$ and $Q_k$ belonging to different
	components.
	Each is bounded by an old boundary chain and one straight
	base.
	The old boundary chain of either pocket avoids the entire
	other pocket, so their boundaries can meet only where
	their bases cross.
	General position and the disjointness of $P_j$ and $P_k$
	exclude shared endpoints, vertex contacts, and collinear
	overlaps.
	Thus any boundary intersection is a proper crossing.
	The two straight bases cross at most once, whereas two
	simple closed polygonal boundaries have an even number
	of proper crossings.
	Their boundaries are therefore disjoint.
	Neither pocket can contain the other, since this would
	place an old boundary vertex of one component inside a
	pocket belonging to another component.
	Hence pockets belonging to different components are disjoint.
	
	Every inserted edge lies in its selected closed pocket.
	The preceding argument shows that these edges neither
	meet another old component nor intersect edges inserted
	in another component.
	Consequently, $X$ is a plane augmentation of $A$.
	Every inserted edge has both endpoints in one $P_j$, so
	$X$ also preserves the connected components of $A$.
	
	We now verify the three augmentation guarantees.
	The individual length bound holds for each augmented
	component by the connected-case hypothesis.
	In the unchanged components, every edge has length at
	most $R\leq\lambda R$.
	Thus every edge of $X$ has length at most $\lambda R$.
	For the edge-count bound, let $F\subseteq D_{<\delta R}$ be
	plane. By \Cref{lem:separation}, every edge of $F$ has both
	endpoints in a single $P_j$.
	Applying the connected-case bound, with the cases of one or
	two vertices immediate, gives
	\[
	|E(F)|
	=\sum_{j=1}^{c}|E(F[P_j])|
	\leq\sum_{j=1}^{c}|E(X_j)|
	=|E(X)|.
	\]
	Finally, the average insertion-cost bound follows by summing
	the componentwise bounds, since the sets of inserted edges
	are pairwise disjoint.
	Thus all three guarantees extend to arbitrary old graphs.
\end{proof}

\section{Omitted Triangulation Proofs}
We prove the two length bounds for selected two-chain pockets used in
\cref{sec:triangle}. Each pocket has diameter at most $\lambda R$, and
every support chord in either fan triangulation has length at most
$(1+\delta)R$ (\cref{clm:ps-two-chain-lengths}).
We also prove that the three fan constructions triangulate their
pockets (\cref{lem:ps-pocket-fans}).

\subsection{Length Bounds for Selected Two-Chains}
\label{app:two-chain-lengths}

\begin{proof}[Proof of \Cref{clm:ps-two-chain-lengths}]
	Use the two-chain boundary notation from \Cref{sec:triangle},
	with endpoints $u,v$ and centers $a,b$.
	Scale to $R=1$.
	By \Cref{lem:ps-valid}, at least one constituent is
	directionally capped, and the other is capped or is an
	active ear.
	Exchange left and right if necessary so that the right
	constituent is right-capped.
	Set
	\[
	d=|ab|,\qquad s=|ua|,\qquad q=|ub|,
	\qquad k=d+\delta.
	\]
	Properness and the cap or activity inequalities give
	\[
	0<d\le1,\qquad s\le1,\qquad |bv|\le1,
	\qquad |av|\le k\le1+\delta,
	\qquad q\le\delta+\max\{d,s\}\le1+\delta.
	\]
	
	By the containment properties in \Cref{lem:ps-valid},
	the vertices $x_j$ lie in $\operatorname{conv}\{u,a,b\}$
	and the vertices $y_k$ lie in
	$\operatorname{conv}\{a,b,v\}$.
	Consequently,
	\[
	|bx_j|\le\max\{|bu|,|ba|\}\le1+\delta,
	\qquad
	|ay_k|\le\max\{|ab|,|av|\}\le1+\delta.
	\]
	This proves the support-chord bound.
	
	The same lemma places the pocket in the convex quadrilateral
	$uabv$.
	Of the six distances between these four vertices, only
	$|uv|$ remains to be bounded.
	Choose coordinates
	\[
	a=(0,0),\qquad b=(d,0),\qquad
	u=(\xi,h),\qquad v=(\eta,H),
	\qquad h,H\ge0.
	\]
	The support chord $av$ is strictly visible through the old
	face and is not an old edge, so maximality gives $|av|>1$.
	Together with $|bv|\le1$, subtraction of squared distances
	yields
	\[
	2d\eta-d^2=|av|^2-|bv|^2>0.
	\]
	Thus $\eta>d/2>0$, and $\eta\le|av|\le k$.

	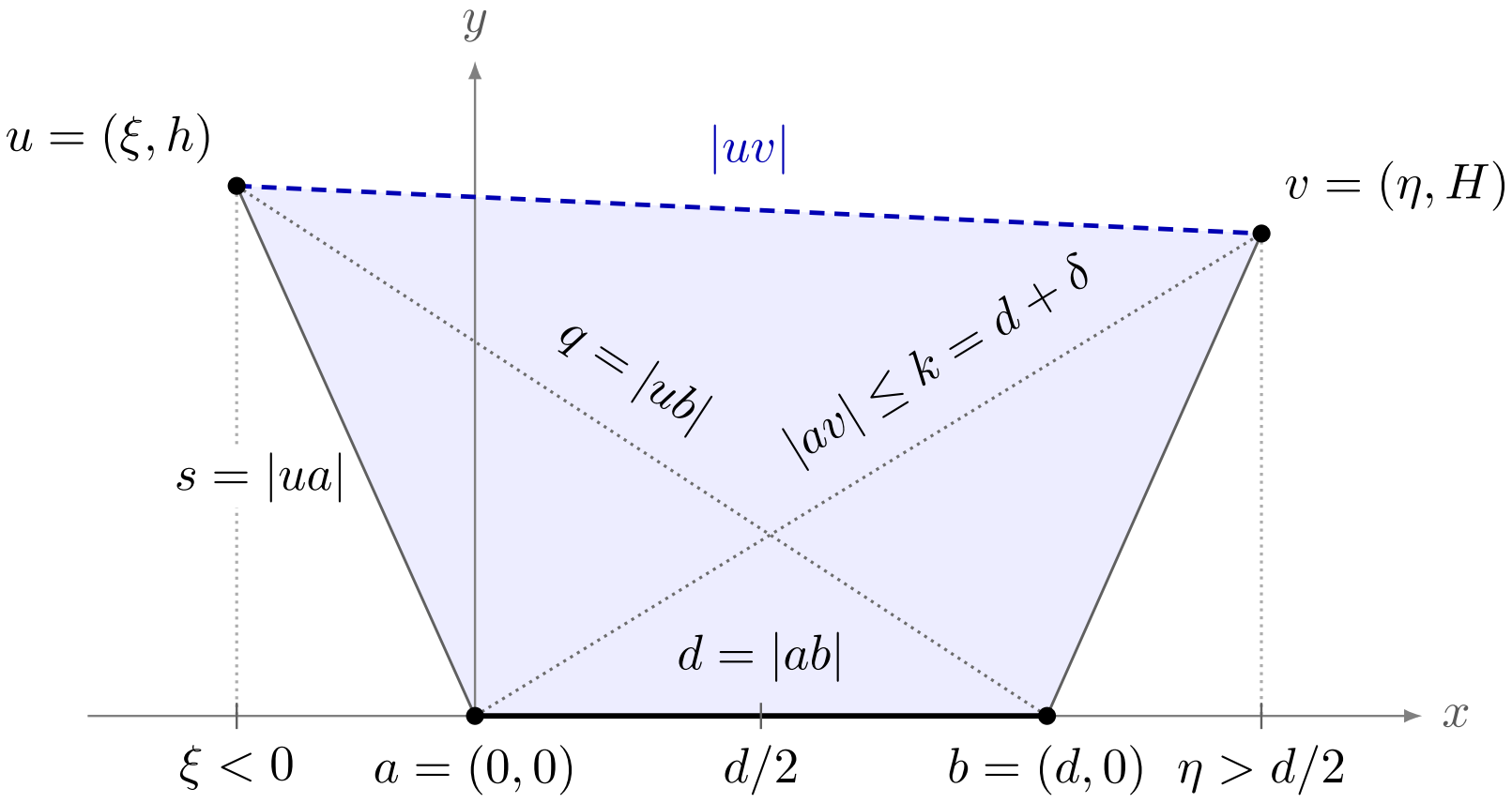
\begin{figure}[!htbp]
	  \centering
	  \begin{tikzpicture}[scale=4.2]
	    \coordinate (a) at (0,0);
	    \coordinate (b) at (0.96,0);
	    \coordinate (u) at (-0.40,0.89);
	    \coordinate (v) at (1.32,0.81);
	    \coordinate (m) at ($(a)!0.5!(b)$);
	    \coordinate (xi) at (u |- a);
	    \coordinate (eta) at (v |- a);

	    \fill[pocket] (u)--(a)--(b)--(v)--cycle;
	    \draw[gray,line width=0.45pt,-{Latex[length=1.3mm]}]
	      (-0.65,0)--(1.59,0) node[lab,right,gray!70!black] {$x$};
	    \draw[gray,line width=0.45pt,-{Latex[length=1.3mm]}]
	      (0,0)--(0,1.10) node[lab,above,gray!70!black] {$y$};
	    \draw[vis,gray!65] (u)--(xi) (v)--(eta);
	    \draw[gray!75!black,line width=0.55pt] (u)--(a) (b)--(v);
	    \draw[old] (a)--(b);
	    \draw[vis,gray!85!black] (u)--
	      node[lab,text=black,pos=0.45,sloped,above=3pt] {$q=|ub|$} (b);
	    \draw[vis,gray!85!black] (a)--
	      node[lab,text=black,pos=0.63,sloped,above=3pt] {$|av|\le k=d+\delta$} (v);
	    \draw[base] (u)--node[lab,above=3pt] {$|uv|$} (v);

	    \foreach \point in {xi,m,eta}
	      \draw[gray!75!black,line width=0.45pt]
	        ($(\point)+(0,-0.022)$)--($(\point)+(0,0.022)$);
	    \foreach \point in {a,b,u,v}
	      \node[vtx] at (\point) {};
	    \node[lab,below=2pt] at (a) {$a=(0,0)$};
	    \node[lab,below=2pt] at (b) {$b=(d,0)$};
	    \node[lab,above left=1pt] at (u) {$u=(\xi,h)$};
	    \node[lab,above right=1pt] at (v) {$v=(\eta,H)$};
	    \node[lab,below=2pt] at (xi) {$\xi<0$};
	    \node[lab,below=2pt] at (m) {$d/2$};
	    \node[lab,below=2pt] at (eta) {$\eta>d/2$};
	    \node[lab,above=3pt] at (m) {$d=|ab|$};
	    \node[lab,left=3pt,fill=white,inner sep=1pt] at ($(u)!0.55!(a)$) {$s=|ua|$};
	  \end{tikzpicture}
	  \caption{Coordinate setup for $\xi<0$. The dotted segments $ub$ and
	    $av$ are the support chords. The dashed base shows the remaining
	    distance $|uv|$ to be bounded.}
	  \label{fig:two-chain-diameter-coordinates}
	\end{figure}
	
	If $\xi\ge0$, then $u\cdot v\ge0$, and hence
	\[
	|uv|^2
	\le s^2+|av|^2
	\le1+(1+\delta)^2
	<\lambda^2.
	\]
	If $\xi<0$ (\cref{fig:two-chain-diameter-coordinates}), then
	$u\cdot v=\xi\eta+hH\ge\xi k$.
	Using $q^2=s^2+d^2-2d\xi$, we obtain
	\[
	\begin{aligned}
		|uv|^2
		&\le s^2+k^2-2k\xi\\
		&=(q+\delta)^2
		-\frac{\delta}{d}\bigl(s^2-(q-d)^2\bigr)\\
		&\le(q+\delta)^2
		\le(1+2\delta)^2
		=\lambda^2.
	\end{aligned}
	\]
	The penultimate inequality uses the triangle inequality
	$s\ge|q-d|$.
	
	Therefore $|uv|\le\lambda$.
	The other five distances are at most $1+\delta\le\lambda$,
	so the convex quadrilateral, and hence the pocket, has
	diameter at most $\lambda$.
	Rescaling restores the factor $R$ in both bounds.
\end{proof}

\subsection{Validity of the Fan Triangulations}

\begin{lemma}[Validity of the pocket triangulations]
\label{lem:ps-pocket-fans}
In the notation of \cref{sec:triangle}, $T(Q)$ triangulates each
selected one-chain pocket $Q$, and $T_L(Q)$ and $T_R(Q)$ each
triangulate every selected two-chain pocket $Q$.
\end{lemma}

\begin{proof}
For $T(Q)$ and $T_L(Q)$, let $c$ be the first fan vertex, namely
$y_1$ or $b$, respectively. If $c\neq v$, then $uc$ enters the pocket
at $c$ by strict visibility, avoids the chain, and shares $u$ with
the base $uv$. It therefore cuts off the left one-sided pocket.
If $c=v$, this is the whole pocket. Each chord $cx_j$ with
$0<j<\ell$ enters the left pocket at $x_j$ by strict visibility,
avoids the chain, and shares $c$ with $uc$. These chords thus
triangulate the left pocket.

If a polygon remains, only $u,c,v$ can be convex, since the other
vertices keep their reflex angles. In a counterclockwise traversal,
the total turn is $2\pi$ and each convex turn is less than $\pi$.
Thus the chain between $c$ and $v$ turns clockwise by less than $\pi$.
For each edge of this chain, the later edges and the reversals of
the earlier ones point to its right, so the other vertices of the
chain lie to its right. The remaining vertex $u$ must lie to its
left, since the polygon lies in the convex hull of its vertices and
has interior to the left of the edge. The two other edges contain
$u$, so $u$ lies in every closed inward half-plane of the polygon.
By the polygon kernel criterion, $u$ sees the entire polygon, and
its fan completes the triangulation. The same argument from the
right gives $T_R(Q)$.
\end{proof}

\section{Derandomization and Running Time}

We prove that the midpoint rule in \cref{sec:derandomization} achieves
the approximation factor $\rho$. We then show how to skip empty scales
and restart the radius grid across large gaps, obtaining an $O(n^8)$
real-RAM bound independent of the input spread. For binary rational
coordinates, we show how to perform the comparisons exactly and bound
their bit cost to establish polynomial running time on a Turing machine.
We also prove the norm guarantees in \cref{cor:edge-cost-norms,cor:planar-norms}.

\subsection{Deterministic Phase Selection}
\label{app:deterministic-phase-selection}

\begin{proof}[Proof of \Cref{lem:deterministic-phase-selection}]
	Fix an optimal triangulation with edge lengths
	$\ell_1,\ldots,\ell_N$, and define
	\[
	B(u):=\gamma\sum_{j=1}^N Q_u^+(\ell_j/\delta).
	\]
	The charging argument in
	\Cref{lem:augmentation-framework} gives, for every phase $u$,
	\[
	w(E(T_u))\le U(u)\le B(u).
	\]
	Using the rounding-average identity established there,
	we also have
	\[
		\int_0^1 B(u)\,du
	  =\gamma\sum_{j=1}^N
		\int_0^1 Q_u^+(\ell_j/\delta)\,du
		=\frac{\gamma(\lambda-1)}{\delta\ln\lambda}
		\sum_{j=1}^N\ell_j
		=\rho\,\mathrm{OPT}.
	\]
	
  Recalling the definition of $\alpha_r$ from \Cref{sec:derandomization},
	fix an interval $(\alpha_{r-1},\alpha_r)$.
	Each optimal edge joins an input pair, so every phase
	at which one of its rounding indices changes is among
	the computed breakpoints.
	Consequently, for each $j$ there is an integer $m_{jr}$
	such that
	\[
	Q_u^+(\ell_j/\delta)=\lambda^{m_{jr}+u}
	\qquad
	(\alpha_{r-1}<u<\alpha_r).
	\]
	Thus
	\[
	B(u)=A_r\lambda^u,
	\qquad
	A_r:=\gamma\sum_{j=1}^N\lambda^{m_{jr}}>0,
	\]
	throughout this interval.
	Put $\Delta_r=\alpha_r-\alpha_{r-1}$.
	By convexity of $\lambda^u$, its value at the midpoint
	is at most its average over the interval, giving
	\[
	B(\widehat u_r)
	\le \frac{1}{\Delta_r}
	\int_{\alpha_{r-1}}^{\alpha_r}B(u)\,du.
	\]
	
	Let $\widehat u$ be the sampled phase minimizing $U$,
	and let $T=T_{\widehat u}$.
	Since $\Delta_r>0$ and $\sum_{r=1}^M\Delta_r=1$,
	we obtain
	\[
	\begin{aligned}
		w(E(T))
		&\le U(\widehat u)\\
		&\le \sum_{r=1}^M\Delta_r U(\widehat u_r)\\
		&\le \sum_{r=1}^M\Delta_r B(\widehat u_r)\\
		&\le \sum_{r=1}^M
		\int_{\alpha_{r-1}}^{\alpha_r}B(u)\,du\\
		&=\int_0^1 B(u)\,du\\
		&=\rho\,\mathrm{OPT}.
	\end{aligned}
	\]
	This proves the claimed approximation guarantee.
\end{proof}

\subsection{Real-RAM Running Time}\label{app:real-ram}

Starting within a constant factor of $d_{\min}$, the geometric grid
of \cref{sec:derandomization} uses
$\Theta(1+\log_\lambda(d_{\max}/d_{\min}))$ rounds. For a fixed phase, we can
skip every round at radius $\lambda r$ for which $(r,\lambda r]$ contains
no input-pair distance. Indeed, maximality at $r$ and the length bound
$\lambda r$ leave no edge for the augmentation at $r$ to insert. The next
greedy step also adds nothing, since the eligible pairs are the same.
Every old edge at radius $\lambda r$ has length at most $r$. Along a path
from $p$, the first vertex at distance greater than $r$ from $p$ would
therefore be at distance at most $2r<\lambda r$. Each old component thus
has diameter at most $r$. Since augmentation preserves components, maximality
rules out every augmentation edge in this round as well. Each pair distance
occupies one interval, so at most $\binom{n}{2}$ intervals are nonempty.

To find the relevant radii by arithmetic and comparisons, we restart the grid
across large gaps. Sort the distinct thresholds $x=|pq|/\delta$, and start a
new group whenever consecutive thresholds $x<y$ satisfy $y>\lambda^2x$.
For each group $G$, choose an input pair $pq$ attaining $\min G$ and put
$a_G=\|p-q\|_\infty/\delta$. Then
$a_G\le\min G\le\sqrt{2}\,a_G$. For each $x\in G$, find the power
$b_x=a_G\lambda^j$ satisfying $b_x\le x<\lambda b_x$, and set
$\tau_x=x/b_x$. A group of $m$ thresholds satisfies
$\max G/\min G\le\lambda^{2(m-1)}$, so $O(m)$ successive
multiplications suffice to generate all its powers.

Use the same phase $u$ in every group and write $t=\lambda^u$. Recall the definition of 
$Q^+_u(x)$ and in particular, $x<Q^+_u(x)\le\lambda x$.
Starting with the empty graph, run the algorithm at the distinct radii
$Q^+_u(x)$ in increasing order, stopping after the first greedy step at radius
at least $d_{\max}$. Such a radius exists since
$Q^+_u(d_{\max}/\delta)>d_{\max}$. Consecutive retained radii differ by a
factor of at least $\lambda$. Within a group this follows from the geometric
grid. Across a gap $y>\lambda^2x$, the preceding radius is at most
$\lambda x$ and the next one exceeds $y$. Thus each augmentation fits
within the next greedy radius.

At radius $Q^+_u(\ell_j/\delta)$, the $j$ shortest optimal edges are all
shorter than $\delta Q^+_u(\ell_j/\delta)$. By the edge-count bound or prior
completion of the triangulation, at least $j$ edges have been inserted by
then. Charging by insertion rank gives
$U(u)\le\gamma\sum_j Q^+_u(\ell_j/\delta)$. For $x\in G$,
$Q^+_u(x)=a_G Q_u^+(x/a_G)$, so its expectation is
$x(\lambda-1)/\ln\lambda$. Sort the distinct multipliers
$\{1,\lambda\}\cup\{\tau_x\}$. Between consecutive values $v<w$, every
$Q^+_u(x)$ is a constant multiple of $\lambda^u$. The geometric mean
$t=\sqrt{vw}$ is the midpoint in logarithmic phase, so the midpoint argument
gives the same factor $\gamma(\lambda-1)/(\delta\ln\lambda)$ when we return
the run minimizing $U$.

There are at most $\binom{n}{2}+1$ sampled phases and $\binom{n}{2}$ rounds
per phase. A greedy scan tests $O(n^2)$ pairs against $O(n)$ edges.
On a facial walk of length $s$, a direct implementation uses
$O(s^2)$ chain tests, each costing
$O(sn)$ operations for turns, visibility, and simplicity. The total
facial-walk length is $O(n)$, so a round costs $O(n^4)$ operations.
Each scalar comparison described below takes $O(1)$ arithmetic operations
and comparisons over the input coordinates and the fixed constants. The
resulting real-RAM bound is $O(n^8)$, independently of the spread.

\subsection{Turing-Machine Running Time}\label{app:turing-machine}
Suppose the rational coordinates have total binary encoding
length $L$. The quantities $a_G,b_x,\lambda,\delta,\gamma$
belong to $\mathbb Q(\sqrt3)$. Their rational coefficients
have polynomial bit length, since the local exponents are
$O(n^2)$ and the coefficient bit lengths of $\lambda^j$
grow linearly with $|j|$.
For each sampled multiplier, $t^4=v^2w^2\in\mathbb Q(\sqrt3)$.
Writing the visited radii as $R_i=tc_i$ gives
\[
 R_i^4\in\mathbb Q(\sqrt3),
 \qquad
 U(u)^4
 =t^4\left(\sum_i c_i(g_i+\gamma h_i)\right)^4
 \in\mathbb Q(\sqrt3).
\]
The proxy sum has polynomially many terms, so its coefficients
also have polynomial bit length. Disk, cap, and activity tests
involve only a constant number of square roots and the current
radius, and hence algebraic numbers of bounded degree.
Orientation and segment-intersection tests use rational arithmetic.

Standard algorithms for exact comparison of real algebraic
numbers therefore perform every test in polynomial bit time.
Together with the polynomial number of operations, this proves
polynomial running time in $L$.

\subsection{Proofs of the Norm Guarantees}\label{app:norm-proofs}
Here we give the proofs for the two corollaries in the introduction.

\begin{proof}[Proof of \Cref{cor:edge-cost-norms}]
Put $\delta=\sqrt3/2$ and $\lambda=1+\sqrt3$. Let $T$ be the
triangulation returned by \Cref{thm:main}, 
with edges $e_1,\ldots,e_N$ ordered by insertion round. 
Fix $q\in[1,\infty]$, and let $T_q^*$ be an $L_q$-optimal triangulation 
with edge lengths $\ell_1\le\cdots\le\ell_N$.

Let $u$ be the selected phase and set $r_j=Q^+_u(\ell_j/\delta)$.
The $j$ shortest edges of $T_q^*$ form a plane graph with
edge lengths less than $\delta r_j$.
If the run terminates at or before $r_j$, all $N$ output edges
are present by that radius. Otherwise, the edge-count guarantee
gives at least $j$ edges after augmentation at $r_j$.
Thus $e_j$ is inserted at a radius at most $r_j$.
The insertion-length and local rounding bounds give
\[
 \|e_j\|_2
 \le \lambda r_j
 \le \frac{\lambda^2}{\delta}\,\ell_j
 = \sigma\ell_j.
\]
Taking $\ell_q$ norms, with the maximum when $q=\infty$,
yields $L_q(T)\le\sigma L_q(T_q^*)$.
The argument applies to every $q$ for the same output triangulation.
\end{proof}

\begin{proof}[Proof of \Cref{cor:planar-norms}]
Let $T$ be the triangulation returned by \Cref{thm:main}, and let
$T_p^*$ minimize the sum of planar $\ell_p$ edge lengths.
For every $z\in\mathbb R^2$,
\[
 \|z\|_p\le a_p\|z\|_2,
 \qquad
 \|z\|_2\le b_p\|z\|_p,
\]
where
\[
 a_p=2^{\max\{1/p-1/2,0\}},
 \qquad
 b_p=2^{\max\{1/2-1/p,0\}},
\]
and $1/\infty=0$. Applying these inequalities to the edges and then
using \Cref{thm:main} gives
\[
\begin{aligned}
 \sum_{xy\in E(T)}\|x-y\|_p
 &\le a_p\sum_{xy\in E(T)}\|x-y\|_2\\
 &\le a_p\rho\sum_{xy\in E(T_p^*)}\|x-y\|_2\\
 &\le a_pb_p\rho\sum_{xy\in E(T_p^*)}\|x-y\|_p.
\end{aligned}
\]
Since $a_pb_p=2^{|1/p-1/2|}$, this is the claimed bound.
The algorithm and its running time are those of \Cref{thm:main}.
\end{proof}

\end{document}